\pdfoutput=1
\documentclass[sigconf,nonacm]{acmart}

\usepackage{multirow}
\usepackage{makecell}
\usepackage{subcaption}
\usepackage{algorithm}
\usepackage{algpseudocode}
\usepackage{enumitem}
\usepackage{pifont}
\usepackage{xspace}
\usepackage{tikz}
\usetikzlibrary{arrows.meta,positioning,fit,backgrounds,calc,shapes.geometric}
\usepackage{pgfplots}
\pgfplotsset{compat=1.18}
\usepgfplotslibrary{fillbetween,groupplots}
\usepackage[capitalize,noabbrev]{cleveref}

\newcommand{\sysname}{EmuSpMM\xspace}

\newcommand{\etal}{\emph{et al.}\xspace}

\newcommand{\inteight}{INT8\xspace}
\newcommand{\intthirtytwo}{INT32\xspace}
\newcommand{\spmm}{SpMM\xspace}
\newcommand{\nnz}{\mathrm{nnz}}

\definecolor{pltInk}{HTML}{1E2D3D}
\definecolor{pltMuted}{HTML}{526275}
\definecolor{pltSteel}{HTML}{1E62B0}
\definecolor{pltSteelLt}{HTML}{6FA8DC}
\definecolor{pltSage}{HTML}{198C72}
\definecolor{pltSageLt}{HTML}{6CC4AE}
\definecolor{pltAmber}{HTML}{D46B24}
\definecolor{pltAmberLt}{HTML}{EEA970}
\definecolor{pltRose}{HTML}{C43B4B}
\definecolor{pltRoseBg}{HTML}{FCEBEF}
\definecolor{pltSageBg}{HTML}{E7F6F1}
\definecolor{pltAmberBg}{HTML}{FDF0E4}

\definecolor{pInk}{HTML}{1E2D3D}
\definecolor{pMuted}{HTML}{526275}
\definecolor{pBorder}{HTML}{B8C5D4}
\definecolor{pGray}{HTML}{DDE3EA}
\definecolor{pHdr}{HTML}{1D5EA8}
\definecolor{z1Hdr}{HTML}{3E5269}
\definecolor{z1Bg}{HTML}{F1F5F9}
\definecolor{z1Bd}{HTML}{B5C4D4}
\definecolor{z2Hdr}{HTML}{C9601E}
\definecolor{z2Bg}{HTML}{FDF3EA}
\definecolor{z2Bd}{HTML}{E8B894}
\definecolor{z3Hdr}{HTML}{168269}
\definecolor{z3Bg}{HTML}{ECF8F4}
\definecolor{z3Bd}{HTML}{99D1C2}
\definecolor{z4Hdr}{HTML}{1D5EA8}
\definecolor{z4Bg}{HTML}{EDF4FC}
\definecolor{z4Bd}{HTML}{9EC0E6}
\definecolor{pSteel}{HTML}{1E62B0}
\definecolor{pSteelMd}{HTML}{6FA8DC}
\definecolor{pSteelLt}{HTML}{D8E9FA}
\definecolor{pAmber}{HTML}{D46B24}
\definecolor{pAmberMd}{HTML}{EEA970}
\definecolor{pAmberLt}{HTML}{FCE6D4}
\definecolor{pSage}{HTML}{198C72}
\definecolor{pSageMd}{HTML}{6CC4AE}
\definecolor{pSageLt}{HTML}{D6F1E9}
\definecolor{pPlum}{HTML}{933F7B}
\definecolor{pPlumLt}{HTML}{F2DAEB}

\begin{document}

\title[EmuSpMM: FP64 SpMM Emulation on AI Accelerators]{EmuSpMM: Emulating FP64 Sparse Matrix-Matrix Multiplication on AI-Centric Accelerators}

\author{Jingwei Sun}
\affiliation{\institution{University of Science and Technology of China}\city{Hefei}\country{China}}
\email{sunjw@ustc.edu.cn}

\author{Junqing Lin}
\affiliation{\institution{University of Science and Technology of China}\city{Hefei}\country{China}}
\email{linjunqing@mail.ustc.edu.cn}

\author{Mingge Lu}
\affiliation{\institution{University of Science and Technology of China}\city{Hefei}\country{China}}
\email{mingge@mail.ustc.edu.cn}

\author{Guangzhong Sun}
\affiliation{\institution{University of Science and Technology of China}\city{Hefei}\country{China}}
\email{gzsun@ustc.edu.cn}

\renewcommand{\shortauthors}{Sun et al.}

\begin{abstract}
Modern AI-centric accelerators shrink or omit native FP64 pipelines in favor of low-precision matrix engines, creating a hardware gap for double-precision sparse matrix-matrix multiplication (FP64 \spmm).
FP64 emulation works well for dense matrix multiplication, but irregular \spmm amplifies memory traffic and can erase matrix-engine compute gains.

We present \sysname, a cross-architecture system that emulates FP64 \spmm on \inteight matrix engines for iterative scientific workloads on GPUs and NPUs.
Our dual-level Roofline model captures both L2 and DRAM bandwidth limits and yields an $O(1)$ heuristic that routes compute-bound matrices to emulation and memory-bound ones to native FP64 when available.
\sysname repacks each FP64 scalar into eight \inteight slices under shared exponents without inflating operand volume, streams active rows of $B$ through a cyclic L2-cache ring to avoid DRAM round-trips, and shares dense tiles across grouped sparse rows in registers to clear the L2 ceiling.
Across 1,227 large SuiteSparse matrices on NVIDIA RTX~4090 and 5090, \sysname surpasses hardware FP64 peaks on 517 compute-bound matrices with $1.70\times$--$2.27\times$ geometric-mean speedups over native FP64 baselines under fixed matrix values and $1.25\times$--$2.04\times$ overall via backend routing.
On Huawei Ascend~910B3, where native FP64 \spmm is absent, \sysname enables accurate FP64 \spmm via fused Cube-Vector pipelining.

\end{abstract}


\maketitle

\section{Introduction}
\label{sec:intro}

Sparse matrix-matrix multiplication (\spmm), which computes $C = A B$ for sparse $A \in \mathbb{R}^{m \times k}$ and dense right-hand-side (RHS) $B \in \mathbb{R}^{k \times N}$, is a foundational primitive across scientific computing, engineering simulation, graph analytics, and numerical optimization.
Across high-fidelity domains ranging from computational physics, quantum chemistry, and fluid dynamics to structural mechanics and circuit simulation, core workloads rely on strict IEEE-754 double precision (FP64) in multi-RHS linear solvers such as preconditioned conjugate gradient (PCG) and block eigensolvers such as Chebyshev-filtered subspace iteration (ChFSI)~\cite{zhou2006chfsi}.
Mixed-precision algorithms accelerate well-conditioned problems, but reduced precision breaks down on ill-conditioned operators and narrow spectral gaps, and iterative refinement still needs FP64 residual evaluations~\cite{carson2018accelerating,higham2022mixed}.
High-throughput FP64 \spmm therefore remains indispensable.

\begin{table}[t]
\centering
\caption{Dense peak throughput and memory hierarchy across three FP64 regimes.}
\label{tab:hw_asymmetry}
\footnotesize
\setlength{\tabcolsep}{2.5pt}
\renewcommand{\arraystretch}{0.98}
\begin{tabular}{@{}lcccccc@{}}
\toprule
\multirow{2}{*}{\textbf{Device}} & \textbf{FP64} & \textbf{8-bit} & \textbf{BW} & \textbf{FP64 Ridge} & \textbf{L2/SRAM} & \textbf{Mem.} \\
 & \textbf{(TF/s)} & \textbf{(TOPS)} & \textbf{(GB/s)} & \textbf{(FLOP/B)} & \textbf{(MB)} & \textbf{(GB)} \\
\midrule
\multicolumn{7}{@{}l}{\emph{High-FP64 Datacenter GPUs}} \\
A100 SXM            & 9.7 (19.5) & 624       & 2,039  & 4.8 (9.6)     & 40     & 80  \\
H200 SXM            & 34 (67)    & 1,979     & 4,800  & 7.1 (14.0)    & 50     & 141 \\
\midrule
\multicolumn{7}{@{}l}{\emph{Low-FP64 AI-First GPUs}} \\
B300 SXM            & 1.4        & 5,000$^*$ & 8,000  & \textbf{0.18} & 126    & 288 \\
MI455X              & 5.0        & 5,033     & 23,300 & \textbf{0.21} & 192    & 432 \\
RTX~4090            & 1.29       & 660       & 1,008  & \textbf{1.28} & 72     & 24  \\
RTX~5090            & 1.64       & 838       & 1,792  & \textbf{0.92} & 96     & 32  \\
\midrule
\multicolumn{7}{@{}l}{\emph{No-FP64 AI Accelerators (NPUs)}} \\
TPU~v6e             & --         & 1,836     & 1,638  & --            & 128    & 32  \\
Gaudi~3             & --         & 1,835$^*$ & 3,675  & --            & 96     & 128 \\
Ascend~910B3        & --         & 590       & 1,600  & --            & 192    & 64  \\
\bottomrule
\end{tabular}

\vspace{1.5pt}
\par\noindent\parbox{\columnwidth}{\scriptsize FP64: vector (Tensor Core). $^*$FP8 TF/s (others \inteight TOPS).}
\end{table}

Meanwhile, accelerator silicon has shifted decisively toward AI~\cite{matsuoka2026fp8}, moving die area from FP64 units to low-precision matrix engines and high-bandwidth memory (\cref{tab:hw_asymmetry}).
Modern hardware now spans three regimes.
\emph{High-FP64 datacenter GPUs} retain strong native FP64 throughput, but their share of new deployments is shrinking.
\emph{Low-FP64 AI-first GPUs} extend from consumer cards~\cite{nvidia2025rtxblackwell} to hyperscale datacenter chips~\cite{nvidia2025blackwellultra,mazumder2026fp64,amd2026mi455x}; they scale memory bandwidth and low-precision arrays aggressively but keep only a narrow FP64 pipeline.
\emph{No-FP64 AI accelerators (NPUs)}~\cite{google2024tpuv6e,intel2024gaudi3,liao2021ascend} omit FP64 hardware altogether, so their software stacks lack native FP64 \spmm.

Software FP64 emulation on low-precision matrix engines has emerged as a practical way to run scientific computing on AI-centric hardware~\cite{matsuoka2026fp8}.
For double-precision general matrix multiplication (DGEMM), libraries built on Ozaki Scheme~I~\cite{ozaki2012eft,ootomo2024dgemm} and residue-number-system (RNS) Scheme~II~\cite{ozaki2025ozaki2,uchino2025gemmul8,lu2026emugemm,mazumder2026fp64} already match or exceed native FP64 throughput.
In parallel, Tensor Core \spmm engines accelerate irregular graphs using low-precision matrix tiles~\cite{wang2023tcgnn,fan2024dtcspmm,shi2025flashsparse,zhao2025accspmm} or native FP64 Tensor Cores on high-FP64 GPUs~\cite{okanovic2024smat}.
A recent HPC-wide study~\cite{swirydowicz2026limits} further argues that existing Ozaki emulators benefit only large dense GEMMs, under 10\% of HPC workloads, and struggle at application scale due to workspace growth, irregular shapes, and numerical edge cases.
Extending FP64 emulation to irregular \spmm therefore remains open: operand slicing amplifies arithmetic and memory traffic, RNS modular encoding and Chinese Remainder Theorem (CRT) reconstruction fail to amortize at modest RHS widths~\cite{mazumder2026fp64}, and matrix engines help only when compute ceilings bind before memory bandwidth~\cite{zhang2025tensor,gu2026stencil}.
Unstructured \spmm is traditionally memory-bound on high-FP64 GPUs. On low-FP64 and no-FP64 accelerators (\cref{tab:hw_asymmetry}), however, whether matrix-engine compute headroom offsets multi-slice traffic remains uncharacterized.

This paper addresses a question: \textbf{When and how can low-precision matrix engines enable fast, accurate FP64 \spmm on AI-centric accelerators?}
Our analysis and system design provide three insights:
\ding{202}~\textbf{When emulation wins.} On low-FP64 GPUs, irregular \spmm turns compute-bound at far lower density than on high-FP64 GPUs: matrices with roughly a dozen or more nonzeros per row and wide RHS win under \inteight emulation, whereas sparser ones stay DRAM-bound on native FP64; on no-FP64 NPUs, emulation serves all matrices.
\ding{203}~\textbf{How to make it fast.} Because \inteight matrix engines retain ample compute headroom even across 54 of 64 slice pairs, minimizing instruction count is no longer the primary objective. Mapping one sparse row's eight slices onto a matrix tile eliminates zero padding, but it forfeits cross-row sharing of $B$ and hits the L2 cache bandwidth limit. \sysname instead trades modest padding for register-level sharing of dense $B$ tiles across grouped sparse rows to cut L2 reads, and streams encoded $B$ through cache-sized rings to avoid DRAM round-trips.
\ding{204}~\textbf{How to preserve FP64 accuracy.} Rather than incurring RNS modulus expansion and CRT reconstruction, \sysname repacks each 8-byte FP64 value under shared row and column exponents into eight \inteight slices with overflow-safe integer accumulation. To guard against extreme dynamic-range spans without inflating the fast path, this zero-expansion core separates regular execution from lightweight runtime error checking and exact repair.

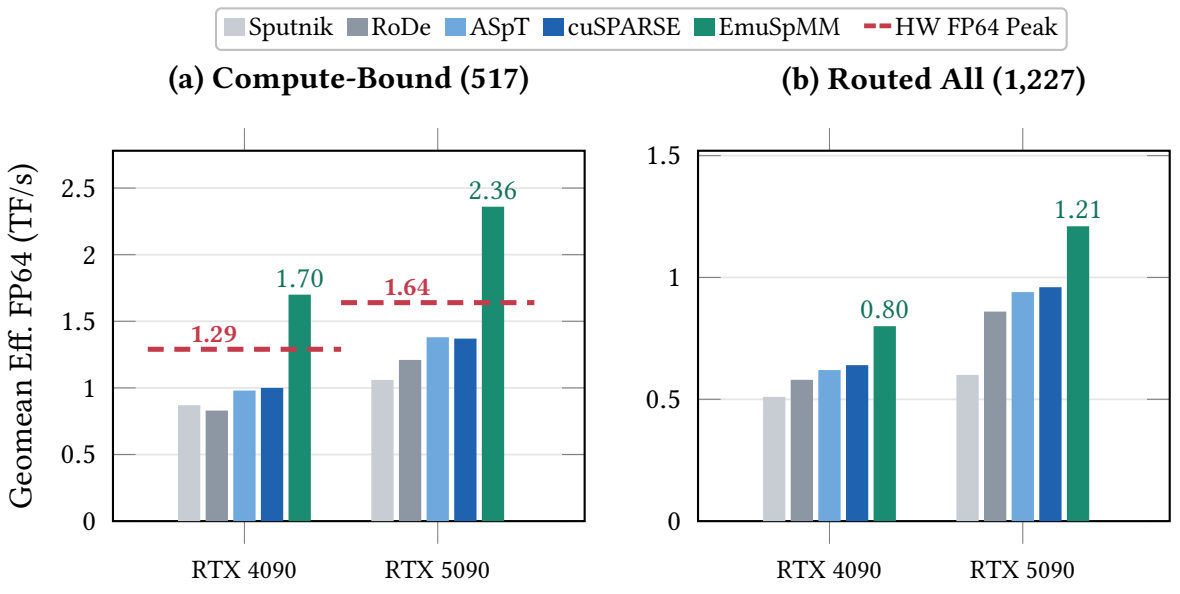
\begin{figure}[t]
\centering
\begin{tikzpicture}
\begin{groupplot}[
  group style={group size=2 by 1, horizontal sep=7.5mm},
  scale only axis=true,
  width=3.12cm,
  height=2.45cm,
  xmin=0.32, xmax=2.76,
  xtick={1,2},
  xticklabels={RTX~4090,RTX~5090},
  tick label style={font=\tiny},
  label style={font=\scriptsize},
  title style={font=\scriptsize\bfseries, yshift=0.4mm},
  ymajorgrids=true,
  grid style={solid, black!10, line width=0.35pt}
]
\nextgroupplot[
  title={(a) Compute-Bound (517)},
  ylabel={Geomean Eff.\ FP64 (TF/s)},
  ylabel style={font=\fontsize{6.3}{6.8}\selectfont, yshift=-2.0pt},
  ybar=1.0pt,
  bar width=4.2pt,
  ymin=0, ymax=2.78,
  ytick={0,0.5,1.0,1.5,2.0,2.5}
]
\addplot[fill=pltMuted!32, draw=none] coordinates {(1,0.87) (2,1.06)};
\addplot[fill=pltMuted!66, draw=none] coordinates {(1,0.83) (2,1.21)};
\addplot[fill=pltSteelLt, draw=none] coordinates {(1,0.98) (2,1.38)};
\addplot[fill=pltSteel, draw=none] coordinates {(1,1.00) (2,1.37)};
\addplot[
  fill=pltSage, draw=none,
  nodes near coords,
  nodes near coords style={/pgf/number format/fixed, /pgf/number format/fixed zerofill, /pgf/number format/precision=2, font=\tiny\bfseries, text=pltSage!82!black, yshift=1.0pt, inner sep=0.2pt}
] coordinates {(1,1.70) (2,2.36)};
\draw[pltRose, densely dashed, line width=0.95pt] (axis cs:0.50,1.29) -- (axis cs:1.50,1.29);
\draw[pltRose, densely dashed, line width=0.95pt] (axis cs:1.50,1.64) -- (axis cs:2.50,1.64);
\node[font=\tiny\bfseries, text=pltRose, fill=white, fill opacity=0.90, text opacity=1, inner sep=0.4pt, anchor=south] at (axis cs:0.84,1.32) {1.29};
\node[font=\tiny\bfseries, text=pltRose, fill=white, fill opacity=0.90, text opacity=1, inner sep=0.4pt, anchor=south] at (axis cs:1.84,1.67) {1.64};

\nextgroupplot[
  title={(b) Routed All (1,227)},
  ybar=1.0pt,
  bar width=4.2pt,
  ymin=0, ymax=1.52,
  ytick={0,0.5,1.0,1.5}
]
\addplot[fill=pltMuted!32, draw=none] coordinates {(1,0.51) (2,0.60)};
\addplot[fill=pltMuted!66, draw=none] coordinates {(1,0.58) (2,0.86)};
\addplot[fill=pltSteelLt, draw=none] coordinates {(1,0.62) (2,0.94)};
\addplot[fill=pltSteel, draw=none] coordinates {(1,0.64) (2,0.96)};
\addplot[
  fill=pltSage, draw=none,
  nodes near coords,
  nodes near coords style={/pgf/number format/fixed, /pgf/number format/fixed zerofill, /pgf/number format/precision=2, font=\tiny\bfseries, text=pltSage!82!black, yshift=1.0pt, inner sep=0.2pt}
] coordinates {(1,0.80) (2,1.21)};
\end{groupplot}
\node[
  anchor=south, yshift=6.6mm, font=\tiny,
  draw=black!25, rounded corners=1pt, fill=white, inner sep=1.6pt
] at ($(group c1r1.north)!0.5!(group c2r1.north)$) {\textcolor{pltMuted!32}{\rule{3.8pt}{3.2pt}}\,Sputnik\hspace{2.6pt}\textcolor{pltMuted!66}{\rule{3.8pt}{3.2pt}}\,RoDe\hspace{2.6pt}\textcolor{pltSteelLt}{\rule{3.8pt}{3.2pt}}\,ASpT\hspace{2.6pt}\textcolor{pltSteel}{\rule{3.8pt}{3.2pt}}\,cuSPARSE\hspace{2.6pt}\textcolor{pltSage}{\rule{3.8pt}{3.2pt}}\,\sysname\hspace{3.2pt}\textcolor{pltRose}{\rule[1.3pt]{2.2pt}{0.9pt}\hspace{0.7pt}\rule[1.3pt]{2.2pt}{0.9pt}}\,HW FP64 Peak};
\end{tikzpicture}
\caption{Overall GPU \spmm geomean effective FP64 throughput ($2\,\nnz\,N$, \texttt{fixedA}) on RTX~4090 and 5090. \textbf{(a)}~Compute-bound (517 matrices): exceeds GPU FP64 peaks and achieves $1.70\times$--$2.27\times$ speedups over four native libraries. \textbf{(b)}~Full-suite (1,227 matrices) with backend routing: $1.25\times$--$2.04\times$ over the same baselines.}
\Description{Two-panel headline SpMM teaser chart on RTX 4090 and RTX 5090 under fixedA with identical per-GPU bar grouping and one shared top legend for Sputnik, RoDe, ASpT, cuSPARSE, EmuSpMM, and hardware FP64 peaks. Panel (a) shows Compute-Bound geometric mean effective FP64 throughput across 517 matrices, where EmuSpMM reaches 1.70 and 2.36 TF/s against hardware FP64 peaks of 1.29 and 1.64 TF/s and beats all four native libraries (0.83 to 1.00 TF/s on RTX 4090 and 1.06 to 1.38 TF/s on RTX 5090). Panel (b) shows full-suite O(1)-routed geometric mean effective FP64 throughput across all 1,227 SuiteSparse matrices, where EmuSpMM reaches 0.80 TF/s on RTX 4090 and 1.21 TF/s on RTX 5090 against 0.51 to 0.64 TF/s and 0.60 to 0.96 TF/s for the four native FP64 baselines.}
\label{fig:teaser}
\end{figure}

Guided by these insights, we build \sysname for iterative workloads with reusable sparsity under fixed matrix values, denoted \texttt{fixedA} as in constant-operator linear solves, or in-place value updates, denoted \texttt{updatedA} as in nonlinear and self-consistent-field iterations. On GPUs, a Roofline-guided heuristic inspects only matrix dimensions and nonzero count to route compute-bound matrices to \inteight emulation and leave memory-bound ones on native FP64 without detailed profiling.
As previewed in \cref{fig:teaser}, across all 1,227 non-complex SuiteSparse matrices with at least $10^5$ numeric nonzeros on RTX~4090 and 5090, \sysname exceeds GPU FP64 peaks on 517 compute-bound matrices with $1.70\times$--$2.27\times$ geomean speedups over four native libraries under \texttt{fixedA}, reaches $1.25\times$--$2.04\times$ overall via backend routing, and stays faster under \texttt{updatedA}.
In ChFSI and Jacobi-PCG case studies at $10^{-10}$ tolerance, \sysname preserves native convergence and converts kernel speedups into end-to-end solver gains; on Ascend~910B3, it enables accurate FP64 \spmm without native FP64 hardware.

\smallskip
\noindent\textbf{Contributions.} This paper makes three contributions:\par\nobreak
\begin{itemize}[leftmargin=*,nosep,beginpenalty=10000]
  \item \textbf{Analytical Model (\cref{sec:modeling}).} We model sparse FP64 emulation via a dual-level Roofline that captures L2 and DRAM walls and derives a lightweight router between emulation and native FP64.
  \item \textbf{Memory-Hierarchy Co-Design (\cref{sec:design}).} We design an \inteight FP64 \spmm pipeline combining 8-byte positional slicing, cyclic cache streaming to reduce DRAM traffic, and multi-row register reuse against the L2 wall.
  \item \textbf{Cross-Architecture Backends (\cref{sec:impl}).} We map this unified design to Ada/Blackwell GPUs and Ascend~910B3 NPUs, accelerating low-FP64 GPUs and enabling accurate on-device FP64 \spmm without native FP64 hardware.
\end{itemize}

\section{Background and Motivation}
\label{sec:background}

This section examines the cross-precision throughput asymmetry of modern AI-centric accelerators (\cref{sec:bg_asymmetry}) and explains why extending FP64 emulation from dense GEMM to irregular \spmm favors positional slicing and introduces new memory-hierarchy bottlenecks (\cref{sec:bg_emulation}).

\subsection{Throughput Asymmetry and FP64 \spmm}
\label{sec:bg_asymmetry}

AI-centric accelerators sharply lower native FP64 compute relative to memory bandwidth, pushing many irregular \spmm workloads from memory-bound to compute-bound.
In the classical Roofline model~\cite{williams2009roofline}, this crossover depends on each accelerator's \emph{FP64 ridge point}, defined as peak native FP64 throughput divided by memory bandwidth (\cref{tab:hw_asymmetry}): workloads below this ridge are memory-bound, whereas those above it are bound by native FP64 compute.
For wide-RHS FP64 \spmm on a square matrix with mean row degree $\bar{d}$, reading $A$ amortizes across $N$ columns.
The remaining $16$ bytes per output element for reading $B$ and writing $C$ against $2\bar{d}$ FLOPs give an arithmetic intensity of roughly $\bar{d}/8\text{ FLOP/B}$.

Comparing $\bar{d}/8$ against the three hardware regimes in \cref{tab:hw_asymmetry} clarifies where native FP64 bottlenecks emerge.
On \emph{high-FP64 datacenter GPUs} (A100, H200), high FP64 ridge points keep irregular sparse kernels memory-bound unless $\bar{d}$ exceeds dozens to over a hundred.
On \emph{low-FP64 AI-first GPUs} (RTX~4090/5090, B300, MI455X), higher bandwidth and low-precision arrays paired with narrow native FP64 pull the ridge point near or below $1\text{ FLOP/B}$, and down to ${\approx}0.2\text{ FLOP/B}$ on hyperscale chips.
Scientific operators from 3D finite-element meshes and quantum Hamiltonians commonly carry tens of nonzeros per row, so $\bar{d}/8$ sits well above these ridges and moves \spmm into the native-FP64 compute-bound regime.
Finally, \emph{no-FP64 AI accelerators} such as TPU~v6e, Gaudi~3, and Ascend~910B3 pair systolic or separate matrix-vector arrays with large on-chip SRAM or L2 caches and omit FP64 hardware; Huawei's CANN software stack on Ascend~910B3 therefore provides no native FP64 \spmm.

\subsection{FP64 Emulation for Irregular \spmm}
\label{sec:bg_emulation}

As hardware shifts toward the low-FP64 and no-FP64 regimes in \cref{tab:hw_asymmetry}, software emulation on low-precision matrix engines offers a principled way to recover higher precision, from FP32 approximation on Ascend Cube units~\cite{xue2025sgemmcube} to FP64 execution on GPUs and NPUs.
Existing dense GEMM emulators fall into two families.
\emph{Positional slicing}, built on \inteight Ozaki Scheme~I~\cite{ozaki2012eft,ootomo2024dgemm}, aligns entries under shared row and column exponents into radix-256 signed bytes and accumulates only the significant high-order slice pairs.
\emph{Residue number systems}, or Ozaki Scheme~II~\cite{ozaki2025ozaki2,uchino2025gemmul8,uchino2026fp8,mazumder2026fp64,matsuoka2026ozaki25}, instead evaluate modular products followed by CRT reconstruction.

RNS minimizes matrix instructions on large dense GEMMs, but three sparse and hardware factors favor 8-slice \inteight positional slicing for irregular \spmm:
\begin{itemize}[leftmargin=*,nosep]
  \item \textbf{Native 8-byte footprint and zero CRT overhead.} Modular encoding and CRT reconstruction fail to amortize at modest RHS widths or under tiled streaming~\cite{mazumder2026fp64}, and reaching FP64 precision requires 16--18 byte-sized residues that roughly double encoded-$B$ traffic. By contrast, eight radix-256 bytes preserve full FP64 significand precision inside the exact 8-byte FP64 footprint with no reconstruction barrier.
  \item \textbf{Cross-architecture exact \intthirtytwo accumulation.} Unlike current FP8 tensor units with narrowed internal accumulators~\cite{mazumder2026fp64}, \inteight matrix engines across our evaluated GPUs, Ascend NPUs, and datacenter targets such as MI455X and TPU~v6e share exact \intthirtytwo accumulation and support one portable arithmetic core.
  \item \textbf{Direct dynamic-range visibility.} Unlike modular residues that obscure operand magnitudes until reconstruction, shared row and column exponents provide direct scaling bounds for overflow safety and lightweight runtime error checks.
\end{itemize}

Even with compact 8-slice encoding, however, extending FP64 emulation from dense GEMM to irregular \spmm faces two memory-hierarchy challenges.
First, irregular column accesses prevent simple dense blocking: materializing full encoded $B$ up front overflows L2 and evicts to DRAM, which pushes DRAM traffic toward $2\times$ and reproduces the workspace inflation highlighted in system-level emulation critiques~\cite{swirydowicz2026limits}.
Second, feeding irregular rows to matrix engines creates a padding-versus-reuse dilemma: grouping rows introduces zero padding, whereas eliminating padding with unshared single-row kernels hits the L2 cache bandwidth limit.
Quantifying how compute expansion, L2 bandwidth, and L2-to-DRAM evictions interact requires the dual-level performance model developed next.

\section{Dual-Level Emulation Roofline Model}
\label{sec:modeling}

To determine when and how low-precision matrix engines accelerate FP64 \spmm, we extend cache-aware Roofline modeling~\cite{ilic2014carm} to multi-slice sparse emulation.
We first formulate coupled compute, DRAM, and L2 ceilings (\cref{sec:mod_roofline}), derive an analytical regime boundary for backend routing (\cref{sec:mod_taxonomy}), and confirm the L2 wall via cross-generation hardware counters (\cref{sec:mod_l2wall}).

\subsection{Unified Dual-Level Formulation}
\label{sec:mod_roofline}

Classical~\cite{williams2009roofline} and cache-aware Roofline models~\cite{ilic2014carm} bound compute alongside cache and DRAM ceilings, and recent extensions model sparse zero-padding~\cite{gu2026stencil} and dense emulation overhead~\cite{matsuoka2026fp8,matsuoka2026ozaki25} separately.
Because emulated FP64 \spmm couples both effects, we formulate a unified dual-level Roofline in effective FP64 throughput that captures compute expansion, L2 reuse, and L2-to-DRAM evictions.

\smallskip
\noindent\textbf{Execution Abstraction.} We model a three-stage multi-slice \spmm pipeline for iterative workloads with reusable sparsity in $A$ and fresh dense $B$:
(i)~$A$'s sparsity pattern is packed once into $r$-row panels, with $r{=}8$ on GPUs and $r{=}16$ on NPUs, that share active column indices at padding ratio $\rho_r = \text{packed slots}/\nnz \ge 1$; nonzeros are encoded in 8 bytes and either reused under \texttt{fixedA} or refreshed in place under \texttt{updatedA};
(ii)~each call encodes fresh FP64 $B$ online into 8-byte slices that stay L2-resident when small or evict to DRAM via extra writes and reloads when exceeding cache capacity;
(iii)~the matrix kernel loads each encoded $B$ tile into registers, shares it across all $r$ grouped rows over $\alpha{=}54$ active \inteight slice-pair MACs per native FMA after pruning the 10 low-order pairs below FP64 precision, and accumulates to FP64 $C$.

\smallskip
\noindent\textbf{Dual-Level Roofline.} Using the notation in \cref{tab:nomenclature}, we model the attainable effective FP64 throughput $P_{\mathrm{emu}}$ of emulated \spmm on $r$-row panels as the minimum of three ceilings: \inteight integer matrix multiply-accumulate (IMMA) compute, DRAM bandwidth, and L2 cache bandwidth:
\begin{equation}
  P_{\mathrm{emu}}
  = \min\!\left(\frac{P_{\mathrm{IMMA}}}{\alpha \rho_r},\;
                \frac{B_{\mathrm{DRAM}}}{\beta_{\mathrm{DRAM}}}\, I_{\mathrm{DRAM}},\;
                \frac{B_{\mathrm{L2}}}{\beta_{\mathrm{L2}}}\, I_{\mathrm{L2}}\right).
  \label{eq:dual_roofline}
\end{equation}
On $r$-row panels, each native FP64 FMA expands into $\alpha\rho_r$ \inteight IMMA operations and caps effective compute at $P_{\mathrm{IMMA}} / (\alpha\rho_r)$.
For each memory level $\ell \in \{\mathrm{DRAM}, \mathrm{L2}\}$, native FP64 work $W_{\mathrm{FP64}} = 2\,\nnz\,N$ gives native arithmetic intensity $I_{\ell} = W_{\mathrm{FP64}} / M_{\mathrm{FP64}}^{\ell}$ and emulated-to-native traffic ratio $\beta_{\ell} = M_{\mathrm{Emu}}^{\ell} / M_{\mathrm{FP64}}^{\ell}$; moving $\beta_{\ell}\times$ as many bytes per native FLOP bounds effective throughput by $(B_{\ell}/\beta_{\ell}) I_{\ell}$.

\smallskip
\noindent\textbf{DRAM Ceiling.} To instantiate the DRAM term in \cref{eq:dual_roofline}, we evaluate native FP64 CSR intensity $I_{\mathrm{DRAM}}(N)$ and its wide-$N$ limit:
\begin{equation}
  I_{\mathrm{DRAM}}(N) = \frac{2\,\nnz\,N}{12\,\nnz + 8(m+k)N},
  \quad
  \lim_{N \to \infty} I_{\mathrm{DRAM}}(N) = \frac{\bar{d}_{\mathrm{eff}}}{8}.
  \label{eq:finite_n_intensity}
\end{equation}
The numerator is native work $W_{\mathrm{FP64}} = 2\,\nnz\,N$, and the denominator is minimum CSR traffic: $12\,\nnz$~bytes read from $A$, $8kN$~bytes read from $B$, and $8mN$~bytes written to $C$.
As $N$ grows, reading $A$ amortizes out and intensity approaches $\bar{d}_{\mathrm{eff}}/8$, where the effective harmonic degree $\bar{d}_{\mathrm{eff}} = 2\,\nnz/(m+k)$ reduces to mean row degree $\bar{d}$ on square matrices.
Relative to this ideal CSR baseline, $\beta_{\mathrm{DRAM}}$ captures extra DRAM traffic from column-exponent scans, encoded-$B$ L2-to-DRAM evictions, and in-place $A$-refreshes under \texttt{updatedA}.

\begin{table}[t]
\centering
\caption{Key symbols in our dual-level Roofline model.}
\label{tab:nomenclature}
\footnotesize
\renewcommand{\arraystretch}{1.02}
\setlength{\tabcolsep}{8.0pt}
\begin{tabular}{@{}ll@{}}
\toprule
\textbf{Symbol} & \textbf{Definition} \\
\midrule
$m, k, \nnz, N$ & Rows, cols, nonzeros of $A$, RHS width \\
$\bar{d}_{\mathrm{eff}}$ & Effective harmonic degree $2\,\nnz/(m+k)$ \\
$\alpha$ & Active slice-product multiplier ($54$) \\
$\rho_r$ ($\rho_8, \rho_{16}$) & Padding ratio ($\text{slots}/\nnz \ge 1$), $r$-row panel \\
$\beta_{\mathrm{DRAM}}, \beta_{\mathrm{L2}}$ & Emulated-to-native DRAM and L2 traffic ratio \\
$I_{\mathrm{DRAM}}, I_{\mathrm{L2}}$ & Native FP64 DRAM and L2 intensity (FLOP/B) \\
$P_{\mathrm{FP64}}, P_{\mathrm{IMMA}}$ & Peak native FP64 and \inteight IMMA throughput \\
$B_{\mathrm{DRAM}}, B_{\mathrm{L2}}$ & Sustained DRAM and L2 bandwidth ceilings \\
\bottomrule
\end{tabular}
\end{table}

\smallskip
\noindent\textbf{L2 Cache Ceiling.} Sharing each 8-byte $B$ entry across $r$ grouped rows bounds effective L2 throughput $P_{\mathrm{L2}}(\rho_r) = (B_{\mathrm{L2}}/\beta_{\mathrm{L2}}) I_{\mathrm{L2}}$ and L2 traffic ratio $\beta_{\mathrm{L2}}(\rho_r)$ as:
\begin{equation}
  P_{\mathrm{L2}}(\rho_r) \approx \frac{2 B_{\mathrm{L2}}}{8\rho_r / r + c_A / N_{\mathrm{tile}}},
  \qquad
  \beta_{\mathrm{L2}}(\rho_r) \approx \frac{\rho_r}{r} + \frac{c_A}{8 N_{\mathrm{tile}}}.
  \label{eq:l2_analytic}
\end{equation}
Here $I_{\mathrm{L2}} = 2/8 = 0.25\text{ FLOP/B}$ normalizes traffic to the idealized unshared-$B$ single-row baseline of $2$ FLOPs per $8$~bytes of $B$ from L2; this reference cancels in $P_{\mathrm{L2}}$, so $\beta_{\mathrm{L2}} < 1$ directly marks breaking the single-row L2 wall, while writing $C$ adds a minor $8/\bar{d}$~bytes/nnz for $\bar{d}_{\mathrm{eff}} \ge 16$.
Sharing each 8-byte $B$ entry across $r$ rows in registers lowers $B$ fetches to $8\rho_r / r$~bytes per nonzero, and reading compact encoded $A$ at $c_A \approx 12$--$20$~bytes/nnz across an effective L2 RHS tile width $N_{\mathrm{tile}}$ adds $c_A / N_{\mathrm{tile}}$~bytes per nonzero.
On GPUs, $r{=}8$ and $N_{\mathrm{tile}}{=}32$ because two $16$-column warps per thread block share the same $A$ panel through L1/read-only cache; on Ascend~910B3, $r{=}16$ and $N_{\mathrm{tile}}{=}128$.

On RTX~4090 and RTX~5090, dividing $P_{\mathrm{IMMA}}$ by $\alpha\rho_8$ still leaves effective compute more than $4\times$ above native FP64 under typical scientific padding, and past $7\times$ on low-padding meshes.
Because $\alpha$ does not appear in either bandwidth ceiling, further cutting slice count yields no speedup once compute sits above the memory roofs.
Instead, \cref{eq:dual_roofline} reduces performance to the two memory terms: DRAM traffic determines which matrices can beat native FP64 and requires avoiding L2-to-DRAM evictions of encoded $B$ to keep $\beta_{\mathrm{DRAM}}$ low, while L2 traffic requires trading modest padding $\rho_8$ for multi-row register reuse to push $\beta_{\mathrm{L2}} < 1$.

\subsection{DRAM Regime Boundary and Routing}
\label{sec:mod_taxonomy}

To separate compute-bound from memory-bound matrices without runtime profiling, we derive an asymptotic DRAM crossover where \cref{eq:dual_roofline}'s DRAM ceiling exceeds native FP64 peak $P_{\mathrm{FP64}}$ and use it as a static routing rule before preprocessing.

From \cref{eq:dual_roofline,eq:finite_n_intensity}, the wide-$N$ DRAM ceiling beats $P_{\mathrm{FP64}}$ when $(B_{\mathrm{DRAM}}/\beta_{\mathrm{DRAM}})(\bar{d}_{\mathrm{eff}}/8) > P_{\mathrm{FP64}}$, which yields the critical degree:
\begin{equation}
  \bar{d}_{\mathrm{crit}} = 8\,\beta_{\mathrm{DRAM}}\,\frac{P_{\mathrm{FP64}}}{B_{\mathrm{DRAM}}},
  \label{eq:hbm_threshold}
\end{equation}
where $P_{\mathrm{FP64}}/B_{\mathrm{DRAM}}$ is the FP64 ridge point (\cref{tab:hw_asymmetry}).
When encoded $B$ overflows L2, online emulation reads FP64 $B$, writes and reloads encoded $B$, and writes FP64 $C$.
Across sparse graphs, $\beta_{\mathrm{DRAM}}$ therefore falls in $[1.4, 2.0]$, from ${\approx}1.4$ under partial L2 reuse to $1.7$--$2.0$ under full L2 eviction.
Substituting this range into \cref{eq:hbm_threshold} puts the wide-$N$ crossover at $14.3$--$20.5$ on RTX~4090 and $10.3$--$14.7$ on RTX~5090; once finite-$N$ CSR traffic and sustained native \spmm throughput are included, a single threshold $\bar{d}_{\mathrm{crit}} = 16$ tracks the empirical crossover across $N{=}64$--$512$.
Because \cref{eq:hbm_threshold} is hardware-parametric, it generalizes across \cref{tab:hw_asymmetry}: high-FP64 GPUs such as A100 and H200 give $\bar{d}_{\mathrm{crit}} \approx 54$--$224$ and keep sparse workloads on native FP64, low-FP64 hyperscale GPUs such as MI455X and B300 pull $\bar{d}_{\mathrm{crit}}$ down to $2$--$3$ up to compute and L2 ceilings, and no-FP64 NPUs set $\bar{d}_{\mathrm{crit}}{=}0$ with no native fallback.

Under full L2 eviction with strip-fused exponent scanning, reading FP64 $B$, writing and reloading encoded $B$, and writing $C$ gives wide-$N$ DRAM expansion $\beta_{\mathrm{DRAM}} = (3k+m)/(k+m)$.
This ratio stays at most $2.0$ on square matrices ($k{=}m$) but rises to $\beta_{\mathrm{DRAM}} \ge 2.6$ when $k \ge 4m$, where small $m$ also limits row-panel parallelism; wide-rectangular operators with $k \ge 4m$ are therefore treated as memory-bound.
Inspecting only $(m, k, \nnz)$ in $O(1)$ time, our router classifies each matrix into predicted \textbf{Compute-Bound (CB)} or \textbf{Memory-Bound (MB)} regimes:
\begin{equation}
  \mathrm{Route}(m,k,\nnz) =
  \begin{cases}
    \text{\sysname (CB)}, &\!\!\! \bar{d}_{\mathrm{eff}} \ge \bar{d}_{\mathrm{crit}},\; k < 4m, \\
    \text{Native FP64 (MB)}, &\!\!\! \text{otherwise},
  \end{cases}
  \label{eq:routing_rule}
\end{equation}
where $\bar{d}_{\mathrm{eff}} = 2\,\nnz/(m+k)$ and $\bar{d}_{\mathrm{crit}}{=}16$ on RTX~4090 and 5090 sends MB matrices to native \texttt{cuSPARSE}.
On no-FP64 NPUs where native FP64 is absent, \cref{eq:dual_roofline} still determines execution through 16-row packing and on-chip caching.

\subsection{L2 Bandwidth Wall and Multi-Row Reuse}
\label{sec:mod_l2wall}

Even after clearing DRAM bandwidth, eliminating zero padding with unshared single-row kernels hits the L2 cache bandwidth limit; multi-row register reuse is required to break this ceiling.
Specifically, \cref{eq:l2_analytic} predicts that an unshared single-row schedule ($\beta_{\mathrm{L2}}{=}1$, $I_{\mathrm{L2}}{=}0.25\text{ FLOP/B}$) caps effective throughput at $0.25\,B_{\mathrm{L2}}$, which pins it near or below native FP64, whereas grouped multi-row reuse must trade extra padding for $\beta_{\mathrm{L2}} < 1$.
To test this prediction with hardware counters, we run a controlled cross-generation microbenchmark comparing ungrouped 8-row packing against an \inteight single-row adaptation~\cite{matsuoka2026fp8} that maps one row's eight slices across the 8-wide axis of NVIDIA's $16{\times}8{\times}32$ \inteight Tensor Core instruction (\texttt{mma.m16n8k32}).

\begin{table}[t]
\centering
\caption{Cross-generation GPU L2-wall diagnostics (ungrouped CSR, $N{=}128$, \texttt{fixedA}) via matched Nsight Compute (NCU) L2 counters.}
\label{tab:l2_wall}
\scriptsize
\renewcommand{\arraystretch}{1.0}
\setlength{\tabcolsep}{2.2pt}
\begin{tabular}{@{}llr@{\hspace{5pt}}cr@{\hspace{5pt}}cr@{}}
\toprule
\multirow{2}{*}{\textbf{Matrix}} & \multirow{2}{*}{\textbf{Kernel}} & \multirow{2}{*}{\textbf{IMMA}} & \multicolumn{2}{c}{\textbf{RTX~4090 (Ada)}} & \multicolumn{2}{c}{\textbf{RTX~5090 (Blackwell)}} \\
\cmidrule(r{4pt}){4-5}\cmidrule{6-7}
 & & & \textbf{L2 (GB/TB/s)} & \textbf{ms} & \textbf{L2 (GB/TB/s)} & \textbf{ms} \\
\midrule
\texttt{appu} & 1-row (unshared) & 4.18M   & 1.95/4.56 & 0.448 & 1.95/6.40 & 0.319 \\
($\rho_8{=}7.55$) & 8-row grouped & 23.60M  & 1.99/4.57 & 0.456 & 2.00/6.05 & 0.359 \\
 & Native                       & --      & 1.94/4.50 & 0.434 & 1.93/6.45 & 0.303 \\
\midrule
\texttt{JP} & 1-row (unshared)   & 30.18M  & 13.62/4.24 & 3.338 & 13.73/5.77 & 2.441 \\
($\rho_8{=}4.74$) & 8-row grouped & 109.86M & 8.75/4.56  & \textbf{2.016} & 8.58/5.73 & \textbf{1.545} \\
 & Native                       & --      & 12.91/4.32 & 2.995 & 13.40/6.53 & 2.062 \\
\bottomrule
\end{tabular}
\end{table}

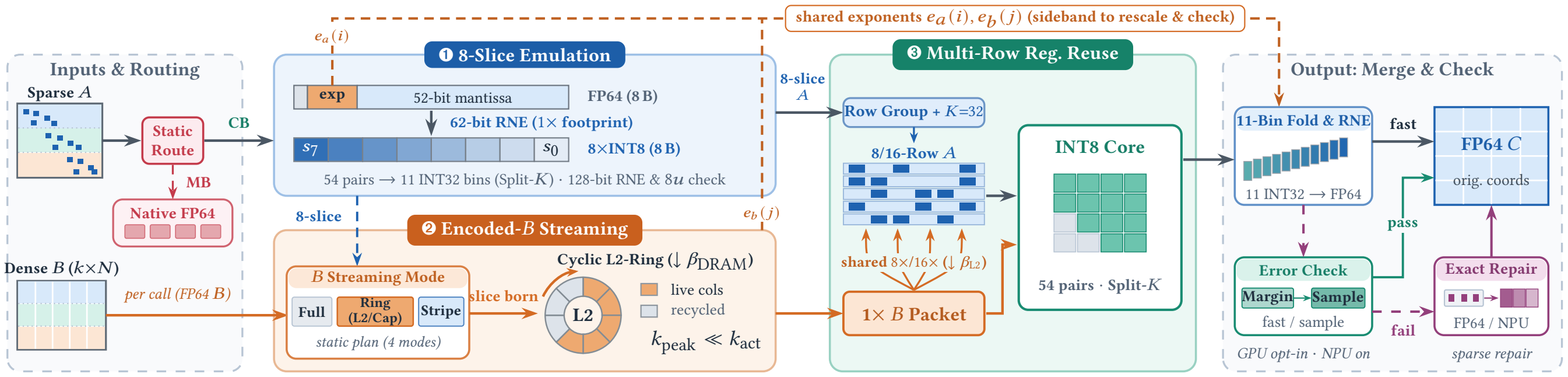
\begin{figure*}[t]
\centering
\resizebox{\textwidth}{!}{\begin{tikzpicture}[
  x=1cm, y=1cm,
  font=\scriptsize,
  arr/.style={-{Stealth[length=1.9mm,width=1.3mm]}, line width=0.8pt, draw=pInk!80},
  oarr/.style={-{Stealth[length=1.8mm,width=1.25mm]}, line width=0.8pt, draw=pAmber},
  earr/.style={-{Stealth[length=1.6mm,width=1.1mm]}, line width=0.75pt, densely dashed, draw=pAmber!90!black},
  sarr/.style={-{Stealth[length=1.5mm,width=1.05mm]}, line width=0.7pt, densely dashed, draw=pSteel},
  parr/.style={-{Stealth[length=1.7mm,width=1.2mm]}, line width=0.75pt, dashed, draw=pPlum},
  zone/.style={rounded corners=4pt, line width=0.65pt},
  iobox/.style={rounded corners=4pt, line width=0.6pt, dashed, draw=pBorder, fill=z1Bg!45!white},
  hdr/.style={rounded corners=2.5pt, inner xsep=4.5pt, inner ysep=2.0pt, font=\scriptsize\bfseries, text=white}
]
  \draw[iobox] (0.05, 0.34) rectangle (2.65, 3.84);
  \node[font=\scriptsize\bfseries, text=pMuted] at (1.35, 3.66) {Inputs \& Routing};

  \draw[zone, draw=z4Bd, fill=z4Bg] (3.00, 2.28) rectangle (8.55, 3.84);
  \node[hdr, fill=z4Hdr] at (5.775, 3.84) {\ding{202}~8-Slice Emulation};

  \draw[zone, draw=z2Bd, fill=z2Bg] (3.00, 0.34) rectangle (8.55, 1.90);
  \node[hdr, fill=z2Hdr] at (5.775, 1.90) {\ding{203}~Encoded-$B$ Streaming};

  \draw[zone, draw=z3Bd, fill=z3Bg] (9.15, 0.34) rectangle (13.20, 3.84);
  \node[hdr, fill=z3Hdr] at (11.175, 3.84) {\ding{204}~Multi-Row Reg.\ Reuse};

  \draw[iobox] (13.50, 0.34) rectangle (17.25, 3.84);
  \node[font=\scriptsize\bfseries, text=pMuted] at (15.375, 3.66) {Output: Merge \& Check};

  \node[font=\tiny\bfseries, text=pInk] at (0.63, 3.41) {Sparse $A$};
  \draw[pInk!70, line width=0.6pt, fill=white] (0.16, 2.48) rectangle (1.10, 3.30);
  \fill[pSteelLt] (0.17, 3.03) rectangle (1.09, 3.29);
  \fill[pSageLt]  (0.17, 2.76) rectangle (1.09, 3.02);
  \fill[pAmberLt] (0.17, 2.49) rectangle (1.09, 2.75);
  \draw[pBorder, densely dotted] (0.17, 3.03) -- (1.09, 3.03);
  \draw[pBorder, densely dotted] (0.17, 2.76) -- (1.09, 2.76);
  \foreach \x/\y in {
    0.23/3.18, 0.34/3.16, 0.46/3.11, 0.31/3.06, 0.54/3.05,
    0.47/2.92, 0.60/2.89, 0.72/2.83, 0.55/2.79, 0.81/2.79,
    0.71/2.65, 0.83/2.63, 0.94/2.56, 0.78/2.52, 0.98/2.52
  } {
    \fill[pSteel] (\x,\y) rectangle ++(0.062,0.055);
  }

  \node[draw=pltRose, fill=pltRoseBg, rounded corners=2.2pt, line width=0.65pt, inner xsep=2.8pt, inner ysep=2.6pt, align=center, font=\tiny\bfseries, text=pltRose] (rt) at (1.88, 2.89) {Static\\Route};
  \draw[arr] (1.10, 2.89) -- (rt.west);

  \draw[pltRose!80, fill=pltRoseBg!70, rounded corners=3pt, line width=0.6pt] (1.22, 1.72) rectangle (2.54, 2.24);
  \node[font=\tiny\bfseries, text=pltRose] at (1.88, 2.09) {Native FP64};
  \foreach \i in {0,...,3} {
    \fill[pltRose!45, draw=pltRose!75, line width=0.3pt, rounded corners=0.5pt] (1.35 + \i*0.28, 1.81) rectangle ++(0.22, 0.15);
  }
  \draw[-{Stealth[length=1.4mm,width=1.0mm]}, semithick, densely dashed, draw=pltRose]
    (rt.south) -- node[right=1.0pt, font=\tiny\bfseries, text=pltRose] {MB} (1.88, 2.24);

  \node[font=\tiny\bfseries, text=pInk] at (0.65, 1.47) {Dense $B$ ($k{\times}N$)};
  \draw[pInk!70, line width=0.6pt, fill=white] (0.16, 0.58) rectangle (1.14, 1.34);
  \fill[pSteelLt] (0.17, 1.09) rectangle (1.13, 1.33);
  \fill[pSageLt]  (0.17, 0.84) rectangle (1.13, 1.08);
  \fill[pAmberLt] (0.17, 0.59) rectangle (1.13, 0.83);
  \foreach \x in {0.36, 0.55, 0.74, 0.93} {\draw[white, line width=0.5pt] (\x, 0.59) -- (\x, 1.33);}
  \draw[pBorder, densely dotted] (0.17, 1.09) -- (1.13, 1.09);
  \draw[pBorder, densely dotted] (0.17, 0.84) -- (1.13, 0.84);

  \draw[arr]  (rt.east) -- node[above=0.5pt, font=\tiny\bfseries, text=pSage!90!black] {CB} (3.00, 2.89);
  \draw[oarr] (1.14, 0.96) -- node[above=0.5pt, pos=0.39, font=\tiny\itshape, text=pAmber!90!black] {per call (FP64 $B$)} (3.16, 0.96);

  \draw[pInk!65, fill=pGray]    (3.22, 3.24) rectangle (3.37, 3.50);
  \draw[pInk!65, fill=pAmberMd] (3.37, 3.24) rectangle (3.92, 3.50);
  \draw[pInk!65, fill=pSteelLt] (3.92, 3.24) rectangle (6.26, 3.50);
  \node[font=\tiny\bfseries, text=pInk] at (3.645, 3.37) {exp};
  \node[font=\tiny, text=pInk]          at (5.09, 3.37) {52-bit mantissa};
  \node[anchor=west, font=\tiny\bfseries, text=pMuted] at (6.36, 3.37) {FP64 (8\,B)};

  \draw[earr] (3.645, 3.50) -- (3.645, 4.24) -- (14.12, 4.24) -- (14.12, 3.26);
  \draw[line width=0.75pt, densely dashed, draw=pAmber!90!black] (8.40, 1.90) -- (8.40, 4.24);
  \node[font=\fontsize{4.8}{5.2}\selectfont\bfseries, text=pAmber!90!black, fill=white, inner sep=0.5pt] at (3.645, 4.04) {$e_a(i)$};
  \node[font=\fontsize{4.8}{5.2}\selectfont\bfseries, text=pAmber!90!black, fill=white, inner sep=0.5pt] at (8.40, 2.09) {$e_b(j)$};
  \node[draw=pAmber, fill=white, rounded corners=1.8pt, inner xsep=3.2pt, inner ysep=1.2pt, font=\tiny\bfseries, text=pAmber!90!black] at (11.20, 4.24) {shared exponents $e_a(i), e_b(j)$ (sideband to rescale \& check)};

  \draw[arr] (4.74, 3.22) -- node[right=2.5pt, font=\tiny\bfseries, text=pSteel] {62-bit RNE ($1\times$ footprint)} (4.74, 2.94);
  \foreach \i/\pct in {0/92,1/80,2/68,3/56,4/44,5/32,6/22,7/12} {
    \draw[pInk!60, fill=pSteel!\pct!white] (3.22 + \i*0.38, 2.66) rectangle ++(0.38, 0.26);
  }
  \node[font=\tiny\bfseries, text=white] at (3.41, 2.79) {$s_7$};
  \node[font=\tiny\bfseries, text=pInk]  at (6.07, 2.79) {$s_0$};
  \node[anchor=west, font=\tiny\bfseries, text=pSteel] at (6.36, 2.79) {8$\times$INT8 (8\,B)};

  \node[font=\tiny, text=pMuted] at (5.775, 2.45) {54 pairs $\to$ 11 \intthirtytwo bins (Split-$K$) $\cdot$ 128-bit RNE \& $8u$ check};

  \draw[sarr] (3.92, 2.28) -- node[left=1.5pt, pos=0.28, font=\tiny\bfseries, text=pSteel] {8-slice} (3.92, 1.50);

  \draw[arr] (8.55, 3.20) -- node[above=0.5pt, pos=0.40, align=center, font=\fontsize{4.9}{5.3}\selectfont\bfseries, text=pSteel] {8-slice\\$A$} (9.30, 3.20);

  \draw[pAmber!85, fill=white, rounded corners=3pt, line width=0.65pt] (3.14, 0.48) rectangle (5.16, 1.50);
  \fill[pAmberLt!90, rounded corners=2.5pt] (3.16, 1.26) rectangle (5.14, 1.48);
  \node[font=\tiny\bfseries, text=pAmber!90!black] at (4.15, 1.37) {$B$ Streaming Mode};
  \fill[pGray!75, draw=pBorder, line width=0.35pt, rounded corners=0.7pt] (3.20, 0.84) rectangle (3.64, 1.16);
  \node[font=\fontsize{4.7}{5.2}\selectfont\bfseries, text=pInk] at (3.42, 1.00) {Full};
  \fill[pAmberMd, draw=pAmber, line width=0.45pt, rounded corners=0.7pt] (3.70, 0.84) rectangle (4.54, 1.16);
  \node[font=\fontsize{4.4}{4.7}\selectfont\bfseries, align=center, text=pInk] at (4.12, 1.00) {Ring\\[-0.5pt](L2/Cap)};
  \fill[pSteelLt, draw=pSteel!80, line width=0.35pt, rounded corners=0.7pt] (4.60, 0.84) rectangle (5.10, 1.16);
  \node[font=\fontsize{4.7}{5.2}\selectfont\bfseries, text=pInk] at (4.85, 1.00) {Stripe};
  \node[font=\fontsize{4.8}{5.3}\selectfont\itshape, text=pMuted] at (4.15, 0.65) {static plan (4 modes)};

  \draw[oarr] (5.16, 0.98) -- node[above=0.4pt, font=\tiny\bfseries, text=pAmber] {slice born} (5.92, 0.98);

  \node[font=\tiny\bfseries, text=pInk] at (7.22, 1.56) {Cyclic L2-Ring ($\downarrow\beta_{\mathrm{DRAM}}$)};
  \def\rx{6.42}
  \def\ry{0.96}
  \def\rin{0.21}
  \def\rout{0.42}
  \foreach \k/\col in {0/pAmberMd, 1/pAmberMd, 2/pAmberMd, 3/pAmberMd, 4/pAmberMd, 5/pGray, 6/pGray, 7/pGray} {
    \pgfmathsetmacro{\a}{90 - \k*45}
    \pgfmathsetmacro{\b}{90 - (\k+1)*45}
    \filldraw[fill=\col, draw=pInk!55, line width=0.45pt]
      ({\rx + \rin*cos(\a)}, {\ry + \rin*sin(\a)})
      -- ({\rx + \rout*cos(\a)}, {\ry + \rout*sin(\a)})
      arc[start angle=\a, end angle=\b, radius=\rout]
      -- ({\rx + \rin*cos(\b)}, {\ry + \rin*sin(\b)})
      arc[start angle=\b, end angle=\a, radius=\rin] -- cycle;
  }
  \node[font=\scriptsize\bfseries, text=pInk] at (\rx, \ry) {L2};
  \draw[-{Stealth[length=1.3mm,width=0.95mm]}, line width=0.8pt, draw=pAmber]
    ({\rx + 0.49*cos(155)}, {\ry + 0.49*sin(155)}) arc[start angle=155, end angle=96, radius=0.49];

  \fill[pAmberMd, draw=pInk!50] (7.06, 1.18) rectangle ++(0.18, 0.13);
  \node[anchor=west, font=\tiny, text=pInk] at (7.28, 1.245) {live cols};
  \fill[pGray, draw=pInk!50]   (7.06, 0.94) rectangle ++(0.18, 0.13);
  \node[anchor=west, font=\tiny, text=pMuted] at (7.28, 1.005) {recycled};
  \node[anchor=west, font=\scriptsize\bfseries, text=pInk] at (7.06, 0.66) {$k_{\mathrm{peak}} \ll k_{\mathrm{act}}$};

  \draw[oarr] (8.55, 0.98) -- (9.30, 0.98);

  \draw[pHdr!65, fill=pSteelLt!80, rounded corners=2.2pt, line width=0.6pt] (9.30, 3.04) rectangle (10.86, 3.36);
  \node[font=\fontsize{5.1}{5.6}\selectfont\bfseries, text=pHdr] at (10.08, 3.20) {Row Group + $K{=}32$};
  \draw[-{Stealth[length=1.2mm,width=0.9mm]}, semithick, draw=pSteel] (10.08, 3.04) -- (10.08, 2.86);

  \node[font=\tiny\bfseries, text=pSteel] at (10.08, 2.76) {8/16-Row $A$};
  \foreach \r in {0,...,4} {
    \fill[pSteelLt, draw=pSteel!45, line width=0.35pt] (9.30, 2.52 - \r*0.14) rectangle (10.86, 2.64 - \r*0.14);
  }
  \foreach \r/\c in {0/0,0/2,0/5, 1/0,1/1,1/5, 2/1,2/3,2/4, 3/0,3/3,3/5, 4/1,4/2,4/4} {
    \fill[pSteel] (9.36 + \c*0.245, 2.535 - \r*0.14) rectangle ++(0.175, 0.09);
  }

  \draw[pAmber, fill=pAmberLt, rounded corners=2pt, line width=0.7pt] (9.30, 0.74) rectangle (10.86, 1.22);
  \node[font=\scriptsize\bfseries, text=pAmber!85!black] at (10.08, 0.98) {1$\times$ $B$ Packet};

  \foreach \x in {9.55, 9.90, 10.26, 10.61} {
    \draw[-{Stealth[length=1.4mm,width=1.0mm]}, semithick, draw=pAmber]
      (10.08, 1.24) .. controls (\x, 1.52) .. (\x, 1.92);
  }
  \node[fill=z3Bg, inner sep=0.6pt, font=\fontsize{4.8}{5.3}\selectfont\bfseries, text=pAmber!90!black] at (10.08, 1.54) {shared $8\times$/$16\times$ ($\downarrow\beta_{\mathrm{L2}}$)};

  \draw[pSage, fill=white, rounded corners=3pt, line width=0.75pt] (11.24, 1.02) rectangle (13.04, 3.06);
  \node[font=\scriptsize\bfseries, text=pSage!90!black] at (12.14, 2.82) {\inteight Core};
  \foreach \r in {0,...,3} {
    \foreach \c in {0,...,3} {
      \pgfmathtruncatemacro{\s}{\r+\c}
      \ifnum\s<2
        \fill[pGray, draw=pBorder, line width=0.3pt] (11.63 + \c*0.26, 1.66 + \r*0.22) rectangle ++(0.24, 0.20);
      \else
        \fill[pSageMd, draw=pSage, line width=0.3pt] (11.63 + \c*0.26, 1.66 + \r*0.22) rectangle ++(0.24, 0.20);
      \fi
    }
  }
  \node[font=\tiny\bfseries, text=pMuted] at (12.14, 1.28) {54 pairs $\cdot$ Split-$K$};

  \draw[arr]  (10.88, 2.28) -- (11.22, 2.28);
  \draw[oarr] (10.88, 0.98) -- (11.06, 0.98) |- (11.22, 1.74);

  \draw[pSteel!70, fill=white, rounded corners=3pt, line width=0.65pt] (13.63, 2.18) rectangle (15.15, 3.26);
  \fill[pSteelLt!75, rounded corners=2.5pt] (13.65, 3.00) rectangle (15.13, 3.24);
  \node[font=\tiny\bfseries, text=pHdr] at (14.39, 3.12) {11-Bin Fold \& RNE};
  \foreach \b in {0,...,10} {
    \pgfmathsetmacro{\bx}{13.73 + \b*0.106}
    \pgfmathsetmacro{\by}{2.45 + \b*0.026}
    \pgfmathtruncatemacro{\mix}{25 + \b*7}
    \fill[pSteel!\mix!pSageMd, draw=pInk!45, line width=0.25pt] (\bx, \by) rectangle ++(0.088, 0.21);
  }
  \node[font=\tiny, text=pMuted] at (14.39, 2.30) {11 \intthirtytwo $\to$ FP64};

  \draw[pSteel, fill=pSteelLt, line width=0.65pt] (15.84, 2.18) rectangle (17.10, 3.26);
  \foreach \y in {2.45, 2.72, 2.99} {\draw[white, line width=0.5pt] (15.85,\y) -- (17.09,\y);}
  \foreach \x in {16.16, 16.47, 16.79} {\draw[white, line width=0.5pt] (\x,2.19) -- (\x,3.25);}
  \node[font=\scriptsize\bfseries, text=pHdr] at (16.47, 2.86) {FP64 $C$};
  \node[font=\tiny, text=pInk!85] at (16.47, 2.44) {orig.\ coords};

  \draw[arr] (15.15, 2.88) -- node[above=0.5pt, font=\tiny\bfseries, text=pInk] {fast} (15.84, 2.88);

  \draw[pSage, fill=white, rounded corners=3pt, line width=0.65pt] (13.63, 0.74) rectangle (15.15, 1.60);
  \fill[pSageLt!90, rounded corners=2.5pt] (13.65, 1.34) rectangle (15.13, 1.58);
  \node[font=\tiny\bfseries, text=pSage!90!black] at (14.39, 1.46) {Error Check};
  \fill[pSage!35, draw=pSage, line width=0.35pt, rounded corners=0.6pt] (13.71, 1.04) rectangle ++(0.57, 0.22);
  \fill[pSage!60, draw=pSage, line width=0.35pt, rounded corners=0.6pt] (14.48, 1.04) rectangle ++(0.59, 0.22);
  \node[font=\fontsize{4.9}{5.4}\selectfont\bfseries, text=pInk] at (13.995, 1.15) {Margin};
  \node[font=\fontsize{4.9}{5.4}\selectfont\bfseries, text=pInk] at (14.775, 1.15) {Sample};
  \draw[-{Stealth[length=0.95mm,width=0.7mm]}, thin, draw=pSage] (14.28, 1.15) -- (14.48, 1.15);
  \node[font=\tiny, text=pMuted] at (14.39, 0.87) {fast / sample};
  \node[font=\tiny\itshape, text=pMuted] at (14.39, 0.52) {GPU opt-in $\cdot$ NPU on};

  \draw[pPlum, fill=white, rounded corners=3pt, line width=0.65pt] (15.84, 0.74) rectangle (17.10, 1.60);
  \fill[pPlumLt!90, rounded corners=2.5pt] (15.86, 1.34) rectangle (17.08, 1.58);
  \node[font=\tiny\bfseries, text=pPlum!90!black] at (16.47, 1.46) {Exact Repair};
  \draw[pBorder, fill=pGray!45, rounded corners=0.5pt] (15.95, 1.06) rectangle (16.38, 1.24);
  \foreach \x in {16.00, 16.14, 16.27} {\fill[pPlum] (\x, 1.11) rectangle ++(0.06, 0.08);}
  \draw[-{Stealth[length=0.95mm,width=0.7mm]}, thin, draw=pPlum] (16.39, 1.15) -- (16.55, 1.15);
  \foreach \i/\pct in {0/85,1/60,2/38} {
    \fill[pPlum!\pct!white, draw=pPlum, line width=0.25pt] (16.57 + \i*0.142, 1.05) rectangle ++(0.132, 0.20);
  }
  \node[font=\tiny, text=pMuted] at (16.47, 0.87) {FP64 / NPU};
  \node[font=\tiny\itshape, text=pMuted] at (16.47, 0.52) {sparse repair};

  \draw[arr]  (13.06, 2.68) -- (13.63, 2.68);
  \draw[parr] (14.39, 2.18) -- (14.39, 1.60);
  \draw[-{Stealth[length=1.5mm,width=1.05mm]}, line width=0.7pt, draw=pSage]
    (15.15, 1.38) -- (15.49, 1.38) |- node[pos=0.26, font=\tiny\bfseries, text=pSage!90!black, fill=z1Bg!45!white, inner sep=0.6pt] {pass} (15.84, 2.48);
  \draw[parr] (15.15, 1.00) -- node[below=0.5pt, font=\tiny\bfseries, text=pPlum] {fail} (15.84, 1.00);
  \draw[-{Stealth[length=1.7mm,width=1.2mm]}, line width=0.75pt, draw=pPlum] (16.47, 1.60) -- (16.47, 2.18);
\end{tikzpicture}}
\caption{Overall architecture and dataflow of \sysname: lightweight DRAM routing inputs (left; CB = Compute-Bound, MB = Memory-Bound) feed parallel \ding{202}~8-slice emulation and \ding{203}~cache-aware encoded-$B$ streaming converging on \ding{204}~multi-row register reuse, followed by exact 11-bin round-to-nearest-even (RNE) output merging and error checking (right).}
\Description{Architecture diagram of EmuSpMM with two lightweight dashed neutral I/O boundaries flanking three bold colored core subsystem cards, where Card 1 (8-Slice Emulation, top) and Card 2 (Encoded-B Streaming, bottom) are stacked vertically in parallel so Sparse A and Dense B travel straight horizontally with zero detours into Card 3 (Multi-Row Register Reuse). Left I/O (Inputs and Routing) shows Sparse A passing through a Static Route gate (with Memory-Bound bypass to Native FP64 on GPUs) horizontally into Card 1, and Dense B flowing straight horizontally per call into Card 2. Card 1 (8-Slice Emulation, steel blue, top) shows FP64 splitting via 62-bit RNE into 8xINT8 (8 B), an overhead dashed amber sideband carrying shared row and column exponents e_a(i), e_b(j) directly to Output 11-Bin Fold and RNE, and a short vertical dashed 8-slice codec link down to Card 2; encoded A flows straight horizontally into Card 3. Card 2 (Encoded-B Streaming, amber, bottom) connects B Streaming Mode (Full, Ring, Stripe; static plan across 4 modes) horizontally via slice born into Cyclic L2-Ring (k_peak much smaller than k_act), exiting straight horizontally into Card 3. Card 3 (Multi-Row Register Reuse, sage green) unites Row Group + K=32 condensed packing feeding 8/16-Row A, 1x B Packet shared 8x/16x in registers, and the INT8 Core (54 pairs, Split-K). Right I/O (Output: Merge and Check) shows 11-Bin Fold and RNE feeding FP64 C directly on the fast path or via Error Check (Margin to Sample, GPU opt-in and NPU always on) and Exact Repair (FP64 or AIV multi-limb).}
\label{fig:architecture}
\end{figure*}

Hardware counters and full-graph timings reveal a sharp paradox (\cref{tab:l2_wall}).
On irregular \texttt{appu}, single-row packing eliminates over four-fifths of all matrix-multiply instructions and slightly edges past 8-row latency, but still trails native FP64 on both GPUs.
With DRAM traffic near zero, the kernel saturates RTX~4090's sustained L2 ceiling of $4.56\text{ TB/s}$, or $1.14\text{ TF/s}$ effective, and imposes a hard per-MAC latency floor matching sustained native FP64 at ${\approx}1.20\text{ TF/s}$:
\begin{equation}
\begin{aligned}
  t_{\mathrm{L2}}^{\text{1r}} &= \frac{8\text{ B}}{4.56\text{ TB/s}} = 1.75\text{ ps/MAC}, \\[6pt]
  t_{\mathrm{FP64}}           &= \frac{2\text{ FLOP}}{1.20\text{ TF/s}} = 1.67\text{ ps/MAC}.
\end{aligned}
\label{eq:l2_wall}
\end{equation}
On \texttt{JP}, sharing each dense $B$ fragment across eight rows in registers reverses this bottleneck: despite issuing $3.6\times$ more matrix instructions, 8-row reuse cuts hardware-measured L2 traffic by $36\%$--$38\%$ and beats both single-row packing and native FP64 across both GPUs (\cref{tab:l2_wall}).
Evaluating \cref{eq:l2_analytic} at $c_A{=}16$~bytes/nnz and $N_{\mathrm{tile}}{=}32$ yields an ideal 8-row-to-1-row L2 throughput ratio of $8/(\rho_8{+}0.5)$; this predicts $1.53\times$ on \texttt{JP} and $0.99\times$ on \texttt{appu}, matching measured reuse gains and exhaustion closely.
Across both GPUs, NCU hardware counters confirm that all six kernels saturate their respective L2 bandwidth ceilings with DRAM traffic below $5\%$ of L2 volume.

Together, our dual-level Roofline (\cref{eq:dual_roofline,eq:finite_n_intensity,eq:l2_analytic,eq:hbm_threshold,eq:routing_rule}) and cross-generation L2 measurements (\cref{eq:l2_wall}) establish two design imperatives.
First, multi-row register reuse is essential across GPU generations to clear the L2 ceiling.
Second, once register sharing clears L2, matrices whose encoded $B$ overflows cache capacity evict to DRAM.
These two findings motivate the positional slicing, cyclic streaming, and multi-row register-reuse co-design in \cref{sec:design}.

\section{Design of \sysname}
\label{sec:design}

\cref{fig:architecture} traces how compute-bound matrices move through the \sysname pipeline.
On the left input boundary, the static router (\cref{eq:routing_rule}) diverts Memory-Bound matrices to native FP64 on GPUs and sends Compute-Bound matrices and all NPU inputs into emulation.
First, \ding{202}~we encode each FP64 value into eight \inteight slices under shared exponents without inflating operand volume (\cref{sec:design_slicing}).
Next, \ding{203}~a cyclic L2 ring streams active rows of $B$ on demand so large right-hand sides avoid DRAM round-trips (\cref{sec:design_ring}).
Finally, \ding{204}~the matrix kernel groups eight sparse rows per tile to share $B$ fragments in registers and lift throughput past the single-row L2 ceiling (\cref{sec:design_packing}).
On the right output boundary, exact 11-bin folding rescales accumulated sums through the shared-exponent sideband into FP64 $C$ in original row coordinates, followed by optional GPU or mandatory NPU error checking and sparse exact repair (\cref{sec:design_slicing}).

\subsection{Positional 8-Slice Emulation}
\label{sec:design_slicing}

To match native FP64 operand volume and keep $\beta_{\mathrm{DRAM}} = 1$ absent L2 evictions, \sysname encodes each double into eight signed \inteight bytes (\cref{fig:architecture}, \ding{202}), accumulates active slice products in the \inteight core without overflow, and finalizes outputs through exact 11-bin merging and error checking.

\smallskip
\noindent\textbf{Fixed-Point Arithmetic.} Lightweight reduction passes compute a shared ceiling exponent per row of $A$ and per RHS column of $B$,
$e_a(i) = \lfloor \log_2 \max_l |A_{il}| \rfloor + 1$ and $e_b(j) = \lfloor \log_2 \max_l |B_{lj}| \rfloor + 1$, so that $|A_{il}| < 2^{e_a(i)}$ and $|B_{lj}| < 2^{e_b(j)}$.
Using pure integer bit manipulation across both GPUs and NPUs, each scalar $x$ is aligned to its shared exponent $e$ via round-to-nearest-even (RNE) as a signed 62-bit integer $q(x) = \mathrm{round}_{\mathrm{RNE}}(x \cdot 2^{62 - e})$ and split into eight balanced signed bytes:
\begin{equation}
  q(x) = \sum_{p=0}^{7} s_p \, 256^{p}, \qquad s_p \in [-128, 127],\; |s_7| \le 64.
  \label{eq:radix256}
\end{equation}
Adding the byte bias $B_0 = \texttt{0x8080808080808080}$ forms an unsigned 64-bit integer $v = q(x) + B_0$ whose unsigned bytes $v_p \in [0, 255]$ convert branchlessly via bytewise XOR with \texttt{0x80}, i.e., $s_p = v_p - 128$, into exact signed \inteight slices.
Because $|q(x)| \le 2^{62}$, the top byte obeys $|s_7| \le 64$ with sign headroom inside one 8-byte word.
This bounds per-entry quantization error by $|x - \hat{x}| \le 2^{e-63}$ and preserves the $8kN$-byte native FP64 footprint of $B$.

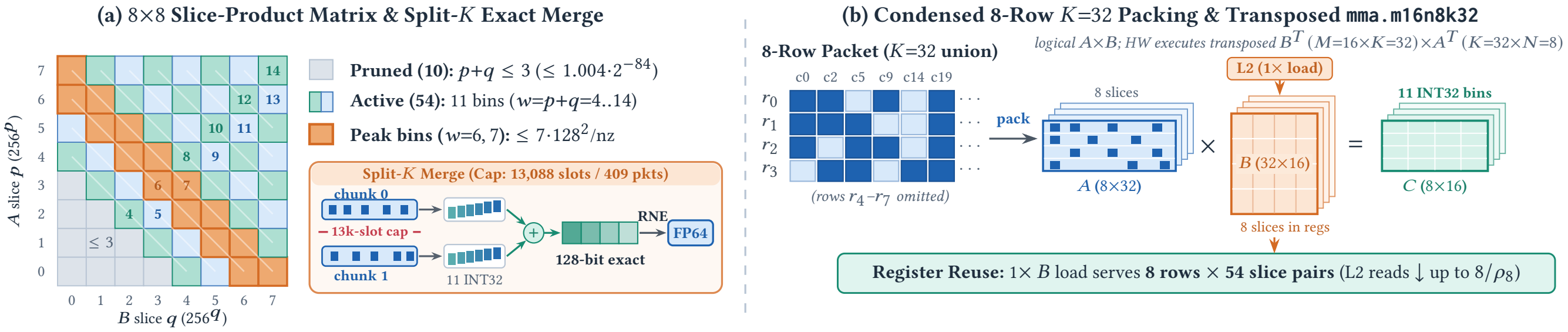
\begin{figure*}[t]
\centering
\resizebox{\textwidth}{!}{\begin{tikzpicture}[
  font=\scriptsize,
  cell/.style={draw=pSteel!45, minimum width=2.8mm, minimum height=2.3mm, inner sep=0pt},
  nz/.style={cell, fill=pSteel, draw=pSteel!85!black},
  pad/.style={cell, fill=pSteelLt},
  arr/.style={-{Stealth[length=1.75mm,width=1.2mm]}, semithick, draw=pInk!80},
  oarr/.style={-{Stealth[length=1.65mm,width=1.15mm]}, semithick, draw=pAmber}
]
  \node[font=\footnotesize\bfseries, text=pInk] at (4.12, 3.44) {(a) $8{\times}8$ Slice-Product Matrix \& Split-$K$ Exact Merge};

  \foreach \p in {0,...,7} {
    \node[font=\tiny, text=pMuted] at (0.67, 0.60 + \p*0.32) {\p};
    \foreach \q in {0,...,7} {
      \pgfmathtruncatemacro{\w}{\p + \q}
      \pgfmathtruncatemacro{\isodd}{mod(\w,2)}
      \ifnum\w<4
        \fill[pGray, draw=pBorder, line width=0.35pt] (0.85 + \q*0.32, 0.44 + \p*0.32) rectangle ++(0.32, 0.32);
      \else
        \ifnum\w=6
          \fill[pAmberMd, draw=pAmber, line width=0.65pt] (0.85 + \q*0.32, 0.44 + \p*0.32) rectangle ++(0.32, 0.32);
        \else
          \ifnum\w=7
            \fill[pAmberMd, draw=pAmber, line width=0.65pt] (0.85 + \q*0.32, 0.44 + \p*0.32) rectangle ++(0.32, 0.32);
          \else
            \ifnum\isodd=0
              \fill[pSageMd!55!white, draw=pSage, line width=0.35pt] (0.85 + \q*0.32, 0.44 + \p*0.32) rectangle ++(0.32, 0.32);
            \else
              \fill[pSteelLt, draw=pSteel!80, line width=0.35pt] (0.85 + \q*0.32, 0.44 + \p*0.32) rectangle ++(0.32, 0.32);
            \fi
          \fi
        \fi
      \fi
    }
  }
  \foreach \q in {0,...,7} {
    \node[font=\tiny, text=pMuted] at (1.01 + \q*0.32, 0.28) {\q};
  }
  \node[font=\tiny, text=pInk, rotate=90] at (0.36, 1.72) {$A$ slice $p$ ($256^p$)};
  \node[font=\tiny, text=pInk] at (2.13, 0.08) {$B$ slice $q$ ($256^q$)};
  \foreach \w in {4,...,13} {
    \pgfmathtruncatemacro{\pmin}{max(0,\w-7)}
    \pgfmathtruncatemacro{\pmax}{min(7,\w)}
    \pgfmathsetmacro{\xone}{0.85 + (\w-\pmin)*0.32 + 0.16}
    \pgfmathsetmacro{\yone}{0.44 + \pmin*0.32 + 0.16}
    \pgfmathsetmacro{\xtwo}{0.85 + (\w-\pmax)*0.32 + 0.16}
    \pgfmathsetmacro{\ytwo}{0.44 + \pmax*0.32 + 0.16}
    \draw[white, opacity=0.45, line width=0.5pt] (\xone, \yone) -- (\xtwo, \ytwo);
  }
  \node[font=\tiny\bfseries, text=pMuted] at (1.33, 0.92) {$\le 3$};
  \foreach \w in {4,...,14} {
    \pgfmathtruncatemacro{\plab}{int(\w/2)}
    \pgfmathtruncatemacro{\qlab}{\w - \plab}
    \pgfmathtruncatemacro{\isodd}{mod(\w,2)}
    \pgfmathsetmacro{\xlab}{1.01 + \qlab*0.32}
    \pgfmathsetmacro{\ylab}{0.60 + \plab*0.32}
    \ifnum\w=6
      \node[font=\fontsize{4.8}{5.2}\selectfont\bfseries, text=pAmber!85!black] at (\xlab, \ylab) {\w};
    \else\ifnum\w=7
      \node[font=\fontsize{4.8}{5.2}\selectfont\bfseries, text=pAmber!85!black] at (\xlab, \ylab) {\w};
    \else\ifnum\isodd=0
      \node[font=\fontsize{4.8}{5.2}\selectfont\bfseries, text=pSage!90!black] at (\xlab, \ylab) {\w};
    \else
      \node[font=\fontsize{4.8}{5.2}\selectfont\bfseries, text=pSteel!90!black] at (\xlab, \ylab) {\w};
    \fi\fi\fi
  }

  \fill[pGray, draw=pBorder] (3.66, 2.74) rectangle ++(0.26, 0.22);
  \node[anchor=west, font=\scriptsize, text=pInk] at (4.00, 2.85) {\textbf{Pruned (10):} $p{+}q \le 3$ ($\le 1.004{\cdot}2^{-84}$)};

  \fill[pSageMd!55!white, draw=pSage] (3.66, 2.38) rectangle ++(0.13, 0.22);
  \fill[pSteelLt, draw=pSteel!80]     (3.79, 2.38) rectangle ++(0.13, 0.22);
  \node[anchor=west, font=\scriptsize, text=pInk] at (4.00, 2.49) {\textbf{Active (54):} 11 bins ($w{=}p{+}q{=}4..14$)};

  \fill[pAmberMd, draw=pAmber, thick] (3.66, 2.02) rectangle ++(0.26, 0.22);
  \node[anchor=west, font=\scriptsize, text=pInk] at (4.00, 2.13) {\textbf{Peak bins ($w{=}6,7$):} $\le 7{\cdot}128^2$/nz};

  \draw[pAmber!80, fill=z2Bg!55!white, rounded corners=3pt, line width=0.6pt] (3.66, 0.36) rectangle (8.26, 1.82);
  \fill[pAmberLt, rounded corners=2.5pt] (3.68, 1.56) rectangle (8.24, 1.80);
  \node[font=\tiny\bfseries, text=pAmber!90!black] at (5.96, 1.68) {Split-$K$ Merge (Cap: 13,088 slots / 409 pkts)};

  \draw[pSteel, fill=pSteelLt, rounded corners=1.2pt, line width=0.5pt] (3.80, 1.18) rectangle (4.86, 1.40);
  \foreach \x in {3.88,4.04,4.24,4.48,4.68} {\fill[pSteel] (\x, 1.24) rectangle ++(0.08, 0.10);}
  \node[anchor=west, font=\fontsize{4.7}{5.2}\selectfont\bfseries, text=pHdr] at (3.82, 1.47) {chunk 0};

  \draw[pltRose, densely dashed, line width=0.6pt] (3.76, 1.04) -- (4.90, 1.04);
  \node[font=\fontsize{4.5}{5.0}\selectfont\bfseries, text=pltRose, fill=z2Bg!55!white, inner sep=0.6pt] at (4.33, 1.04) {13k-slot cap};

  \draw[pSteel, fill=pSteelLt, rounded corners=1.2pt, line width=0.5pt] (3.80, 0.66) rectangle (4.86, 0.88);
  \foreach \x in {3.90,4.14,4.34,4.60,4.74} {\fill[pSteel] (\x, 0.72) rectangle ++(0.08, 0.10);}
  \node[anchor=west, font=\fontsize{4.7}{5.2}\selectfont\bfseries, text=pHdr] at (3.82, 0.56) {chunk 1};

  \draw[-{Stealth[length=1.2mm,width=0.9mm]}, semithick, draw=pInk!75] (4.88, 1.29) -- (5.14, 1.29);
  \draw[-{Stealth[length=1.2mm,width=0.9mm]}, semithick, draw=pInk!75] (4.88, 0.77) -- (5.14, 0.77);
  \foreach \cy in {1.16, 0.64} {
    \draw[pBorder, fill=white, rounded corners=1.2pt, line width=0.4pt] (5.16, \cy) rectangle (5.84, \cy+0.26);
    \foreach \b in {0,...,5} {
      \pgfmathtruncatemacro{\mix}{25 + \b*13}
      \fill[pSteel!\mix!pSageMd] (5.21 + \b*0.10, \cy+0.03+\b*0.014) rectangle ++(0.08, 0.13);
    }
  }
  \node[font=\fontsize{4.8}{5.2}\selectfont, text=pMuted] at (5.50, 0.51) {11 \intthirtytwo};

  \node[circle, draw=pSage, fill=pSageLt, inner sep=0.7pt, font=\tiny\bfseries, text=pSage!90!black] (plus) at (6.16, 1.03) {$+$};
  \draw[-{Stealth[length=1.1mm,width=0.85mm]}, semithick, draw=pSage] (5.86, 1.29) -- (plus.north west);
  \draw[-{Stealth[length=1.1mm,width=0.85mm]}, semithick, draw=pSage] (5.86, 0.77) -- (plus.south west);

  \draw[-{Stealth[length=1.2mm,width=0.9mm]}, semithick, draw=pSage] (plus.east) -- (6.46, 1.03);
  \foreach \i/\pct in {0/75,1/58,2/42,3/28} {
    \draw[pSage, fill=pSage!\pct!white, line width=0.4pt] (6.48 + \i*0.21, 0.91) rectangle ++(0.21, 0.24);
  }
  \node[font=\tiny\bfseries, text=pInk] at (6.90, 0.74) {128-bit exact};

  \draw[-{Stealth[length=1.2mm,width=0.9mm]}, semithick, draw=pInk!80] (7.34, 1.03) -- node[above=0.4pt, font=\fontsize{4.7}{5.2}\selectfont\bfseries, text=pInk] {RNE} (7.64, 1.03);
  \draw[pSteel, fill=pSteelLt, rounded corners=1.5pt, line width=0.6pt] (7.66, 0.89) rectangle (8.16, 1.17);
  \node[font=\tiny\bfseries, text=pHdr] at (7.91, 1.03) {FP64};

  \draw[pBorder, dashed, semithick] (8.52, 0.14) -- (8.52, 3.50);

  \node[font=\footnotesize\bfseries, text=pInk] at (13.15, 3.44) {(b) Condensed 8-Row $K{=}32$ Packing \& Transposed \texttt{mma.m16n8k32}};

  \node[font=\scriptsize\bfseries, text=pInk] at (10.02, 3.04) {8-Row Packet ($K{=}32$ union)};
  \foreach \c/\lbl in {0/c0, 1/c2, 2/c5, 3/c9, 4/c14, 5/c19} {
    \node[font=\tiny, text=pMuted] at (9.16 + \c*0.31, 2.77) {\lbl};
  }
  \foreach \r in {0,1,2,3} {
    \node[font=\tiny, text=pInk!85] at (8.80, 2.50 - \r*0.26) {$r_\r$};
    \foreach \c in {0,1,2,3,4,5} {
      \node[pad] at (9.16 + \c*0.31, 2.50 - \r*0.26) {};
    }
    \node[font=\tiny, text=pMuted] at (11.04, 2.50 - \r*0.26) {$\cdots$};
  }
  \foreach \r/\c in {0/0,0/1,0/3,0/5, 1/0,1/1,1/2,1/5, 2/0,2/2,2/3,2/5, 3/1,3/2,3/4,3/5} {
    \node[nz] at (9.16 + \c*0.31, 2.50 - \r*0.26) {};
  }
  \node[font=\tiny, text=pMuted] at (10.02, 1.42) {\emph{(rows $r_4$--$r_7$ omitted)}};

  \draw[arr] (11.24, 2.08) -- node[above=0.4pt, font=\tiny\bfseries, text=pSteel] {pack} (11.78, 2.08);

  \node[font=\tiny\itshape, text=pMuted] at (14.70, 3.17) {logical $A{\times}B$; HW executes transposed $B^T(M{=}16{\times}K{=}32){\times}A^T(K{=}32{\times}N{=}8)$};

  \foreach \d/\op in {3/28, 2/46, 1/68} {
    \fill[pSteelLt!\op!white, draw=pSteel!65, line width=0.35pt] (11.84+\d*0.065, 1.72+\d*0.065) rectangle ++(1.48, 0.56);
  }
  \fill[pSteelLt, draw=pSteel, line width=0.65pt] (11.84, 1.72) rectangle ++(1.48, 0.56);
  \foreach \y in {1.86, 2.00, 2.14} {\draw[white, line width=0.35pt] (11.85,\y) -- (13.31,\y);}
  \foreach \x/\y in {11.92/2.16,12.14/2.16,12.56/2.16,13.06/2.16, 11.92/2.02,12.34/2.02,12.82/2.02, 12.14/1.88,12.56/1.88,13.06/1.88, 11.92/1.74,12.78/1.74,13.14/1.74} {
    \fill[pSteel] (\x, \y) rectangle ++(0.11, 0.09);
  }
  \node[font=\tiny\bfseries, text=pHdr] at (12.58, 1.54) {$A$ ($8{\times}32$)};
  \node[font=\fontsize{4.8}{5.2}\selectfont, text=pMuted] at (12.66, 2.60) {8 slices};

  \node[font=\small\bfseries, text=pInk] at (13.68, 2.00) {$\times$};

  \node[draw=pAmber, fill=pAmberLt, rounded corners=1.5pt, inner xsep=3pt, inner ysep=1.2pt, font=\tiny\bfseries, text=pAmber!90!black] (l2b) at (14.48, 2.86) {L2 (1$\times$ load)};
  \draw[oarr] (l2b.south) -- (14.48, 2.56);
  \foreach \d/\op in {3/30, 2/50, 1/72} {
    \fill[pAmberLt!\op!white, draw=pAmber!70, line width=0.35pt] (13.94+\d*0.065, 1.24+\d*0.065) rectangle ++(0.96, 1.12);
  }
  \fill[pAmberLt, draw=pAmber, line width=0.7pt] (13.94, 1.24) rectangle ++(0.96, 1.12);
  \foreach \x in {14.18, 14.42, 14.66} {\draw[pAmber!45, line width=0.4pt] (\x, 1.25) -- (\x, 2.35);}
  \foreach \y in {1.52, 1.80, 2.08} {\draw[white, line width=0.4pt] (13.95, \y) -- (14.89, \y);}
  \node[font=\tiny\bfseries, text=pAmber!90!black, fill=pAmberLt!85, inner sep=0.8pt] at (14.42, 1.80) {$B$ ($32{\times}16$)};
  \node[font=\fontsize{4.8}{5.2}\selectfont, text=pAmber!90!black] at (14.54, 1.08) {8 slices in regs};

  \node[font=\small\bfseries, text=pInk] at (15.32, 2.00) {$=$};

  \foreach \d/\op in {3/28, 2/46, 1/68} {
    \fill[pSageLt!\op!white, draw=pSage!65, line width=0.35pt] (15.62+\d*0.065, 1.72+\d*0.065) rectangle ++(1.18, 0.56);
  }
  \fill[pSageLt, draw=pSage, line width=0.7pt] (15.62, 1.72) rectangle ++(1.18, 0.56);
  \foreach \y in {1.86, 2.00, 2.14} {\draw[white, line width=0.35pt] (15.63,\y) -- (16.79,\y);}
  \foreach \x in {15.91, 16.21, 16.50} {\draw[white, line width=0.35pt] (\x,1.73) -- (\x,2.27);}
  \node[font=\tiny\bfseries, text=pSage!90!black] at (16.21, 1.54) {$C$ ($8{\times}16$)};
  \node[font=\fontsize{4.8}{5.2}\selectfont\bfseries, text=pSage!90!black] at (16.32, 2.60) {11 \intthirtytwo bins};

  \draw[pSage, fill=pSageLt!75, rounded corners=2.2pt, line width=0.55pt] (9.55, 0.36) rectangle (17.55, 0.80);
  \draw[oarr] (14.42, 0.98) -- (14.42, 0.80);
  \node[font=\scriptsize, text=pInk] at (13.55, 0.58) {\textbf{Register Reuse:} 1$\times$ $B$ load serves \textbf{8 rows $\times$ 54 slice pairs} (L2 reads $\downarrow$ up to $8/\rho_8$)};
\end{tikzpicture}}
\caption{Slicing and reuse co-design: \textbf{(a)} 54 active pairs in 11 \intthirtytwo bins with Split-$K$ chunked 128-bit merge; \textbf{(b)} condensed 8-row packing and 8-slice transposed \texttt{mma.m16n8k32} register reuse.}
\Description{Two-panel visual schematic using the muted academic palette. Panel (a) shows an 8 by 8 grid of slice products p and q where 10 lower-left cells with p+q at most 3 are gray pruned, 54 upper-right cells form 11 anti-diagonal weight bins w=4 to 14 with peak bins w=6 and w=7 highlighted, beside a visual Split-K overflow-safe pipeline showing a long row split at a 13,088-slot cap into chunks feeding mini 11-bin INT32 staircases that sum into an exact 128-bit bar and round via RNE to FP64. Panel (b) shows an 8-row condensed K=32 sparse packet feeding via pack into a proportional 3D 8-slice stacked matrix multiply diagram: wide-short 8 by 32 blue A slab times tall 32 by 16 amber B slab loaded once from L2 equals 8 by 16 sage output accumulator holding 11 INT32 bins, illustrating register reuse across 8 rows and 54 slice pairs.}
\label{fig:packing_mma}
\end{figure*}

Multiplying two 8-slice words produces 64 slice products; the 10 lowest-weight pairs with $p + q \le 3$ fall far below FP64 unit roundoff $u{=}2^{-53}$ and are pruned (\cref{fig:packing_mma}(a)).
\sysname evaluates the remaining \textbf{54 upper-triangular pairs} and accumulates equal-weight diagonals directly into \textbf{11 aligned \intthirtytwo bins} so all pairs share one overflow cap.
To prevent \intthirtytwo overflow on long rows, any panel exceeding \textbf{13,088 packed column slots}, or 409 $K{=}32$ packets, splits automatically along $K$ (\cref{fig:packing_mma}(a)).
Although diagonal $w{=}7$ sums eight pairs, its endpoints $(0,7)$ and $(7,0)$ obey $|s_7| \le 64$ and together contribute at most $1{\cdot}128^2$, so both peak bins $w{=}6$ and $w{=}7$ remain bounded by $7{\cdot}128^2$ per nonzero.
Choosing the conservative $\lfloor(2^{31}{-}1)/(32{\cdot}10{\cdot}128^2)\rfloor{=}409$ packet cap therefore keeps both \intthirtytwo bins and intermediate 64-bit folds strictly overflow-free.
Each chunk folds its 11 bins via radix-256 shifts into an exact signed 128-bit integer, and a deterministic merge pass sums chunks before single-step RNE conversion without double rounding.

\smallskip
\noindent\textbf{Accuracy Guarantees.} For row $i$ of degree $d_i$ and RHS column $j$, the exact 128-bit pre-rounding sum $\tilde{C}_{ij}$ obeys:
\begin{equation}
\begin{aligned}
  |\tilde{C}_{ij} - (AB)_{ij}| &\le \sum_{l \in \mathrm{row}(i)}\!\Big(|A_{il}|\,2^{e_b(j)-63} + |B_{lj}|\,2^{e_a(i)-63}\Big) \\
  &\quad + 1.004\,d_i\,2^{e_a(i)+e_b(j)-84},
\end{aligned}
\label{eq:quant_bound}
\end{equation}
where $1.004$ absorbs both the 10 pruned pairs, bounded by $1.003 \cdot 2^{-84}$, and the second-order quantization cross-term $\delta_a \delta_b$.
Let $\hat{C}_{ij} = \mathrm{fl}_{\mathrm{RNE}}(\tilde{C}_{ij})$ denote the final FP64 output; by the triangle inequality, total error obeys $|\hat{C}_{ij} - (AB)_{ij}| \le |\hat{C}_{ij} - \tilde{C}_{ij}| + |\tilde{C}_{ij} - (AB)_{ij}|$ and adds at most $\tfrac{1}{2}\mathrm{ulp}(\tilde{C}_{ij}) \le u|\tilde{C}_{ij}|$ of final rounding error.
For IEEE-754 binary64 arithmetic absent overflow or underflow, any summation order of a $d_i$-term inner product obeys the classical componentwise bound $|\hat{C}_{ij} - (AB)_{ij}| \le d_i u\,(|A|\,|B|)_{ij}$~\cite{jeannerod2013improved}, also adopted as Criterion~1 in fixed-point emulation analysis~\cite{brower2026accuracy}.
Defining normalized error $\eta_{ij} = |\hat{C}_{ij} - (AB)_{ij}| / \big(u\,(|A|\,|B|)_{ij}\big)$ with $u{=}2^{-53}$, we evaluate outputs under two complementary criteria:
\begin{equation}
  \eta_{ij} \le d_i \;\;\text{(classical FP64)}, \qquad \eta_{ij} \le 8 \;\;\text{(constant $8u$)}.
  \label{eq:8u_criterion}
\end{equation}
The two bounds play distinct roles and cross at $d_i{=}8$: $d_i u$ establishes parity with native IEEE-754 FP64 and is tighter on short rows ($d_i < 8$), whereas degree-independent $8u$ is far tighter on long rows ($d_i > 8$), where floating-point summation drifts with $d_i$ while exact 128-bit integer accumulation does not.

The constant $8u$ also matches the exact contract of our online checker.
Bounding $|B_{lj}| < 2^{e_b(j)}$ in \cref{eq:quant_bound} factors pre-rounding error into a precomputed 1D row bound times $2^{e_b(j)}$:
\[
  R(i) = \|A_{i,:}\|_1\,2^{-63} + d_i\,2^{e_a(i)-63} + 1.004\,d_i\,2^{e_a(i)-84}.
\]
Because the online gate compares only IEEE-754 exponent fields with zero extra memory reads, thresholds step by powers of two.
Checking $|\tilde{C}_{ij}| \ge 2^{51} R(i)\,2^{e_b(j)}$ caps pre-rounding error at $4u|\tilde{C}_{ij}|$ without eroding the 9 guard bits into excessive false repairs; adding final RNE rounding of at most $u|\tilde{C}_{ij}|$ keeps total error below $6u$, making $8u$ the tightest power-of-two guarantee in $O(1)$ time.

Split-$K$ guarantees exact, overflow-safe accumulation of active slice products, but \cref{eq:quant_bound} satisfies \cref{eq:8u_criterion} only under bounded exponent spans~\cite{brower2026accuracy}, because extreme inverse dynamic-range pairings can quantize small aligned terms to zero even without cancellation.
\sysname therefore splits this zero-expansion core into two precision tiers: GPUs with native FP64 run warp-uniform 62-bit RNE by default and offer opt-in exponent-margin checking with selective native FP64 repair, whereas no-FP64 accelerators enforce $100\%$ $8u$ accuracy on every run through online checking and exact multi-word integer (multi-limb) repair.

\subsection{Cache-Aware Encoded-$B$ Streaming}
\label{sec:design_ring}

When full encoded $B$ of size $V_B = 8 k_{\mathrm{act}} N$ exceeds L2 cache capacity $C_{\mathrm{L2}}$, encoding $B$ up front triggers a DRAM write-evict-reload cycle that pushes $\beta_{\mathrm{DRAM}}$ toward $2\times$ and risks exhausting device memory.
To avoid L2-to-DRAM evictions and bound workspace across diverse sparsity structures, \sysname pairs cyclic L2-Ring buffering with static streaming mode selection (\cref{fig:architecture}, \ding{203}) tailored to each matrix's active $B$-row lifetimes, indexed by $A$'s nonzero columns, and memory budget.

\smallskip
\noindent\textbf{Cyclic L2-Ring Streaming.} For matrices with localized $B$-row lifetimes, cyclic \emph{L2-Ring} slab streaming (\cref{alg:ring_slab}) keeps active $B$ rows resident in L2 by recycling buffer slots across row blocks.
We partition the $P$ contiguous row panels into $S$ slabs: each active $B$-row $c < k_{\mathrm{act}}$ is encoded via \ding{202} into an L2-resident ring slot only in its first-use, or \emph{birth}, slab and releases its slot immediately after its last-use, or \emph{death}, slab for later slabs to reuse.
Consequently, peak live ring footprint shrinks to $V_{\mathrm{ring}}(S) = 8 k_{\mathrm{peak}}(S) N$ with $k_{\mathrm{peak}}(S) \ll k_{\mathrm{act}}$, every active $B$-row is encoded once, and slabs write disjoint output rows $C_s$ with zero cross-slab reduction.
Computing shared RHS-column exponents $e_b(j)$ requires only a read-only scan over FP64 $B$ with zero DRAM writes and eliminates encoded-$B$ writeback and reload traffic.
Under heavy overflow where $V_B \gg C_{\mathrm{L2}}$, this lowers the wide-$N$ full-eviction floor on square matrices from $\beta_{\mathrm{DRAM}} \approx 2.0$--$2.5$ to $(2k+m)/(k+m) = 1.5$, and down toward ${\approx}1.1$ when moderate overflow retains partial L2 residence.

\begin{algorithm}[t]
\caption{Cyclic L2-Ring Lifetime Planning and Execution}
\label{alg:ring_slab}
\footnotesize
\begin{algorithmic}[1]
\Require Row panels $P$, active $A$-cols ($B$-rows) $k_{\mathrm{act}}$, slabs $S$, width $N$
\Ensure Remapped slots $\mathrm{slot}[c]$, peak ring size $k_{\mathrm{peak}}$
\Statex \textbf{Phase 1: One-Time Lifetime Setup (at preprocessing)}
\State Partition $P$ panels into $S$ contiguous slabs; record $\mathrm{first}[c], \mathrm{last}[c]$ $\forall c < k_{\mathrm{act}}$
\State $\mathcal{F} \gets \emptyset$;\; $k_{\mathrm{peak}} \gets 0$ \Comment{\emph{Free-slot stack}}
\For{$s = 0$ to $S{-}1$}
  \State $\forall c$ with $\mathrm{first}[c]{=}s$: $\mathrm{slot}[c] \gets \text{pop}(\mathcal{F})$ if $\mathcal{F}{\neq}\emptyset$ else $k_{\mathrm{peak}}\text{++}$
  \State $\forall c$ with $\mathrm{last}[c]{=}s$: $\text{push}(\mathcal{F}, \mathrm{slot}[c])$ \Comment{\emph{Recycle dead slots}}
\EndFor
\State Remap all packet column keys using $\mathrm{slot}[c]$
\Statex \textbf{Phase 2: Hot Cyclic Execution (per call)}
\For{$s = 0$ to $S{-}1$}
  \State \textsc{EncodeAdmitted}($B, \{c : \mathrm{first}[c]{=}s\} \to \mathrm{slot}[c]$) \Comment{\emph{L2-resident writes}}
  \State \textsc{ConsumeSlab}($A_s, B_{\mathrm{ring}}, C_s$) \Comment{\emph{Reads L2; writes disjoint $C_s$}}
\EndFor
\end{algorithmic}
\end{algorithm}

\smallskip
\noindent\textbf{Streaming Mode Selection.} To shrink $V_B = 8 k_{\mathrm{act}} N$ below cache or memory limits without runtime branching, one-time preprocessing statically chooses among four modes along the $B$-row axis $k$ and RHS-column axis $N$.
When $V_B \le C_{\mathrm{L2}}$, \sysname defaults to \emph{full-$B$} encoding to avoid extra slab launches.
When $V_B > C_{\mathrm{L2}}$, it tests \emph{L2-Ring} compression along $k$ across coarse slab counts and admits the ring only when $V_{\mathrm{ring}}(S) \le 0.55\,C_{\mathrm{L2}}$ to leave headroom for $A$, $V_{\mathrm{ring}}(S) \le 0.60\,V_B$, and each slab sustains at least four thread-block waves per SM.
If globally spanning $B$-rows keep $k_{\mathrm{peak}} \approx k_{\mathrm{act}}$ so ring compression along $k$ fails, wide-$N$ runs instead partition $B$ along $N$ via \emph{cache striping} into L2-resident RHS column stripes.
This trades modest $A$ re-reads for $2\times$--$4\times$ smaller $B$ working sets.
Finally, whenever full-$B$ workspace would exceed device DRAM, \emph{capacity-bounded Ring} relaxes the L2 bound and increases $S$ until the buffer fits within available memory.

\subsection{Multi-Row Register Reuse}
\label{sec:design_packing}

To cut L2 read amplification $\beta_{\mathrm{L2}}$ and clear the L2 bandwidth wall (\cref{sec:mod_l2wall}), \sysname pairs one-time 8-row panel packing with register-level reuse of dense $B$ tiles across grouped rows (\cref{fig:architecture}, \ding{204}; \cref{fig:packing_mma}(b)).

During GPU preprocessing, a multi-threaded greedy planner groups rows with high column overlap into 8-row panels in strict $O(\nnz)$ time.
To avoid quadratic posting traversals on ultra-dense hub columns, the inverted index skips columns with degree above $64$ and inspects at most six rare columns, checking up to four candidate rows per column, to minimize newly added $K{=}32$ packets.
Within each panel, the sorted union of active columns is partitioned into dense $K{=}32$ packets that drop unreferenced columns and store only nonzero 8-byte encoded entries with compact column indices.
Because outputs scatter directly back to original row coordinates, iterative solvers incur zero permutation overhead on $B$ and $C$.

Evaluating $C_{\mathrm{tile}}^T = B_{\mathrm{tile}}^T A_{\mathrm{tile}}^T$ via \texttt{mma.m16n8k32} balances register sharing against padding: $M_{\mathrm{mma}}{=}16$ holds 16 dense RHS columns of $B^T$ with zero padding across all target widths, $N_{\mathrm{mma}}{=}8$ holds eight grouped sparse rows of $A^T$, and $K_{\mathrm{mma}}{=}32$ spans the 32 shared active columns.
Each warp loads a 32-column encoded-$B$ packet from L2 \emph{once} into registers and runs all 54 slice-pair IMMAs across eight rows directly from registers, cutting L2 reads by up to $8/\rho_8$.
This choice sits at the sweet spot between two extremes: single-row schedules minimize instructions but saturate L2 bandwidth (\cref{tab:l2_wall}), whereas mapping 16 sparse rows to $M_{\mathrm{mma}}{=}16$ inflates row-union padding from $\rho_8$ to $\rho_{16}$, halves dense-$B$ columns per instruction, and doubles live $A$-slice registers per tile.
Because a 4~KB 8-slice $32{\times}16$ $B$ packet already fits directly in warp registers and serves $8\text{ rows} \times 54\text{ slice pairs}$ with zero synchronization, register reuse also avoids the 2D tiling inflation and cross-block reductions that shared-memory staging incurs on irregular graphs.

\section{Cross-Architecture Implementation}
\label{sec:impl}

Approaching \cref{eq:dual_roofline} requires co-designing the memory path with each accelerator's compute fabric.
We implement \sysname on unified-SM NVIDIA GPUs (Ada Lovelace and Blackwell, \cref{sec:impl_gpu}) and the Cube-Vector Ascend~910B3 NPU (\cref{sec:impl_ascend}).

\subsection{NVIDIA GPU Backend}
\label{sec:impl_gpu}

On unified-SM NVIDIA GPUs across Ada Lovelace and Blackwell, approaching our Roofline ceilings requires keeping slice assembly in warp registers, avoiding register-occupancy cliffs, and amortizing preprocessing and kernel-launch overhead.

\smallskip
\noindent\textbf{Register-Resident Operand Assembly.} Each thread block assigns four warps to tile two adjacent 8-row panels against 32 RHS columns.
Feeding 54 \inteight MMA instructions per $K{=}32$ packet runs purely in warp registers: threads issue coalesced 128-bit loads of encoded $B$ into registers, unpack byte slices via in-register byte shuffles, and read sparse $A$ packets through the read-only cache.
An unrolled \texttt{mma.m16n8k32} loop accumulates all 54 slice pairs into 11 register-resident \intthirtytwo bins before 128-bit folding, rescaling, and single-step RNE.

\smallskip
\noindent\textbf{Resolving Blackwell's Register Occupancy Cliff.} Keeping all eight $A$-slice registers live alongside $B$ operands and 11 accumulator bins hits a compiler register cliff on Blackwell.
Per thread, the \texttt{mma.m16n8k32} tile uses 44 registers for the 11 \intthirtytwo accumulator bins, 32 registers for the 8-slice $32{\times}16$ $B$ packet, and 16 registers for the 8-slice $8{\times}32$ $A$ tile; together with addressing and folding temporaries, these 92 core operand registers sit right near the occupancy boundary.
On Ada, our single-pass 8-slice kernel compiles to 128 registers per thread with zero spills and sustains four resident thread blocks per SM.
On Blackwell, however, the compiler allocates \textbf{130 registers per thread} for the same kernel; this cuts occupancy by a quarter to three thread blocks per SM and makes L2-Ring kernels slower than full-$B$ execution, whereas tightening the register cap directly induces heavy local-memory spills.
Enabled specifically on Blackwell (\texttt{sm\_120}) Ring kernels, our two-pass 4-slice schedule instead streams $A$'s slices in two four-slice halves and keeps $B$ in registers.
This frees 8 live $A$-slice registers, pins allocation at exactly \textbf{128 registers with zero spills}, and restores four thread blocks per SM.

\smallskip
\noindent\textbf{Low-Overhead Setup and Replay.} To minimize one-time cold-start setup latency, a multi-threaded OpenMP C++ planner parallelizes column-overlap row grouping, $K{=}32$ panel packing, and ring lifetime scanning across host cores.
Capturing each execution plan into a reusable CUDA Graph eliminates host launch overhead: under \texttt{fixedA}, $A$ is encoded once at setup and fresh FP64 $B$ is encoded on every replay; under \texttt{updatedA}, the captured graph refreshes encoded $A$ in place on the GPU with zero host synchronization or PCIe transfers.

\smallskip
\noindent\textbf{Optional GPU Error Check.} Unified-SM GPUs run 62-bit RNE as the default fast path so every warp executes lockstep inside one static CUDA Graph without control divergence.
When guaranteed $8u$ accuracy is needed across arbitrary exponent spans, an opt-in mode appends a per-entry exponent-margin check with selective FP64 repair.

\subsection{Ascend~910B3 NPU Backend}
\label{sec:impl_ascend}

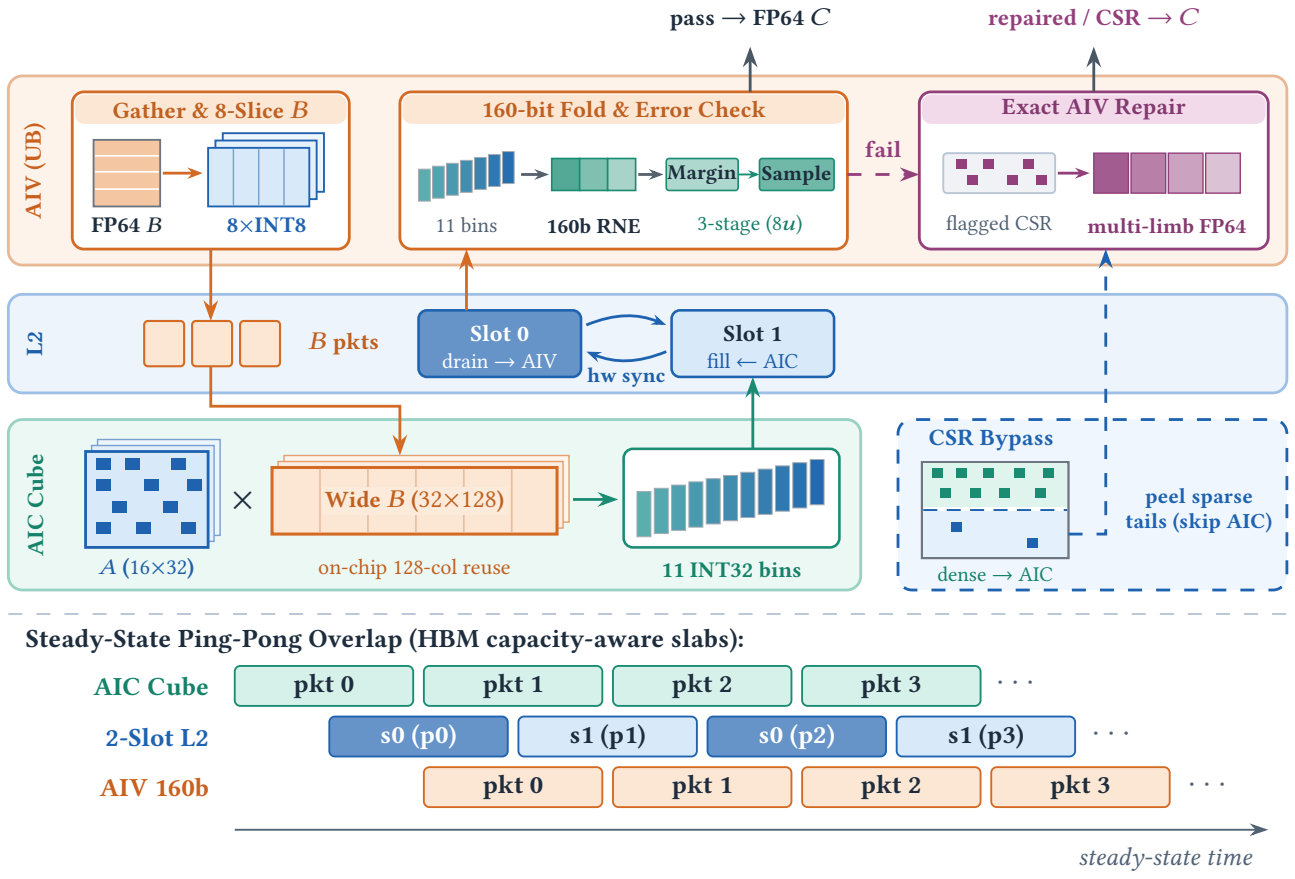
\begin{figure}[t]
\centering
\resizebox{\columnwidth}{!}{\begin{tikzpicture}[
  x=1cm, y=1cm,
  font=\scriptsize,
  card/.style={rounded corners=2.5pt, fill=white, line width=0.6pt},
  arr/.style={-{Stealth[length=1.55mm,width=1.1mm]}, semithick, draw=pInk!80},
  oarr/.style={-{Stealth[length=1.55mm,width=1.1mm]}, semithick, draw=pAmber},
  farr/.style={-{Stealth[length=1.55mm,width=1.1mm]}, semithick, draw=pSage},
  parr/.style={-{Stealth[length=1.45mm,width=1.05mm]}, semithick, dashed, draw=pPlum},
  barr/.style={-{Stealth[length=1.45mm,width=1.05mm]}, semithick, dashed, draw=pSteel}
]
  \fill[z2Bg, draw=z2Bd, rounded corners=3pt, line width=0.6pt] (0.00, 4.00) rectangle (9.60, 5.42);
  \node[font=\tiny\bfseries, text=z2Hdr, rotate=90] at (0.20, 4.71) {AIV (UB)};

  \fill[z4Bg, draw=z4Bd, rounded corners=3pt, line width=0.6pt] (0.00, 3.04) rectangle (9.60, 3.78);
  \node[font=\tiny\bfseries, text=z4Hdr, rotate=90] at (0.20, 3.41) {L2};

  \fill[z3Bg, draw=z3Bd, rounded corners=3pt, line width=0.6pt] (0.00, 1.56) rectangle (6.40, 2.84);
  \node[font=\tiny\bfseries, text=z3Hdr, rotate=90] at (0.20, 2.20) {AIC Cube};
  \fill[pSteelLt!40, draw=pSteel, dashed, rounded corners=3pt, line width=0.6pt] (6.68, 1.56) rectangle (9.60, 2.84);

  \draw[card, draw=pAmber] (0.48, 4.12) rectangle (2.56, 5.30);
  \fill[pAmberLt, rounded corners=2pt] (0.50, 5.06) rectangle (2.54, 5.28);
  \node[font=\tiny\bfseries, text=pAmber!90!black] at (1.52, 5.17) {Gather \& 8-Slice $B$};
  \draw[pInk!65, fill=pAmberMd!65, line width=0.4pt] (0.64, 4.44) rectangle (1.14, 4.94);
  \foreach \y in {4.57, 4.70, 4.82} {\draw[white, line width=0.35pt] (0.65,\y) -- (1.13,\y);}
  \node[font=\fontsize{4.8}{5.2}\selectfont\bfseries, text=pInk] at (0.89, 4.30) {FP64 $B$};
  \draw[-{Stealth[length=1.15mm,width=0.85mm]}, semithick, draw=pAmber] (1.16, 4.69) -- (1.46, 4.69);
  \foreach \d/\op in {2/45, 1/70, 0/100} {
    \draw[pSteel, fill=pSteelLt!\op!white, line width=0.4pt] (1.50+\d*0.055, 4.44+\d*0.055) rectangle ++(0.76, 0.44);
  }
  \foreach \x in {1.69, 1.88, 2.07} {\draw[pSteel!60, line width=0.3pt] (\x, 4.45) -- (\x, 4.87);}
  \node[font=\fontsize{4.8}{5.2}\selectfont\bfseries, text=pSteel] at (1.94, 4.30) {8$\times$\inteight};

  \draw[card, draw=pAmber] (2.94, 4.12) rectangle (6.30, 5.30);
  \fill[pAmberLt, rounded corners=2pt] (2.96, 5.06) rectangle (6.28, 5.28);
  \node[font=\tiny\bfseries, text=pAmber!90!black] at (4.62, 5.17) {160-bit Fold \& Error Check};
  \foreach \b in {0,...,6} {
    \pgfmathtruncatemacro{\mix}{22 + \b*11}
    \fill[pSteel!\mix!pSageMd, draw=pInk!40, line width=0.2pt] (3.08 + \b*0.105, 4.48 + \b*0.022) rectangle ++(0.088, 0.24);
  }
  \node[font=\fontsize{4.6}{5.0}\selectfont, text=pMuted] at (3.44, 4.30) {11 bins};
  \draw[-{Stealth[length=1.1mm,width=0.8mm]}, semithick, draw=pInk!75] (3.85, 4.68) -- (4.06, 4.68);
  \foreach \i/\pct in {0/75,1/55,2/38} {
    \draw[pSage, fill=pSage!\pct!white, line width=0.35pt] (4.08 + \i*0.21, 4.56) rectangle ++(0.21, 0.24);
  }
  \node[font=\fontsize{4.6}{5.0}\selectfont\bfseries, text=pInk] at (4.395, 4.30) {160b RNE};
  \draw[-{Stealth[length=1.1mm,width=0.8mm]}, semithick, draw=pInk!75] (4.73, 4.68) -- (4.92, 4.68);
  \fill[pSage!35, draw=pSage, line width=0.35pt, rounded corners=0.6pt] (4.94, 4.56) rectangle ++(0.54, 0.24);
  \fill[pSage!62, draw=pSage, line width=0.35pt, rounded corners=0.6pt] (5.64, 4.56) rectangle ++(0.56, 0.24);
  \node[font=\fontsize{4.5}{5.0}\selectfont\bfseries, text=pInk] at (5.21, 4.68) {Margin};
  \node[font=\fontsize{4.5}{5.0}\selectfont\bfseries, text=pInk] at (5.92, 4.68) {Sample};
  \draw[-{Stealth[length=0.85mm,width=0.65mm]}, thin, draw=pSage] (5.48, 4.68) -- (5.64, 4.68);
  \node[font=\fontsize{4.6}{5.0}\selectfont, text=pSage!90!black] at (5.57, 4.30) {3-stage ($8u$)};

  \draw[card, draw=pPlum] (6.84, 4.12) rectangle (9.46, 5.30);
  \fill[pPlumLt, rounded corners=2pt] (6.86, 5.06) rectangle (9.44, 5.28);
  \node[font=\tiny\bfseries, text=pPlum!90!black] at (8.15, 5.17) {Exact AIV Repair};
  \draw[pBorder, fill=pGray!45, rounded corners=0.8pt] (7.02, 4.54) rectangle (7.86, 4.84);
  \foreach \x/\y in {7.12/4.72,7.32/4.72,7.62/4.72, 7.20/4.60,7.50/4.60,7.72/4.60} {
    \fill[pPlum] (\x,\y) rectangle ++(0.08, 0.07);
  }
  \node[font=\fontsize{4.6}{5.0}\selectfont, text=pMuted] at (7.44, 4.30) {flagged CSR};
  \draw[-{Stealth[length=1.1mm,width=0.8mm]}, semithick, draw=pPlum] (7.88, 4.69) -- (8.12, 4.69);
  \foreach \i/\pct in {0/85,1/66,2/48,3/32} {
    \fill[pPlum!\pct!white, draw=pPlum, line width=0.3pt] (8.15 + \i*0.28, 4.54) rectangle ++(0.26, 0.30);
  }
  \node[font=\fontsize{4.6}{5.0}\selectfont\bfseries, text=pPlum!90!black] at (8.70, 4.30) {multi-limb FP64};

  \draw[parr] (6.30, 4.68) -- node[above=0.4pt, font=\tiny\bfseries, text=pPlum] {fail} (6.84, 4.68);
  \draw[arr]  (5.57, 5.30) -- ++(0, 0.34) node[above=0.1pt, font=\tiny\bfseries, text=pInk] {pass $\to$ FP64 $C$};
  \draw[arr]  (8.15, 5.30) -- ++(0, 0.34) node[above=0.1pt, font=\tiny\bfseries, text=pPlum] {repaired / CSR $\to$ $C$};

  \foreach \i in {0,1,2} {
    \draw[pAmber, fill=pAmberLt, rounded corners=0.8pt, line width=0.45pt] (1.02 + \i*0.36, 3.24) rectangle ++(0.30, 0.34);
  }
  \node[anchor=west, font=\tiny\bfseries, text=pAmber!90!black] at (2.14, 3.41) {$B$ pkts};
  \draw[oarr] (1.52, 4.12) -- (1.52, 3.58);
  \draw[oarr] (1.52, 3.24) -- (1.52, 2.94) -| (2.94, 2.57);

  \draw[pSteel, fill=pSteel!68!white, rounded corners=1.8pt, line width=0.55pt] (3.08, 3.16) rectangle (4.30, 3.66);
  \node[font=\tiny\bfseries, text=white] at (3.69, 3.49) {Slot 0};
  \node[font=\fontsize{4.6}{5.0}\selectfont, text=white] at (3.69, 3.28) {drain $\to$ AIV};

  \draw[pSteel, fill=pSteelLt, rounded corners=1.8pt, line width=0.55pt] (4.98, 3.16) rectangle (6.20, 3.66);
  \node[font=\tiny\bfseries, text=pInk] at (5.59, 3.49) {Slot 1};
  \node[font=\fontsize{4.6}{5.0}\selectfont, text=pHdr] at (5.59, 3.28) {fill $\leftarrow$ AIC};

  \draw[-{Stealth[length=1.1mm,width=0.8mm]}, semithick, draw=pSteel] (4.34, 3.55) to[bend left=22] (4.94, 3.55);
  \draw[-{Stealth[length=1.1mm,width=0.8mm]}, semithick, draw=pSteel] (4.94, 3.35) to[bend left=22] (4.34, 3.35);
  \node[font=\fontsize{4.5}{5.0}\selectfont\bfseries, text=pHdr] at (4.64, 3.16) {hw sync};

  \draw[farr] (5.59, 2.62) -- (5.59, 3.16);
  \draw[oarr] (3.44, 3.66) -- (3.44, 4.12);

  \foreach \d/\op in {2/45, 1/72} {
    \fill[pSteelLt!\op!white, draw=pSteel!60, line width=0.3pt] (0.58+\d*0.045, 1.88+\d*0.045) rectangle ++(0.92, 0.72);
  }
  \fill[pSteelLt, draw=pSteel, line width=0.6pt] (0.58, 1.88) rectangle ++(0.92, 0.72);
  \foreach \x/\y in {0.66/2.46,0.88/2.46,1.22/2.46, 0.66/2.30,1.02/2.30,1.34/2.30, 0.78/2.14,1.16/2.14, 0.66/1.98,0.96/1.98,1.30/1.98} {
    \fill[pSteel] (\x, \y) rectangle ++(0.11, 0.09);
  }
  \node[font=\fontsize{4.8}{5.2}\selectfont\bfseries, text=pHdr] at (1.04, 1.72) {$A$ ($16{\times}32$)};

  \node[font=\footnotesize\bfseries, text=pInk] at (1.76, 2.24) {$\times$};

  \foreach \d/\op in {2/45, 1/72} {
    \fill[pAmberLt!\op!white, draw=pAmber!65, line width=0.3pt] (1.98+\d*0.045, 1.98+\d*0.045) rectangle ++(2.14, 0.50);
  }
  \fill[pAmberLt, draw=pAmber, line width=0.65pt] (1.98, 1.98) rectangle ++(2.14, 0.50);
  \foreach \x in {2.34, 2.70, 3.06, 3.42, 3.78} {\draw[pAmber!45, line width=0.35pt] (\x, 1.99) -- (\x, 2.47);}
  \node[font=\tiny\bfseries, text=pAmber!90!black, fill=pAmberLt!85, inner sep=0.6pt] at (3.05, 2.23) {Wide $B$ ($32{\times}128$)};
  \node[font=\fontsize{4.7}{5.1}\selectfont, text=pAmber!90!black] at (3.05, 1.72) {on-chip 128-col reuse};

  \draw[farr] (4.24, 2.24) -- (4.58, 2.24);

  \draw[pSage, fill=white, rounded corners=2pt, line width=0.55pt] (4.62, 1.88) rectangle (6.24, 2.62);
  \foreach \b in {0,...,10} {
    \pgfmathtruncatemacro{\mix}{22 + \b*7}
    \fill[pSteel!\mix!pSageMd, draw=pInk!40, line width=0.2pt] (4.72 + \b*0.13, 1.96 + \b*0.024) rectangle ++(0.105, 0.34);
  }
  \node[font=\fontsize{4.8}{5.2}\selectfont\bfseries, text=z3Hdr] at (5.43, 1.72) {11 \intthirtytwo bins};

  \node[anchor=west, font=\tiny\bfseries, text=pSteel] at (6.80, 2.69) {CSR Bypass};
  \draw[pInk!65, fill=white, line width=0.5pt] (6.86, 1.80) rectangle (7.96, 2.52);
  \fill[pSageLt!80] (6.87, 2.18) rectangle (7.95, 2.51);
  \foreach \x/\y in {6.94/2.40,7.12/2.40,7.32/2.40,7.55/2.40,7.77/2.40, 7.00/2.25,7.22/2.25,7.44/2.25,7.71/2.25} {
    \fill[pSage] (\x,\y) rectangle ++(0.08, 0.07);
  }
  \draw[pSteel, densely dashed, line width=0.45pt] (6.87, 2.16) -- (7.95, 2.16);
  \fill[pSteelLt!70] (6.87, 1.81) rectangle (7.95, 2.15);
  \foreach \x/\y in {7.08/2.00, 7.65/1.88} {\fill[pSteel] (\x,\y) rectangle ++(0.08, 0.07);}
  \node[font=\fontsize{4.5}{4.9}\selectfont, text=z3Hdr] at (7.41, 1.68) {dense $\to$ AIC};
  \node[font=\fontsize{4.6}{5.0}\selectfont\bfseries, text=pSteel, align=center] at (8.94, 2.16) {peel sparse\\tails (skip AIC)};
  \draw[barr] (7.96, 1.98) -- (8.24, 1.98) -- (8.24, 4.12);

  \draw[pBorder, dashed] (0.00, 1.38) -- (9.60, 1.38);
  \node[anchor=west, font=\fontsize{5.6}{6.2}\selectfont\bfseries, text=pInk] at (0.02, 1.18) {Steady-State Ping-Pong Overlap (HBM capacity-aware slabs):};

  \node[anchor=east, font=\fontsize{5.6}{6.2}\selectfont\bfseries, text=z3Hdr]  at (1.62, 0.84) {AIC Cube};
  \node[anchor=east, font=\fontsize{5.6}{6.2}\selectfont\bfseries, text=pSteel] at (1.62, 0.46) {2-Slot L2};
  \node[anchor=east, font=\fontsize{5.6}{6.2}\selectfont\bfseries, text=z2Hdr]  at (1.62, 0.08) {AIV 160b};

  \foreach \k/\lbl in {0/pkt 0, 1/pkt 1, 2/pkt 2, 3/pkt 3} {
    \pgfmathsetmacro{\x}{1.70 + \k*1.42}
    \filldraw[fill=pSageLt, draw=pSage, rounded corners=1.2pt] (\x, 0.69) rectangle ++(1.34, 0.30);
    \node[font=\fontsize{5.6}{6.2}\selectfont\bfseries, text=pInk] at ({\x+0.67}, 0.84) {\lbl};
  }
  \node[font=\scriptsize\bfseries, text=pMuted] at (7.58, 0.84) {$\cdots$};

  \foreach \k/\lbl/\bg/\fg in {0/s0 (p0)/pSteel!68!white/white, 1/s1 (p1)/pSteelLt/pInk, 2/s0 (p2)/pSteel!68!white/white, 3/s1 (p3)/pSteelLt/pInk} {
    \pgfmathsetmacro{\x}{2.41 + \k*1.42}
    \filldraw[fill=\bg, draw=pSteel, rounded corners=1.2pt] (\x, 0.31) rectangle ++(1.34, 0.30);
    \node[font=\fontsize{5.6}{6.2}\selectfont\bfseries, text=\fg] at ({\x+0.67}, 0.46) {\lbl};
  }
  \node[font=\scriptsize\bfseries, text=pMuted] at (8.30, 0.46) {$\cdots$};

  \foreach \k/\lbl in {0/pkt 0, 1/pkt 1, 2/pkt 2, 3/pkt 3} {
    \pgfmathsetmacro{\x}{3.12 + \k*1.42}
    \filldraw[fill=pAmberLt, draw=pAmber, rounded corners=1.2pt] (\x, -0.07) rectangle ++(1.34, 0.30);
    \node[font=\fontsize{5.6}{6.2}\selectfont\bfseries, text=pInk] at ({\x+0.67}, 0.08) {\lbl};
  }
  \node[font=\scriptsize\bfseries, text=pMuted] at (9.02, 0.08) {$\cdots$};
  \draw[-{Stealth[length=1.4mm,width=0.95mm]}, thin, draw=pMuted] (1.70, -0.24) -- (9.46, -0.24) node[pos=0.90, below=0.5pt, font=\fontsize{5.5}{6.0}\selectfont\itshape, text=pMuted] {steady-state time};
\end{tikzpicture}}
\caption{Da~Vinci pipeline on Ascend~910B3: \textbf{(top)} hardware swimlanes showing AIV 8-slice gathering, wide AIC Cube multiply ($16{\times}32$ $A \times 32{\times}128$ $B$) streaming 11 \intthirtytwo bins through a double-buffered L2 ping-pong ring to AIV 160-bit folding/checking, and CSR Bypass peeling ultra-sparse tails; \textbf{(bottom)} steady-state ping-pong overlap timeline.}
\Description{Two-part visual hardware diagram of the Ascend 910B3 Da Vinci implementation. The top half shows three hardware swimlanes: top AIV (UB) with graphical icons for Gather and 8-Slice B (FP64 strip to 8xINT8 stack), 160-bit Fold and Error Check (11-bin staircase to 160-bit bar to Margin-Sample gate outputting FP64 C), and Exact AIV Repair (flagged CSR dots to multi-limb FP64 stack); middle Shared L2 lane showing B packets and a 2-slot ping-pong ring (Slot 0 draining to AIV while Slot 1 fills from AIC with opposing hardware-sync swap arrows); bottom AIC Cube lane showing proportional wide matrix multiply of 16 by 32 sparse A times 32 by 128 wide B into an 11-bin INT32 staircase, beside a visual CSR Bypass matrix peeling ultra-sparse tail rows directly to AIV. The bottom half shows a color-coded 3-row ping-pong overlap timeline across AIC Cube, 2-slot L2 Ring (alternating dark Slot 0 and light Slot 1), and AIV 160-bit rounding.}
\label{fig:ascend_pipeline}
\end{figure}

Unlike unified-SM GPUs that share one register file across vector and matrix instructions, Huawei's Ascend~910B3 (Da~Vinci architecture)~\cite{liao2021ascend} separates 20 AI~Cube (AIC) matrix engines from 40 AI~Vector (AIV) cores behind a shared L2 cache and HBM, synchronized via fine-grained hardware flags.
Implementing \sysname on Ascend~910B3 tests architectural generality beyond GPUs and extends NPU precision recovery from dense FP32 GEMM~\cite{xue2025sgemmcube} to accurate FP64 \spmm on deployed AI-only NPU clusters~\cite{lewis2022tpula,wang2022tpucfd,xue2026ascendscience}.
Under \cref{eq:dual_roofline}, Ascend maps onto the same three levers: 16-row native matrix-tile packing determines padding $\rho_{16}$, wide on-chip reuse of $B$ tiles across RHS columns reduces L2 traffic, and capacity-aware HBM slabbing behind a double-buffered L2 ring avoids HBM round-trips.
Because CANN provides no native FP64 \spmm, \texttt{Ascend-EmuSpMM} combines fused Cube-Vector pipelining with an in-kernel three-stage error check (\cref{fig:ascend_pipeline}).

\smallskip
\noindent\textbf{Fused Cube-Vector Execution.} Sparse rows pack directly in original order into 16-row $K{=}32$ matrix tiles matching AIC's native shape.
Each AIC core reuses encoded $B$ tiles in its on-chip matrix buffer across up to 128 RHS columns per wide matrix multiply and accumulates the same 11 \intthirtytwo bins.
After an AIV $B$-slice stage prepares compact $B$ packets in shared L2, our fused AIC--AIV kernel overlaps Cube execution with Vector rounding via hardware synchronization flags without full-matrix HBM round-trips.
Unlike FP16 NPU \spmm pipelines that overlap only Vector-to-Cube operand gathers~\cite{li2026ascspmm}, AIC also streams completed 11-bin \intthirtytwo products back to AIV through a 2-slot L2-resident ring buffer for exact 160-bit carry folding across five 32-bit vector limbs and RNE rounding in AIV's on-chip Unified Buffer (UB) (\cref{fig:ascend_pipeline}).
Capacity-aware HBM slabbing adapts \cref{alg:ring_slab} to device memory headroom, and wide $N{=}512$ runs split into 256-column stripes that share one pre-encoded $A$ plan.
On irregular graphs with excessive 16-row padding, static preprocessing assigns dense rows to AIC Cube and peels ultra-sparse tails onto exact FP64 CSR kernels on AIV (CSR Bypass).

\smallskip
\noindent\textbf{In-Kernel Three-Stage Error Check.} To verify every output within $8u$ entirely on the NPU, a lightweight prepass computes each row's 1D error factor $R(i)$ (\cref{sec:design_slicing}), and the AIV rounding epilogue checks every output in three stages:
\begin{enumerate}[leftmargin=*,nosep]
  \item \textbf{Exponent Margin Test:} Accept outputs satisfying $|\tilde{C}_{ij}| \ge 2^{51} R(i)\,2^{e_b(j)}$, which proves post-RNE error $< 8u(|A||B|)_{ij}$ with zero extra memory reads.
  \item \textbf{Bounded Row Sampling:} For borderline entries, AIV samples up to 16 evenly strided nonzeros along row $i$ at stride $\lceil d_i/16 \rceil$ to form a lower bound on $(|A||B|)_{ij}$; entries proven within $4u$ pre-rounding are accepted with post-RNE error guaranteed below $8u$.
  \item \textbf{Exact Multi-Limb AIV Repair:} Remaining flagged entries enter a compact repair queue for exact re-evaluation in a 4,288-bit fixed-point Kulisch accumulator on AIV of $67{\times}64$-bit limbs scaled at $2^{-2148}$, spanning the full IEEE-754 FP64 product exponent range, followed by single-step RNE rounding before committing $C$.
\end{enumerate}

\section{Evaluation}
\label{sec:eval}

We evaluate \sysname across three accelerators and 1,227 SuiteSparse matrices: we validate our dual-level Roofline model, measure full-suite GPU speedups, isolate individual mechanisms and preprocessing cost, verify FP64 accuracy, test portability on Ascend~910B3, and evaluate end-to-end iterative solvers.

\subsection{Experimental Methodology}
\label{sec:eval_setup}

We summarize our hardware platforms, SuiteSparse benchmark selection, baselines, and accuracy verification protocol.

\smallskip
\noindent\textbf{Hardware and Software.} We evaluate NVIDIA RTX~4090 and RTX~5090 under CUDA~12.9 alongside Huawei Ascend~910B3 under CANN~8.5.0 on dedicated single-accelerator nodes (\cref{tab:hw_asymmetry}), with multi-threaded OpenMP host preprocessing on GPUs.

\smallskip
\noindent\textbf{Benchmark Suite.} From the 2,904 SuiteSparse matrices~\cite{davis2011suitesparse}, we select all 1,227 non-complex matrices with at least $10^5$ numeric nonzeros after dropping explicit zeros, and load real and pattern entries as FP64.
On GPUs, \cref{eq:routing_rule} partitions them into 517 CB and 710 MB operators across $N \in \{64, 128, 256, 512\}$ under \texttt{fixedA} and \texttt{updatedA}; 493 of the CB matrices fit single-card 24/32~GB memory and our packed row-degree domain, while the remaining 24 route directly to native fallback.
On Ascend~910B3, we evaluate the 1,188 matrices with 32-bit CSR indices within the single-GPU 32~GB memory scope so both platforms share an aligned benchmark pool.

\smallskip
\noindent\textbf{Baselines.} All GPU methods run on identical row-major FP64 $B$ and $C$ layouts inside captured CUDA Graphs over fresh Gaussian FP64 $B$, with two warmups and five timed replays, and measure full FP64-in to FP64-out latency; under \texttt{updatedA}, timing includes per-call on-device re-encoding of updated $A$ values.
We compare against four native FP64 libraries: the fastest of \texttt{cuSPARSE}'s three CSR algorithms~\cite{naumov2010cusparse}, alongside \texttt{ASpT}~\cite{hong2019aspt}, \texttt{RoDe}~\cite{pang2024rode}, and \texttt{Sputnik}~\cite{gale2020sputnik} adapted to FP64 row-major wide-RHS layouts with scheduling unchanged.
On Ascend~910B3, since CANN~8.5.0 provides no native FP64 \spmm, we compare against two pure-vector AIV FP64 emulators, compensated triple-float and split-integer CSR, the FP32/FP16 NPU libraries \texttt{Ascend-\allowbreak SpMM}~\cite{wang2026ascendspmm} and \texttt{AscSpMM}~\cite{li2026ascspmm}, and the paired 24-core, 24-thread Kunpeng-920 CPU OpenMP FP64 baseline.

\smallskip
\noindent\textbf{Accuracy Verification.} Every output is verified elementwise in original coordinates against an exact fixed-point Kulisch accumulator on GPUs and a 113-bit \texttt{binary128} host reference on Ascend.
We report pass rates under both the classical FP64 bound ($d_i u$) and the constant $8u$ bound in \cref{eq:8u_criterion}, along with the share within $1u$ and median normalized error $\eta$.
Headline speedups are computed over runs satisfying the classical FP64 $d_i u$ bound.

\subsection{Dual-Level Roofline Model Validation}
\label{sec:eval_roofline}

\begin{figure*}[t]
\centering
\begin{tikzpicture}
\begin{groupplot}[
  group style={group size=2 by 1, horizontal sep=13mm},
  width=0.47\textwidth,
  height=4.05cm,
  set layers,
  tick label style={font=\scriptsize},
  label style={font=\footnotesize},
  title style={font=\footnotesize\bfseries, yshift=-1.0mm},
  legend style={font=\tiny, cells={anchor=west}, inner sep=1.1pt, fill=white, fill opacity=0.95, draw=black!35},
  ymajorgrids=true,
  grid style={solid, black!10, line width=0.35pt}
]
\nextgroupplot[
  title={(a) Dual-Level Roofline on RTX~4090 (\texttt{fixedA})},
  xmode=log, ymode=log,
  xmin=0.25, xmax=92,
  ymin=0.11, ymax=42.0,
  xlabel={Native FP64 DRAM Intensity $I_{\mathrm{DRAM}}(N)$ (FLOP/B)},
  ylabel={Effective FP64 Throughput (TF/s)},
  log basis x=10, log basis y=10,
  xtick={0.3,1,3,10,30}, xticklabels={0.3,1,3,10,30},
  ytick={0.2,0.5,1,2,5,10}, yticklabels={0.2,0.5,1,2,5,10},
  legend columns=2,
  legend style={at={(0.5,-0.32)}, anchor=north, /tikz/every even column/.append style={column sep=5pt}}
]
\begin{pgfonlayer}{axis background}
\fill[pltRoseBg, fill opacity=0.45]  (axis cs:0.25,0.11) rectangle (axis cs:1.28,42.0);
\fill[pltAmberBg, fill opacity=0.42] (axis cs:1.28,0.72) rectangle (axis cs:92,1.29);
\fill[pltSageBg, fill opacity=0.40]  (axis cs:1.28,1.29) rectangle (axis cs:92,42.0);
\end{pgfonlayer}
\node[font=\tiny\bfseries, text=pltRose!90!black, anchor=north west] at (axis cs:0.27, 37.5) {Memory-Bound};
\node[font=\tiny\bfseries, text=pltAmber!90!black, anchor=west] at (axis cs:2.35, 0.89) {L2-Wall};
\node[font=\tiny\bfseries, text=pltSage!90!black, anchor=north west] at (axis cs:5.8, 37.5) {IMMA Sweet Spot};

\addplot[pltInk, thick, domain=0.25:1.28, samples=2] {1.008*x};
\addlegendentry{Native FP64 roof ($1.29\text{ TF/s}$)}
\addplot[pltInk, thick, domain=1.28:92, samples=2, forget plot] {1.29};

\addplot[pltSteel, thick, domain=0.25:9.28, samples=2] {0.593*x};
\addlegendentry{EmuSpMM IMMA / DRAM slope}
\addplot[pltSteel, thick, domain=9.28:92, samples=2, forget plot] {5.50};

\addplot[pltSteelLt, densely dashed, thick, domain=16.0:92, samples=2, forget plot] {9.50};
\addplot[pltSteelLt, densely dashed, thick, domain=9.28:16.0, samples=2, forget plot] {0.593*x};

\addplot[pltSage, dashdotted, thick, domain=5.65:92, samples=2] {3.35};
\addlegendentry{8-Row / 1-Row L2 ceilings}

\addplot[pltRose, dashed, thick, domain=0.25:92, samples=2, forget plot] {1.14};

\node[font=\tiny, text=pltSteel!85!black, anchor=south east, inner sep=0.4pt] at (axis cs:88, 10.3) {Low-$\rho_8$ IMMA ($9.5$)};
\node[font=\tiny, text=pltSteel, anchor=south east, inner sep=0.4pt] at (axis cs:88, 5.85) {Med.-$\rho_8$ ($5.5$)};
\node[font=\tiny, text=pltSage!90!black, anchor=north east, inner sep=0.4pt] at (axis cs:88, 3.12) {8-Row L2 ($3.35$)};
\node[font=\tiny, text=pltInk, anchor=south east, inner sep=0.4pt] at (axis cs:88, 1.38) {Native ($1.29$)};
\node[font=\tiny, text=pltRose!90!black, anchor=north east, inner sep=0.4pt] at (axis cs:88, 1.03) {1-Row L2 ($1.14$)};

\draw[pltMuted, densely dotted] (axis cs:1.28,0.11) -- (axis cs:1.28,42.0);
\node[font=\tiny, text=pltMuted, anchor=west, inner sep=0.4pt] at (axis cs:1.38, 19.5) {FP64 ridge $1.28$};

\addplot[only marks, mark=*, mark size=1.8pt, pltSteel] coordinates {
  (25.56, 5.856) (18.60, 5.863) (5.08, 2.237) (6.86, 2.183) (10.87, 3.263)
};
\addlegendentry{\sysname (CB / L2-wall / MB)}

\addplot[only marks, mark=triangle*, mark size=2.1pt, pltAmber, forget plot] coordinates {(9.32, 1.045)};

\addplot[only marks, mark=square*, mark size=1.7pt, pltRose, forget plot] coordinates {
  (0.98, 0.373) (0.49, 0.201) (0.40, 0.184)
};

\addplot[only marks, mark=o, mark size=1.6pt, pltInk!70] coordinates {
  (25.56, 1.132) (18.60, 1.276) (5.08, 1.121) (6.86, 1.103) (10.87, 1.212) (9.32, 1.137) (0.98, 0.497) (0.49, 0.398) (0.40, 0.295)
};
\addlegendentry{\texttt{cuSPARSE} FP64 (matched)}

\node[font=\tiny, text=pltInk, anchor=north, inner sep=0.35pt] at (axis cs:25.56, 5.02) {\texttt{heart2}};
\node[font=\tiny, text=pltInk, anchor=south east, inner sep=0.35pt] at (axis cs:17.2, 6.45) {\texttt{TSOPF}};
\node[font=\tiny, text=pltInk, anchor=south east, inner sep=0.35pt] at (axis cs:4.78, 2.38) {\texttt{pwtk}};
\node[font=\tiny, text=pltInk, anchor=north, inner sep=0.3pt] at (axis cs:6.86, 1.92) {\texttt{Si41}};
\node[font=\tiny, text=pltInk, anchor=north west, inner sep=0.3pt] at (axis cs:11.6, 3.02) {\texttt{JP}};
\node[font=\tiny, text=pltInk, anchor=north, inner sep=0.3pt] at (axis cs:9.32, 0.68) {\texttt{appu}};
\node[font=\tiny, text=pltInk, anchor=west, inner sep=0.3pt] at (axis cs:1.38, 0.36) {\texttt{finan512}};
\node[font=\tiny, text=pltInk, anchor=west, inner sep=0.35pt] at (axis cs:0.56, 0.145) {\texttt{lp\_pds\_20}/\texttt{enron}};

\nextgroupplot[
  title={(b) Speedup vs.\ $\bar{d}_{\mathrm{eff}} = 2\,\nnz/(m+k)$ (4,440 RTX~4090 Runs)},
  xmode=log,
  xmin=1.0, xmax=1200,
  ymin=0.0, ymax=5.4,
  xlabel={Effective Harmonic Degree $\bar{d}_{\mathrm{eff}} = 2\,\nnz/(m+k)$},
  ylabel={Speedup over \texttt{cuSPARSE} FP64},
  log basis x=10,
  xtick={1,4,16,64,256,1000}, xticklabels={1,4,16,64,256,1000},
  ytick={0,1,2,3,4,5}, yticklabels={0,1,2,3,4,5},
  legend columns=2,
  legend style={at={(0.5,-0.32)}, anchor=north, /tikz/every even column/.append style={column sep=4pt}}
]
\addplot[name path=p90, draw=none, forget plot] coordinates {
  (2.12,0.817) (3.87,0.851) (6.32,0.927) (9.80,0.957) (13.86,1.141)
  (18.76,1.474) (26.53,1.923) (39.19,2.421) (58.79,2.600) (88.99,3.448)
  (140.71,4.525) (268.33,4.780) (894.43,5.201)
};
\addplot[name path=p10, draw=none, forget plot] coordinates {
  (2.12,0.535) (3.87,0.531) (6.32,0.482) (9.80,0.473) (13.86,0.557)
  (18.76,0.661) (26.53,0.826) (39.19,0.962) (58.79,1.273) (88.99,0.949)
  (140.71,1.359) (268.33,1.873) (894.43,1.759)
};
\addplot[pltSteelLt!38] fill between[of=p10 and p90];
\addlegendentry{p10--p90 band (4,440 runs)}

\addplot[only marks, mark=*, mark size=0.8pt, pltSteel, opacity=0.50] coordinates {
  (16.03,1.281) (17.09,1.044) (19.31,0.840) (20.80,1.423) (21.57,1.638) (21.80,1.449) (23.64,1.292) (25.04,1.325) (26.35,1.363) (27.74,0.863)
  (30.29,1.890) (30.78,1.416) (31.89,1.818) (33.00,1.691) (33.71,1.264) (34.74,1.310) (34.84,1.524) (35.76,1.100) (39.06,2.314) (40.04,2.066)
  (41.53,2.900) (42.95,2.454) (44.74,1.740) (47.00,2.680) (49.43,2.130) (51.21,2.468) (52.78,2.069) (54.67,1.778) (56.41,1.379) (58.82,2.557)
  (59.50,2.047) (64.80,2.766) (68.05,1.449) (70.19,1.254) (72.63,2.247) (74.54,1.253) (78.06,1.386) (87.58,3.191) (101.41,3.565) (123.47,4.286)
  (150.62,2.569) (172.98,1.257) (291.92,3.320) (452.13,1.991) (291.92,5.170)
};
\addlegendentry{CB sample ($\bar{d}_{\mathrm{eff}}{\ge}16$)}

\addplot[only marks, mark=square*, mark size=0.8pt, pltAmber, opacity=0.50] coordinates {
  (2.11,0.767) (2.57,0.738) (2.67,0.765) (2.83,0.714) (3.05,0.760) (3.30,0.520) (3.81,0.856) (4.00,0.309) (4.25,0.726) (4.68,0.741)
  (4.80,0.628) (4.86,0.837) (4.91,0.811) (4.96,0.693) (5.00,0.589) (5.44,0.747) (5.61,0.835) (5.99,0.623) (6.17,0.876) (6.24,0.658)
  (6.50,0.696) (6.71,0.619) (6.88,1.012) (6.96,0.410) (7.02,1.143) (7.46,1.190) (7.71,1.049) (8.24,0.526) (8.75,0.657) (9.25,0.646)
  (9.77,0.766) (10.07,0.899) (10.66,0.879) (11.10,0.769) (11.54,0.736) (12.17,0.469) (12.47,0.862) (12.99,1.011) (13.63,1.032) (13.93,0.863)
  (14.20,0.174) (15.39,1.116) (15.91,0.997)
};
\addlegendentry{MB sample ($\bar{d}_{\mathrm{eff}}{<}16$)}

\addplot[only marks, mark=diamond, mark size=1.15pt, pltRose, opacity=0.60] coordinates {
  (17.31,0.602) (18.12,0.327) (20.49,0.612) (21.12,0.196) (24.47,0.277) (26.58,0.675)
  (41.33,0.556) (51.12,0.509) (55.48,0.697) (71.77,0.669) (92.29,1.159) (166.50,2.043) (278.21,0.673) (301.33,2.212)
};
\addlegendentry{Wide-rect.\ MB ($k{\ge}4m$)}

\addplot[pltSteel, very thick, mark=*, mark size=1.1pt] coordinates {
  (2.12,0.726) (3.87,0.730) (6.32,0.744) (9.80,0.757) (13.86,0.847)
  (18.76,1.019) (26.53,1.297) (39.19,1.590) (58.79,2.001) (88.99,2.148)
  (140.71,3.123) (268.33,4.150) (894.43,2.441)
};
\addlegendentry{Binned median}

\draw[pltInk!80, dashed, thick] (axis cs:16,0) -- (axis cs:16,5.4);
\draw[pltMuted, densely dotted] (axis cs:1,1.0) -- (axis cs:1200,1.0);
\draw[pltAmber, dashed, thick] (axis cs:1,0.745) -- (axis cs:16,0.745);
\node[font=\tiny, text=pltInk, fill=white, fill opacity=0.92, text opacity=1, inner sep=0.6pt, anchor=west] at (axis cs:19, 4.62) {CB cut $\bar{d}_{\mathrm{eff}}{=}16$};
\node[font=\tiny, text=pltAmber!90!black, fill=white, inner sep=0.5pt, align=left, anchor=west] at (axis cs:1.12, 2.08) {MB med.\ $0.74\times$\\($\beta_{\mathrm{DRAM}}{\approx}1.34$)};
\draw[->, pltAmber, thin] (axis cs:3.2, 1.55) -- (axis cs:4.5, 0.79);
\end{groupplot}
\end{tikzpicture}
\caption{Dual-level Roofline validation on RTX~4090 (\texttt{fixedA}): \textbf{(a)} modeled compute, L2, and DRAM ceilings vs.\ measured throughput on nine representative matrices; \textbf{(b)} full-suite speedup over \texttt{cuSPARSE} across 4,440 runs (stratified markers over binned median and p10--p90 band) vs.\ $\bar{d}_{\mathrm{eff}}$, marking the MB--CB crossover near $\bar{d}_{\mathrm{eff}}{=}16$.}
\Description{Two-panel figure. Panel (a) shows a shaded log-log dual-level Roofline on RTX 4090 distinguishing Memory-Bound, L2-Wall, and IMMA Sweet Spot regimes with native FP64 roof at 1.29 TF/s, EmuSpMM IMMA roofs at 5.5 TF/s and 9.5 TF/s, the 8-row L2 cache roof at 3.35 TF/s, the single-row L2 wall at 1.14 TF/s, full-spill DRAM slope at beta_DRAM equals 1.7, and measured scatter points for nine matrices against cuSPARSE FP64. Panel (b) plots speedup over cuSPARSE FP64 against effective harmonic degree for 4,440 qualified instances showing the transition from Memory-Bound into Compute-Bound above degree 16, empirical Memory-Bound median near 0.74x, and pale diamond markers for wide-rectangular k >= 4m Memory-Bound outliers.}
\label{fig:roofline_taxonomy}
\end{figure*}
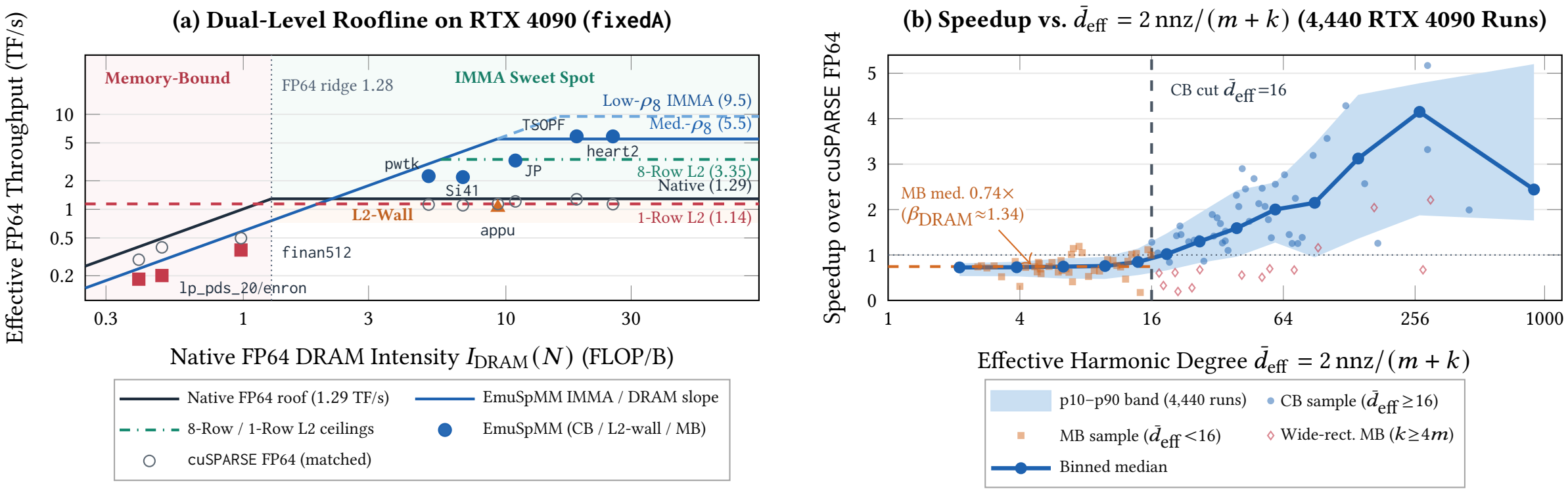

Our dual-level Roofline accurately predicts all nine regime transitions on RTX~4090 and pinpoints the suite-wide crossover at $\bar{d}_{\mathrm{eff}}{=}16$ (\cref{fig:roofline_taxonomy,tab:roofline_val}).
Evaluated with analytical $c_A{=}16$~bytes/nnz, $\beta_{\mathrm{DRAM}}{=}1.7$, and post-packing $\rho_8$, modeled throughput tracks measured performance closely across both regimes:
\begin{itemize}[leftmargin=*,nosep]
  \item \textbf{Breaking Native FP64.} On low-padding structured meshes (\texttt{heart2}, \texttt{TSOPF}), native FP64 sits at its scalar ceiling, whereas \sysname sustains over half of the IMMA roof and edges past the L2-only prediction via L1 hits.
  \item \textbf{L2 Reuse vs.\ L2 Wall.} Moderate-padding CB operators track the 8-row L2 ceiling (\cref{eq:l2_analytic}) as row grouping lowers \texttt{JP}'s padding below ungrouped CSR (\cref{tab:l2_wall}), whereas irregular \texttt{appu} collapses onto the predicted L2 wall.
  \item \textbf{DRAM Floor.} Below the native FP64 ridge, native \spmm is already DRAM-bound, so emulation follows the predicted full-eviction $1/\beta_{\mathrm{DRAM}}$ slope.
  \item \textbf{Suite-Wide Crossover.} Across all 4,440 paired runs in \cref{fig:roofline_taxonomy}(b), binned medians cross parity right at $\bar{d}_{\mathrm{eff}}{=}16$: MB graphs sit near the partial-reuse floor, wide-rectangular $k \ge 4m$ matrices stay below parity as predicted, and CB medians climb past $4\times$ and dip only in the rightmost bin where unstructured graphs incur higher padding $\rho_8$.
\end{itemize}

\begin{table}[t]
\centering
\caption{Roofline validation on nine row-grouped RTX~4090 matrices (\texttt{fixedA} vs.\ \texttt{cuSPARSE}), matching 9/9 regimes.}
\label{tab:roofline_val}
\scriptsize
\renewcommand{\arraystretch}{0.96}
\setlength{\tabcolsep}{3.3pt}
\begin{tabular}{@{}lcrrcccr@{}}
\toprule
\textbf{Matrix ($N$)} & \textbf{Reg.} & $I_{\mathrm{DRAM}}$ & $\rho_8$ & \textbf{Nat.$\to$Emu} & \textbf{Model} & \textbf{Nat./Emu} & \textbf{Spd.} \\
 &  & \textbf{(F/B)} &  & \textbf{Regime} & \textbf{(TF/s)} & \textbf{(TF/s)} &  \\
\midrule
\texttt{heart2} (512)      & CB & 25.6 & 1.27 & CB$\to$L2/IMMA & 5.16 & 1.13/5.86 & \textbf{5.17$\times$} \\
\texttt{TSOPF\_2052} (256) & CB & 18.6 & 1.13 & CB$\to$L2/IMMA & 5.59 & 1.28/5.86 & \textbf{4.59$\times$} \\
\texttt{pwtk} (128)        & CB & 5.08 & 1.79 & CB$\to$DRAM/L2 & 3.01 & 1.12/2.24 & \textbf{1.99$\times$} \\
\texttt{Si41Ge41H72} (128) & CB & 6.86 & 2.77 & CB$\to$L2      & 2.79 & 1.10/2.18 & \textbf{1.98$\times$} \\
\texttt{JP} (128)          & CB & 10.9 & 2.21 & CB$\to$L2      & 3.36 & 1.21/3.26 & \textbf{2.69$\times$} \\
\midrule
\texttt{appu} (128)        & CB & 9.32 & 7.49 & L2-wall        & 1.14 & 1.14/1.05 & 0.92$\times$          \\
\midrule
\texttt{finan512} (256)    & MB & 0.98 & 5.61 & DRAM ($1/\beta$) & 0.58 & 0.50/0.37 & 0.75$\times$        \\
\texttt{lp\_pds\_20} (128) & MB & 0.40 & 8.72 & DRAM ($1/\beta$) & 0.24 & 0.29/0.18 & 0.63$\times$        \\
\texttt{enron} (256)       & MB & 0.49 & 7.99 & DRAM ($1/\beta$) & 0.29 & 0.40/0.20 & 0.51$\times$        \\
\bottomrule
\end{tabular}
\end{table}

\subsection{Full-Suite GPU Performance}
\label{sec:eval_corpus}

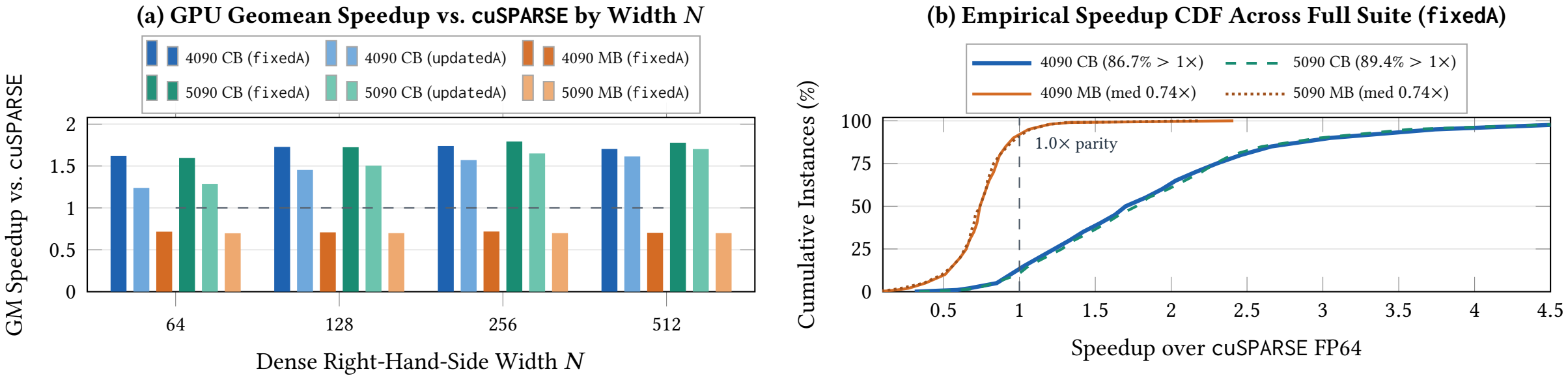
\begin{figure*}[t]
\centering
\begin{tikzpicture}
\begin{groupplot}[
  group style={group size=2 by 1, horizontal sep=13mm},
  width=0.47\textwidth,
  height=3.35cm,
  tick label style={font=\scriptsize},
  label style={font=\footnotesize},
  title style={font=\footnotesize\bfseries, yshift=5.8mm},
  legend style={font=\tiny, cells={anchor=west}, inner sep=1.1pt, fill=white, fill opacity=0.95, draw=black!35},
  ymajorgrids=true,
  grid style={solid, black!10, line width=0.35pt}
]
\nextgroupplot[
  title={(a) GPU Geomean Speedup vs.\ \texttt{cuSPARSE} by Width $N$},
  ybar,
  bar width=4.6pt,
  ymin=0, ymax=2.08,
  ytick={0,0.5,1,1.5,2},
  symbolic x coords={64, 128, 256, 512},
  xtick=data,
  xlabel={Dense Right-Hand-Side Width $N$},
  ylabel={GM Speedup vs.\ \texttt{cuSPARSE}},
  enlarge x limits=0.18,
  legend columns=3,
  legend style={at={(0.5,1.02)}, anchor=south, /tikz/every even column/.append style={column sep=2.5pt}}
]
\addplot[fill=pltSteel, draw=none] coordinates {(64,1.622) (128,1.728) (256,1.739) (512,1.703)};
\addlegendentry{4090 CB (\texttt{fixedA})}
\addplot[fill=pltSteelLt, draw=none] coordinates {(64,1.239) (128,1.453) (256,1.571) (512,1.614)};
\addlegendentry{4090 CB (\texttt{updatedA})}
\addplot[fill=pltAmber, draw=none] coordinates {(64,0.716) (128,0.708) (256,0.718) (512,0.703)};
\addlegendentry{4090 MB (\texttt{fixedA})}
\addplot[fill=pltSage, draw=none] coordinates {(64,1.597) (128,1.724) (256,1.792) (512,1.778)};
\addlegendentry{5090 CB (\texttt{fixedA})}
\addplot[fill=pltSageLt, draw=none] coordinates {(64,1.287) (128,1.504) (256,1.650) (512,1.702)};
\addlegendentry{5090 CB (\texttt{updatedA})}
\addplot[fill=pltAmberLt, draw=none] coordinates {(64,0.697) (128,0.699) (256,0.699) (512,0.699)};
\addlegendentry{5090 MB (\texttt{fixedA})}
\draw[pltInk!75, dashed] (axis cs:64,1.0) -- (axis cs:512,1.0);

\nextgroupplot[
  title={(b) Empirical Speedup CDF Across Full Suite (\texttt{fixedA})},
  xmin=0.1, xmax=4.5,
  ymin=0, ymax=102,
  xlabel={Speedup over \texttt{cuSPARSE} FP64},
  ylabel={Cumulative Instances (\%)},
  xtick={0.5,1,1.5,2,2.5,3,3.5,4,4.5},
  ytick={0,25,50,75,100},
  legend columns=2,
  legend style={at={(0.5,1.02)}, anchor=south, /tikz/every even column/.append style={column sep=4pt}}
]
\addplot[pltSteel, very thick] coordinates {
  (0.31,0) (0.59,1) (0.67,2) (0.85,5) (0.94,10) (1.03,15) (1.13,20) (1.23,25) (1.33,30) (1.42,35)
  (1.53,40) (1.63,45) (1.70,50) (1.83,55) (1.94,60) (2.03,65) (2.16,70) (2.30,75) (2.46,80) (2.66,85)
  (3.05,90) (3.74,95) (4.50,97.6)
};
\addlegendentry{4090 CB ($86.7\%$ $>1\times$)}

\addplot[pltSage, thick, dashed] coordinates {
  (0.34,0) (0.61,1) (0.72,2) (0.83,5) (0.99,10) (1.06,15) (1.17,20) (1.28,25) (1.36,30) (1.47,35)
  (1.57,40) (1.66,45) (1.77,50) (1.85,55) (1.98,60) (2.09,65) (2.20,70) (2.29,75) (2.40,80) (2.60,85)
  (2.98,90) (3.57,95) (4.50,97.8)
};
\addlegendentry{5090 CB ($89.4\%$ $>1\times$)}

\addplot[pltAmber, thick] coordinates {
  (0.07,0) (0.19,1) (0.27,2) (0.38,5) (0.51,10) (0.56,15) (0.61,20) (0.65,25) (0.67,30) (0.70,35)
  (0.72,40) (0.73,45) (0.74,50) (0.76,55) (0.78,60) (0.80,65) (0.83,70) (0.85,75) (0.87,80) (0.91,85)
  (0.96,90) (1.06,95) (1.20,98) (1.33,99) (2.41,100)
};
\addlegendentry{4090 MB (med $0.74\times$)}

\addplot[pltAmber!75!black, thick, densely dotted] coordinates {
  (0.05,0) (0.15,1) (0.22,2) (0.37,5) (0.49,10) (0.56,15) (0.61,20) (0.64,25) (0.67,30) (0.68,35)
  (0.70,40) (0.71,45) (0.74,50) (0.76,55) (0.78,60) (0.79,65) (0.81,70) (0.83,75) (0.87,80) (0.92,85)
  (0.98,90) (1.07,95) (1.20,98) (1.31,99) (2.19,100)
};
\addlegendentry{5090 MB (med $0.74\times$)}

\draw[pltInk!80, dashed] (axis cs:1.0,0) -- (axis cs:1.0,102);
\node[font=\tiny, text=pltInk, fill=white, fill opacity=0.92, text opacity=1, inner sep=0.7pt, anchor=west] at (axis cs:1.08, 86) {$1.0\times$ parity};
\end{groupplot}
\end{tikzpicture}
\caption{Full-suite GPU scaling across 1,227 matrices: \textbf{(a)} GM speedup vs.\ \texttt{cuSPARSE} by width $N$; \textbf{(b)} empirical regime CDFs.}
\Description{Two-panel figure. Panel (a) shows grouped bar charts of geomean speedup over cuSPARSE across widths 64, 128, 256, and 512 for Compute-Bound fixedA, Compute-Bound updatedA, and Memory-Bound fixedA on RTX 4090 and RTX 5090. Panel (b) shows empirical cumulative distribution functions across cuSPARSE-paired instances separating Compute-Bound from Memory-Bound regimes.}
\label{fig:widths_cdf}
\end{figure*}

Across all 1,227 SuiteSparse matrices, \sysname delivers consistent Compute-Bound speedups on both Ada and Blackwell GPUs and sustains positive full-suite gains through zero-profiling backend routing (\cref{tab:full_corpus,fig:widths_cdf}).

\begin{table}[t]
\centering
\caption{Full-suite GPU geomean speedup across 1,227 SuiteSparse matrices ($N{\in}\{64..512\}$; \textbf{bold} $>1.0\times$).}
\label{tab:full_corpus}
\scriptsize
\renewcommand{\arraystretch}{0.96}
\setlength{\tabcolsep}{4.1pt}
\begin{tabular}{@{}llr@{\hspace{8pt}}cccc@{}}
\toprule
\multirow{2}{*}[-2pt]{\textbf{\makecell[l]{GPU /\\Lifetime}}} & \multirow{2}{*}[-2pt]{\textbf{Regime}} & \multirow{2}{*}[-2pt]{\textbf{Runs}} & \multicolumn{4}{c}{\textbf{Geomean Speedup over Baselines}} \\
\cmidrule{4-7}
 &  &  & \textbf{cuSPARSE} & \textbf{ASpT} & \textbf{RoDe} & \textbf{Sputnik} \\
\midrule
\multirow{3}{*}{\makecell[l]{RTX~4090\\\texttt{fixedA}}}   & Compute-Bound & 1,920 & \textbf{1.697$\times$} & \textbf{1.733$\times$} & \textbf{2.074$\times$} & \textbf{1.986$\times$} \\
         & Memory-Bound  & 2,520 & 0.711$\times$          & 0.747$\times$          & 0.744$\times$          & 0.989$\times$ \\
         & \textbf{Routed All} & \textbf{4,440} & \textbf{1.251$\times$} & \textbf{1.298$\times$} & \textbf{1.404$\times$} & \textbf{1.618$\times$} \\
\midrule
\multirow{3}{*}{\makecell[l]{RTX~4090\\\texttt{updatedA}}} & Compute-Bound & 1,921 & \textbf{1.459$\times$} & \textbf{1.579$\times$} & \textbf{1.771$\times$} & \textbf{1.705$\times$} \\
         & Memory-Bound  & 2,520 & 0.674$\times$          & 0.731$\times$          & 0.701$\times$          & 0.932$\times$ \\
         & \textbf{Routed All} & \textbf{4,441} & \textbf{1.173$\times$} & \textbf{1.271$\times$} & \textbf{1.309$\times$} & \textbf{1.511$\times$} \\
\midrule
\multirow{3}{*}{\makecell[l]{RTX~5090\\\texttt{fixedA}}}   & Compute-Bound & 1,940 & \textbf{1.721$\times$} & \textbf{1.708$\times$} & \textbf{1.989$\times$} & \textbf{2.270$\times$} \\
         & Memory-Bound  & 2,544 & 0.698$\times$          & 0.725$\times$          & 0.783$\times$          & \textbf{1.324$\times$} \\
         & \textbf{Routed All} & \textbf{4,484} & \textbf{1.261$\times$} & \textbf{1.284$\times$} & \textbf{1.436$\times$} & \textbf{2.044$\times$} \\
\midrule
\multirow{3}{*}{\makecell[l]{RTX~5090\\\texttt{updatedA}}} & Compute-Bound & 1,941 & \textbf{1.526$\times$} & \textbf{1.587$\times$} & \textbf{1.757$\times$} & \textbf{2.008$\times$} \\
         & Memory-Bound  & 2,544 & 0.667$\times$          & 0.714$\times$          & 0.747$\times$          & \textbf{1.264$\times$} \\
         & \textbf{Routed All} & \textbf{4,485} & \textbf{1.198$\times$} & \textbf{1.267$\times$} & \textbf{1.361$\times$} & \textbf{1.940$\times$} \\
\bottomrule
\end{tabular}

\vspace{1.5pt}
\par\noindent\parbox{\columnwidth}{\scriptsize Runs: paired \sysname/\texttt{cuSPARSE} instances passing $d_i u$ (the 1-run \texttt{fixedA}/\texttt{updatedA} difference is a single borderline $d_i{=}1$ case).}
\end{table}

On the CB matrices, \sysname outperforms all four native FP64 libraries under both \texttt{fixedA} and online \texttt{updatedA}.
Speedups over \texttt{cuSPARSE} peak at \textbf{5.75$\times$} on RTX~4090 (\texttt{exdata\_1}) and \textbf{5.45$\times$} on RTX~5090 (\texttt{TSOPF\_RS\_b2383}), whereas raw emulation on the MB matrices sits near the predicted $1/\beta_{\mathrm{DRAM}}$ floor (\cref{tab:full_corpus}).
Zero-profiling backend routing (\cref{eq:routing_rule}) pairs emulated CB runs with native \texttt{cuSPARSE} on MB inputs; this delivers positive full-suite speedups across every baseline and lifetime and captures $98\%$ of oracle throughput at ${\approx}90\%$ classification accuracy.
Appending a post-packing L2-wall filter via \cref{eq:l2_analytic} prunes high-padding outliers and lifts CB \texttt{fixedA} win rates above $91\%$.

\cref{fig:widths_cdf}(a) confirms steady CB \texttt{fixedA} speedups across $N{=}64$--$512$, while \texttt{updatedA} climbs monotonically as device $A$-refresh amortizes over wider RHS blocks.
\cref{fig:widths_cdf}(b) shows a clean regime split on both GPUs, where nearly $90\%$ of CB runs beat \texttt{cuSPARSE} and MB runs cluster below parity.

\subsection{Mechanism Ablations and Preprocessing Cost}
\label{sec:eval_ablation}

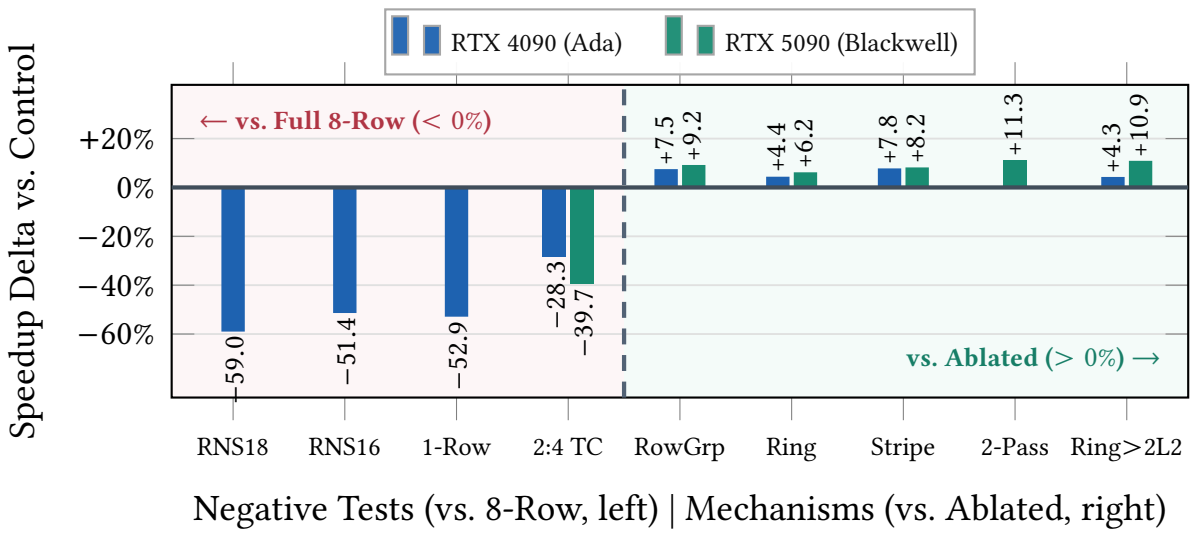
\begin{figure}[t]
\centering
\begin{tikzpicture}
\begin{axis}[
  width=0.98\columnwidth,
  height=3.65cm,
  set layers,
  ybar,
  bar width=4.4pt,
  xmin=0.45, xmax=9.55,
  ymin=-86, ymax=42,
  ytick={-60,-40,-20,0,20},
  yticklabels={$-60\%$,$-40\%$,$-20\%$,$0\%$,$+20\%$},
  xtick={1,2,3,4,5,6,7,8,9},
  xticklabels={RNS18,RNS16,1-Row,2:4 TC,RowGrp,Ring,Stripe,2-Pass,Ring{$>$}2L2},
  tick label style={font=\scriptsize},
  xticklabel style={font=\tiny},
  label style={font=\footnotesize},
  xlabel={Negative Tests (vs.\ 8-Row, left) \textbar{} Mechanisms (vs.\ Ablated, right)},
  ylabel={Speedup Delta vs.\ Control},
  ymajorgrids=true,
  grid style={solid, black!12, line width=0.35pt},
  legend columns=2,
  legend style={font=\tiny, cells={anchor=west}, inner sep=1.1pt, fill=white, fill opacity=0.95, draw=black!35, at={(0.5,1.03)}, anchor=south, /tikz/every even column/.append style={column sep=6pt}},
  nodes near coords,
  nodes near coords style={/pgf/number format/fixed, /pgf/number format/fixed zerofill, /pgf/number format/precision=1, font=\tiny, rotate=90, inner sep=0.6pt}
]
\begin{pgfonlayer}{axis background}
\fill[pltRoseBg, fill opacity=0.45] (axis cs:0.45,-86) rectangle (axis cs:4.50,42);
\fill[pltSageBg, fill opacity=0.42] (axis cs:4.50,-86) rectangle (axis cs:9.55,42);
\end{pgfonlayer}
\addplot[fill=pltSteel, draw=none, bar shift=-2.6pt,
  nodes near coords={+\pgfmathprintnumber{\pgfplotspointmeta}},
  every node near coord/.append style={anchor=west, yshift=0.3pt}
] coordinates {
  (5,7.5) (6,4.4) (7,7.8) (9,4.3)
};
\addlegendentry{RTX~4090 (Ada)}
\addplot[fill=pltSage, draw=none, bar shift=2.6pt,
  nodes near coords={+\pgfmathprintnumber{\pgfplotspointmeta}},
  every node near coord/.append style={anchor=west, yshift=0.3pt}
] coordinates {
  (5,9.2) (6,6.2) (7,8.2) (9,10.9)
};
\addlegendentry{RTX~5090 (Blackwell)}
\addplot[fill=pltSage, draw=none, bar shift=0pt, forget plot,
  nodes near coords={+\pgfmathprintnumber{\pgfplotspointmeta}},
  every node near coord/.append style={anchor=west, yshift=0.3pt}
] coordinates {
  (8,11.3)
};
\addplot[fill=pltSteel, draw=none, bar shift=0pt, forget plot,
  every node near coord/.append style={anchor=east, yshift=-0.3pt}
] coordinates {
  (1,-59.0) (2,-51.4) (3,-52.9)
};
\addplot[fill=pltSteel, draw=none, bar shift=-2.6pt, forget plot,
  every node near coord/.append style={anchor=east, yshift=-0.3pt}
] coordinates {
  (4,-28.3)
};
\addplot[fill=pltSage, draw=none, bar shift=2.6pt, forget plot,
  every node near coord/.append style={anchor=east, yshift=-0.3pt}
] coordinates {
  (4,-39.7)
};
\draw[pltInk!85, thick] (axis cs:0.45,0) -- (axis cs:9.55,0);
\draw[pltMuted, densely dashed, thick] (axis cs:4.50,-86) -- (axis cs:4.50,42);
\node[font=\tiny\bfseries, text=pltRose!90!black, anchor=north west] at (axis cs:0.54, 38.5) {$\leftarrow$ vs.\ Full 8-Row ($<0\%$)};
\node[font=\tiny\bfseries, text=pltSage!90!black, anchor=south east] at (axis cs:9.46, -82.5) {vs.\ Ablated ($>0\%$) $\rightarrow$};
\end{axis}
\end{tikzpicture}
\caption{Controlled GPU ablations: negative alternatives vs.\ full 8-row emulation (left; RTX~4090 \texttt{RNS18}/\texttt{RNS16} and \texttt{1-Row}, dual-GPU \texttt{2:4 TC}) and mechanism gains vs.\ ablated controls (right; dual-GPU except Blackwell-only \texttt{2-Pass} Ring, with \texttt{Ring$>$2L2} denoting $V_B{>}2C_{\mathrm{L2}}$).}
\Description{Single-column grouped vertical bar chart showing percentage speedup delta against control, comparing negative tests below zero percent (RNS18 at minus 59.0 percent, RNS16 at minus 51.4 percent, 1-Row at minus 52.9 percent, 2:4 TC at minus 28.3 percent on 4090 and minus 39.7 percent on 5090) against EmuSpMM design gains above zero percent (RowGrp at plus 7.5 and plus 9.2 percent, Ring at plus 4.4 and plus 6.2 percent, Stripe at plus 7.8 and plus 8.2 percent, 2-Pass Ring at plus 11.3 percent on 5090, and large Ring above 2x L2 at plus 4.3 and plus 10.9 percent).}
\label{fig:ablations}
\end{figure}

Controlled paired ablations confirm that every memory-hierarchy mechanism adds measurable speedup while four alternative designs validate our Roofline ceilings (\cref{fig:ablations}); host preprocessing completes in tens of milliseconds, dominated by row grouping and panel packing.

\begin{itemize}[leftmargin=*,nosep]
  \item \textbf{Column-Overlap Row Grouping.} Grouping rows by column overlap cuts median 8-row padding $\rho_8$ by $38\%$, from $5.20$ in CSR down to $3.24$, without permuting $B$ or $C$; it beats both unpermuted CSR and Reverse Cuthill-McKee (RCM) ordering, whose higher padding of $\rho_8{=}4.40$ outweighs its narrower bandwidth (\cref{fig:ablations}).
  \item \textbf{DRAM Traffic and Capacity Control.} Roughly one-fifth of executed runs overflow L2 and engage L2-Ring or cache striping. On \texttt{pwtk}, cyclic slot reuse cuts DRAM traffic by $15\%$--$18\%$ and drops $\beta_{\mathrm{DRAM}}$ from ${\approx}1.3$ to $1.1$, with larger speedups on large-overflow \texttt{Ring$>$2L2} matrices; cache striping covers globally spanning wide-RHS inputs, and capacity-bounded Ring reclaims out-of-memory inputs at up to $31.9\times$ smaller $B$ footprint.
  \item \textbf{Blackwell Register Occupancy.} On RTX~5090, two-pass 4-slice streaming reduces Ring register usage from 130 to 128 per thread. This restores four thread blocks per SM with zero spills and delivers the \texttt{2-Pass} gain in \cref{fig:ablations}.
  \item \textbf{Alternative Designs.} All four alternative designs on the left of \cref{fig:ablations} confirm \cref{eq:dual_roofline}: unshared single-row packing saturates L2 bandwidth; 2:4 Sparse Tensor Core schedules regress because metadata and memory ceilings nullify doubled peak compute; and 16-/18-modulus RNS prototypes across 20 SuiteSparse matrices issue over $3\times$ fewer Tensor Core instructions but run over $2\times$ slower from doubled residue traffic and CRT overhead.
\end{itemize}

\smallskip
\noindent\textbf{Preprocessing Cost.} Across all 493 GPU-executable CB matrices, multi-threaded host preprocessing takes a median of \textbf{33.0~ms} on RTX~4090 and \textbf{43.0~ms} on RTX~5090.
This cost is comparable to structure-transforming native baselines, whose medians span 13--38~ms for \texttt{RoDe} and 25--77~ms for \texttt{ASpT}, versus 1--5~ms for format-preserving \texttt{cuSPARSE} and \texttt{Sputnik}.
Host setup splits consistently across both platforms: column-overlap row grouping takes $65\%$--$67\%$, $K{=}32$ panel packing takes $30\%$--$32\%$, and ring lifetime scanning (\cref{alg:ring_slab}) takes only ${\approx}2\%$, or under $1$~ms median.
One-time device initialization, covering H2D upload, initial $A$ encoding, and CUDA Graph capture, adds a $6.9$~ms median on RTX~4090, or $21\%$ of total cold setup.
Short cold-start solves can therefore skip row grouping to cut roughly two-thirds of host setup latency at the cost of the $7.5\%$--$9.2\%$ kernel gain in \cref{fig:ablations}.
Compacted device $A$ storage stays near CSR at a $1.19\times$ median across ten solver matrices, spanning $0.97\times$--$1.72\times$, and median CB kernel break-even is 139--288 calls, which amortizes rapidly inside iterative solvers.

\subsection{FP64 Accuracy Verification}
\label{sec:eval_accuracy}

Across roughly 9,000 executed runs per GPU, \sysname's 62-bit RNE core matches native FP64 reliability while achieving tighter median precision than all four native libraries, and optional checking guarantees $100\%$ $8u$ compliance even under extreme exponent spans (\cref{tab:gpu_accuracy,tab:diag_scaling}).

\begin{table}[t]
\centering
\caption{GPU FP64 accuracy across executed \texttt{fixedA}+\texttt{updatedA} runs: $d_i u$, constant $8u$, and \mbox{${\le}1u$} share / median $\eta$ (in $u$).}
\label{tab:gpu_accuracy}
\scriptsize
\renewcommand{\arraystretch}{0.96}
\setlength{\tabcolsep}{2.2pt}
\begin{tabular}{@{}l@{\hspace{3pt}}rrc@{\hspace{5pt}}rrc@{}}
\toprule
 & \multicolumn{3}{c}{\textbf{RTX~4090}} & \multicolumn{3}{c}{\textbf{RTX~5090}} \\
\cmidrule(r{4pt}){2-4}\cmidrule{5-7}
\textbf{Library / Mode} & \textbf{$d_i u$} & \textbf{$8u$} & \textbf{$\le\!1u$ / Med.} & \textbf{$d_i u$} & \textbf{$8u$} & \textbf{$\le\!1u$ / Med.} \\
\midrule
\textbf{\sysname (62b RNE)}   & 99.5\% & 99.8\% & \textbf{98.6\%} / 0.62 & 99.5\% & 99.8\% & \textbf{98.6\%} / 0.62 \\
\textbf{\sysname (62b+check)} & 99.6\% & \textbf{100\%} & \textbf{98.2\%} / 0.62 & 99.6\% & \textbf{100\%} & \textbf{98.2\%} / 0.62 \\
\midrule
\texttt{cuSPARSE} (best)      & \textbf{100\%} & 99.5\% & 36.9\% / 1.17 & \textbf{100\%} & 97.9\% & 31.7\% / 1.27 \\
\texttt{cuSPARSE} (default)   & \textbf{100\%} & 98.4\% & 33.6\% / 1.22 & \textbf{100\%} & 95.7\% & 28.3\% / 1.34 \\
\texttt{ASpT}                 & \textbf{100\%} & 99.3\% & 28.2\% / 1.32 & \textbf{100\%} & 97.8\% & 20.1\% / 1.52 \\
\texttt{RoDe}                 & \textbf{100\%} & 98.2\% & 27.5\% / 1.32 & \textbf{100\%} & 94.8\% & 19.5\% / 1.53 \\
\texttt{Sputnik}              & \textbf{100\%} & 94.9\% & 21.1\% / 1.48 & \textbf{100\%} & 91.5\% & 13.0\% / 1.69 \\
\bottomrule
\end{tabular}
\end{table}

\begin{table}[t]
\centering
\caption{Diagonal scaling ($N{=}128$, 8 matrices) and $\Delta e{=}65$ counterexample: $8u$ pass counts / median repaired share.}
\label{tab:diag_scaling}
\scriptsize
\renewcommand{\arraystretch}{0.96}
\setlength{\tabcolsep}{4.0pt}
\begin{tabular}{@{}lcccc@{}}
\toprule
\textbf{Scaling Span} & \textbf{cuSPARSE} & \textbf{GPU 62b} & \textbf{GPU 62b+Check} & \textbf{Ascend} \\
\midrule
$\Delta e{=}0$                & 8/8   & \textbf{8/8} & \textbf{8/8} / 0.0\%   & \textbf{8/8} / 0.0\% \\
$\Delta e{=}8$                & 8/8   & \textbf{7/8} & \textbf{8/8} / 41--55\% & \textbf{8/8} / 6.2\% \\
$\Delta e{=}16$               & 8/8   & 0/8          & \textbf{8/8} / 99.9\%  & \textbf{8/8} / 99.7\% \\
$\Delta e{\in}[32,80]$        & 40/40 & 0/40         & \textbf{40/40} / 100\% & \textbf{40/40} / 100\% \\
\midrule
Counterexample ($\Delta e{=}65$) & 1/1 & 0/1          & \textbf{1/1} / 0.7\%   & \textbf{1/1} / 100\% \\
\bottomrule
\end{tabular}
\end{table}

Every native library passes $100\%$ under classical $d_i u$, whereas \sysname's 62-bit RNE fast path matches nearly all runs under both criteria and keeps over $98\%$ of runs within $1u$ at half \texttt{cuSPARSE}'s median error, avoiding floating-point summation drift (\cref{tab:gpu_accuracy}).
Opt-in error checking enforces \textbf{100\%} compliance under the $8u$ bound, though its $24.2\%$--$31.3\%$ median overhead on RTX~5090/4090 makes unchecked 62-bit RNE the better default on GPUs.
Because the checker gates on $8u$ rather than $d_i u$, a $0.4\%$ share of degree-1 rows with errors in $(1u, 5u]$ pass without triggering repair.

To probe dynamic-range limits, \cref{tab:diag_scaling} tests diagonal scaling $AB{=}(AD)(D^{-1}B)$ with span $\Delta e = \log_2(\max D / \min D)$, plus the adversarial counterexample $A_i{=}(1, 2^{-65})$ and $B_j{=}(2^{-65}, 1)^T$.
Consistent with \cref{eq:quant_bound}, unchecked 62-bit RNE handles moderate spans up to $\Delta e{=}8$ before underflowing at $\Delta e \ge 16$, whereas opt-in GPU checking on both GPUs and \texttt{Ascend-EmuSpMM} pass every scaling span and counterexample.
At $\Delta e{=}8$, GPU checking repairs $41\%$--$55\%$ of entries across RTX~5090--4090 using Stage-1 margin tests alone, whereas Ascend's Stage-2 row sampling prunes borderline entries down to $6.2\%$.
On the $\Delta e{=}65$ counterexample, GPU testing embeds the adversarial pair in 15 of 2,048 entries ($0.7\%$) of a $16{\times}128$ matrix, whereas Ascend replicates it across all rows of a $256{\times}64$ matrix ($100\%$); both pass with exact repair.

\subsection{Ascend~910B3 NPU Evaluation}
\label{sec:eval_ascend}

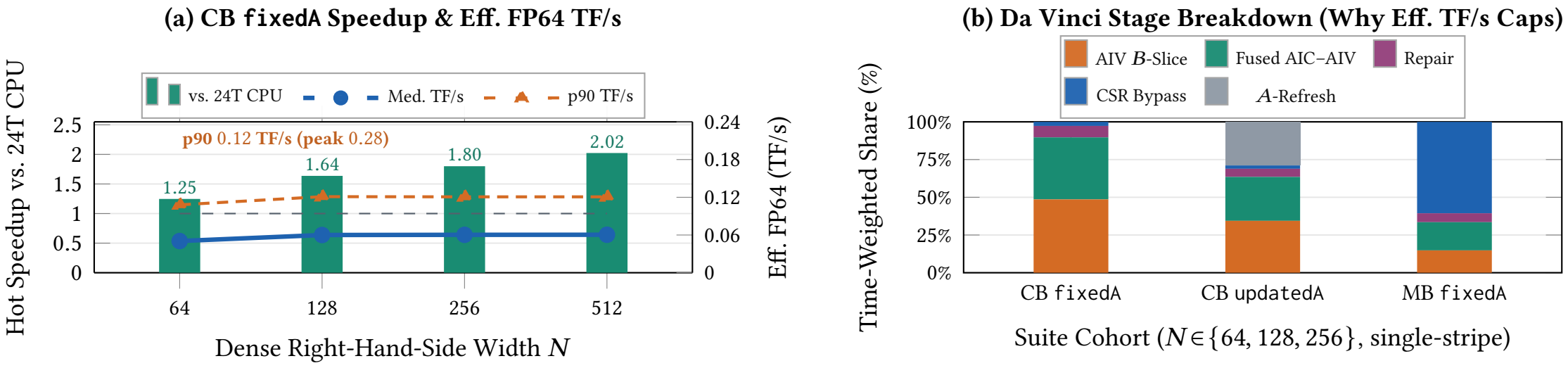
\begin{figure*}[t]
\centering
\begin{tikzpicture}
\begin{axis}[
  name=ascA,
  width=0.405\textwidth,
  height=3.00cm,
  ybar,
  bar width=11pt,
  axis y line*=left,
  ymin=0, ymax=2.55,
  ytick={0,0.5,1.0,1.5,2.0,2.5},
  symbolic x coords={64, 128, 256, 512},
  xtick=data,
  xlabel={Dense Right-Hand-Side Width $N$},
  ylabel={Hot Speedup vs.\ 24T CPU},
  title={(a) CB \texttt{fixedA} Speedup \& Eff.\ FP64 TF/s},
  title style={font=\footnotesize\bfseries, yshift=5.2mm},
  tick label style={font=\scriptsize},
  label style={font=\footnotesize},
  enlarge x limits=0.20,
  ymajorgrids=true,
  grid style={solid, black!10, line width=0.35pt},
  legend columns=3,
  legend style={at={(0.5,1.02)}, anchor=south, font=\tiny, inner sep=1.0pt, fill=white, fill opacity=0.95, draw=black!35, /tikz/every even column/.append style={column sep=3pt}},
  nodes near coords,
  nodes near coords style={/pgf/number format/fixed, /pgf/number format/fixed zerofill, /pgf/number format/precision=2, font=\tiny\bfseries, text=pltSage!85!black, anchor=south, yshift=1.0pt, inner sep=0.2pt}
]
\addplot[fill=pltSage, draw=none] coordinates {(64,1.247) (128,1.637) (256,1.800) (512,2.023)};
\addlegendentry{vs.\ 24T CPU}
\addlegendimage{line legend, pltSteel, very thick, mark=*, mark size=1.4pt}
\addlegendentry{Med.\ TF/s}
\addlegendimage{line legend, pltAmber, thick, densely dashed, mark=triangle*, mark size=1.6pt}
\addlegendentry{p90 TF/s}
\draw[pltInk!75, dashed] (axis cs:64,1.0) -- (axis cs:512,1.0);
\end{axis}

\begin{axis}[
  at={(ascA.south west)}, anchor=south west,
  width=0.405\textwidth,
  height=3.00cm,
  axis y line*=right,
  axis x line=none,
  ymin=0, ymax=0.24,
  ytick={0,0.06,0.12,0.18,0.24},
  yticklabels={0,0.06,0.12,0.18,0.24},
  symbolic x coords={64, 128, 256, 512},
  enlarge x limits=0.20,
  ylabel={Eff.\ FP64 (TF/s)},
  ylabel style={font=\footnotesize, yshift=-1pt},
  tick label style={font=\scriptsize}
]
\addplot[pltSteel, very thick, mark=*, mark size=1.6pt] coordinates {(64,0.0504) (128,0.0600) (256,0.0603) (512,0.0604)};
\addplot[pltAmber, thick, densely dashed, mark=triangle*, mark size=1.8pt] coordinates {(64,0.1080) (128,0.1210) (256,0.1207) (512,0.1207)};
\node[font=\tiny\bfseries, text=pltAmber!90!black, fill=white, fill opacity=0.90, text opacity=1, inner sep=0.5pt, anchor=west] at (axis cs:64, 0.212) {p90 $0.12$ TF/s (peak $0.28$)};
\end{axis}

\begin{axis}[
  at={($(ascA.south east)+(2.55cm,0cm)$)}, anchor=south west,
  width=0.405\textwidth,
  height=3.00cm,
  ybar stacked,
  bar width=20pt,
  ymin=0, ymax=100,
  ytick={0,25,50,75,100},
  yticklabels={0\%,25\%,50\%,75\%,100\%},
  symbolic x coords={CB-fix, CB-upd, MB-fix},
  xticklabels={CB \texttt{fixedA}, CB \texttt{updatedA}, MB \texttt{fixedA}},
  xtick=data,
  xlabel={Suite Cohort ($N{\in}\{64,128,256\}$, single-stripe)},
  ylabel={Time-Weighted Share (\%)},
  title={(b) Da~Vinci Stage Breakdown (Why Eff.\ TF/s Caps)},
  title style={font=\footnotesize\bfseries, yshift=5.2mm},
  tick label style={font=\scriptsize},
  label style={font=\footnotesize},
  enlarge x limits=0.28,
  ymajorgrids=true,
  grid style={solid, black!10, line width=0.35pt},
  legend columns=3,
  legend style={at={(0.5,1.02)}, anchor=south, font=\tiny, inner sep=0.9pt, fill=white, fill opacity=0.95, draw=black!35, /tikz/every even column/.append style={column sep=2.5pt}}
]
\addplot[fill=pltAmber, draw=none] coordinates {(CB-fix,48.6) (CB-upd,34.4) (MB-fix,14.8)};
\addlegendentry{AIV $B$-Slice}
\addplot[fill=pltSage, draw=none] coordinates {(CB-fix,41.1) (CB-upd,29.1) (MB-fix,18.7)};
\addlegendentry{Fused AIC--AIV}
\addplot[fill=pPlum, draw=none] coordinates {(CB-fix,7.6) (CB-upd,5.4) (MB-fix,5.9)};
\addlegendentry{Repair}
\addplot[fill=pltSteel, draw=none] coordinates {(CB-fix,2.7) (CB-upd,2.2) (MB-fix,60.6)};
\addlegendentry{CSR Bypass}
\addplot[fill=pltMuted!65, draw=none] coordinates {(CB-fix,0.0) (CB-upd,28.9) (MB-fix,0.0)};
\addlegendentry{$A$-Refresh}
\node[font=\tiny\bfseries, text=white] at (axis cs:CB-fix, 24.3) {48.6\%};
\node[font=\tiny\bfseries, text=white] at (axis cs:CB-fix, 69.1) {41.1\%};
\node[font=\tiny\bfseries, text=white] at (axis cs:CB-upd, 17.2) {34.4\%};
\node[font=\tiny\bfseries, text=white] at (axis cs:CB-upd, 49.0) {29.1\%};
\node[font=\tiny\bfseries, text=white] at (axis cs:CB-upd, 85.5) {28.9\%};
\node[font=\tiny\bfseries, text=white] at (axis cs:MB-fix, 69.7) {60.6\%};
\node[font=\tiny\bfseries, text=white] at (axis cs:MB-fix, 24.1) {18.7\%};
\end{axis}
\end{tikzpicture}
\caption{Ascend~910B3 efficiency and bottleneck anatomy: \textbf{(a)} CB \texttt{fixedA} speedup vs.\ 24T CPU and absolute effective FP64 TF/s ($N{=}64$--$512$); \textbf{(b)} time-weighted stage breakdown showing AIV $B$-slicing on CB vs.\ CSR Bypass on MB.}
\Description{Two-panel figure for Ascend 910B3 evaluation. Panel (a) combines bars of Compute-Bound fixedA hot speedup over the paired 24-thread Kunpeng-920 CPU (scaling from 1.25x at N=64 to 1.64x at N=128, 1.80x at N=256, and 2.02x at N=512) with overlaid lines of absolute effective FP64 throughput on the right axis (median 0.050 to 0.060 TF/s, 90th percentile 0.108 to 0.121 TF/s, peak 0.282 TF/s). Panel (b) shows 100 percent stacked vertical bars of time-weighted Da Vinci stage shares across Compute-Bound fixedA (48.6 percent AIV B-Slice, 41.1 percent Fused AIC-AIV, 7.6 percent Repair, 2.7 percent CSR Bypass), Compute-Bound updatedA (34.4 percent AIV B-Slice, 29.1 percent Fused AIC-AIV, 5.4 percent Repair, 2.2 percent CSR Bypass, 28.9 percent A-Refresh), and Memory-Bound fixedA (14.8 percent AIV B-Slice, 18.7 percent Fused AIC-AIV, 5.9 percent Repair, 60.6 percent CSR Bypass).}
\label{fig:ascend_results}
\end{figure*}

On the no-FP64 Ascend~910B3 NPU across 1,188 SuiteSparse matrices, \texttt{Ascend-EmuSpMM} achieves \textbf{100\%} $8u$ FP64 accuracy, outperforms pure-vector FP64 emulation by over $60\times$, and beats the paired 24-thread host CPU by $1.65\times$ on Compute-Bound workloads; stage profiling also reveals AIV slicing as the main remaining bottleneck (\cref{tab:ascend_eval,fig:ascend_results}).

\begin{table}[t]
\centering
\caption{Ascend~910B3 FP64 accuracy and speedup against on-device NPU baselines and the 24-thread Kunpeng-920 CPU.}
\label{tab:ascend_eval}
\scriptsize
\renewcommand{\arraystretch}{0.96}
\setlength{\tabcolsep}{4.0pt}
\begin{tabular}{@{}lrrrc@{}}
\toprule
\textbf{System / Baseline} & \textbf{$d_i u$} & \textbf{$8u$} & \textbf{Runs} & \textbf{\sysname Speedup} \\
\midrule
\texttt{Ascend-EmuSpMM} (all runs) & 98.0\% & \textbf{100\%} & 9,498 & -- \\
\midrule
\multicolumn{5}{@{}l}{\emph{On-Device NPU Baselines (25-Matrix CB Subset, $N{\in}\{64..512\}$)}} \\
Pure-AIV (triple-float)       & 48.5\% & 48.5\% & 68  & \textbf{63.1$\times$} \\
Pure-AIV (split-integer)      & 50.7\% & 50.7\% & 67  & \textbf{70.6$\times$} \\
\texttt{Ascend-SpMM}~\cite{wang2026ascendspmm} (FP32) & 0.0\% & 0.0\% & 99 & $0.066\times$ \\
\texttt{AscSpMM}~\cite{li2026ascspmm} (FP16) & 0.0\% & 0.0\% & 100 & $0.420\times$ \\
\midrule
\multicolumn{5}{@{}l}{\emph{Local-Host CPU Fallback (Full CB \texttt{fixedA})}} \\
24T Kunpeng-920 CPU (FP64)    & \textbf{100\%} & 66.4\% & 1,992 & \textbf{1.65$\times$} \\
\bottomrule
\end{tabular}

\vspace{1.5pt}
\par\noindent\parbox{\columnwidth}{\scriptsize FP32 \texttt{Ascend-SpMM} runs faster than FP16 \texttt{AscSpMM} because dense-partition offloading avoids \texttt{AscSpMM}'s vector-gather overhead on wide scientific rows.}
\end{table}

\texttt{Ascend-EmuSpMM} passes every completed run under $8u$ with worst error $4.28u$, median $1.00u$, and $89.1\%$ within $1u$; the remaining $2\%$ below classical $d_i u$ all occur on short rows ($d_i \le 4$) safely within $8u$.
On a 25-matrix CB subset sized for the slow pure-vector baselines, both pure-AIV FP64 emulators fail roughly half of tested runs from dynamic-range collapses, FP32 and FP16 NPU libraries pass zero FP64 checks, and the 24-thread host CPU passes $d_i u$ but drops sharply under $8u$ at a $5.73u$ median error (\cref{tab:ascend_eval}).

Exploiting AIC Cube arrays outperforms pure-AIV emulation by two orders of magnitude because elementwise CSR vector emulation leaves the 590~TOPS Cube array idle near $0.0007\text{ TF/s}$.
Achieving full FP64 precision carries a $2.4\times$--$15.1\times$ cost over native low-precision NPU kernels (\cref{tab:ascend_eval}).
Median CB throughput reaches $0.058\text{ TF/s}$, roughly $2\%$ of the $590/(54{\times}3.58) = 3.05\text{ TF/s}$ Cube ceiling at median $\rho_{16}{=}3.58$.
As \cref{fig:ascend_results}(b) shows, separate AIV $B$-slicing and fused AIC--AIV execution dominate CB runtime because AIV 160-bit carry folding, checking, and tile synchronization pace Cube issue, whereas in-kernel repair adds only $2.0\%$ median overhead when triggered and CSR Bypass dominates sparse MB graphs at $\rho_{16}{=}7.62$.
Controlled ablations confirm that Cube-Vector fusion accelerates compute-heavy meshes by up to \textbf{1.65$\times$}, with additional $1.12\times$--$1.16\times$ gains from fused \texttt{updatedA} refresh and shared stripe plans.

On compute-bound \texttt{fixedA} matrices, \texttt{Ascend-EmuSpMM} beats the 24-thread Kunpeng-920 CPU on over $80\%$ of inputs, reaching a $1.65\times$ geomean speedup (\cref{tab:ascend_eval}) that scales steadily with $N$ (\cref{fig:ascend_results}(a)); CB \texttt{updatedA} also beats the CPU by \textbf{1.32$\times$--1.47$\times$} for $N \ge 256$.
Conversely, single-call cold runs, sparse MB matrices, and full end-to-end NPU solvers still trail the local host CPU due to host 16-row packing, CSR Bypass, and auxiliary vector stages.

\subsection{End-to-End Scientific Solver Case Study}
\label{sec:eval_apps}

\begin{figure*}[t]
\centering
\begin{tikzpicture}
\begin{groupplot}[
  group style={group size=2 by 1, horizontal sep=13mm},
  width=0.47\textwidth,
  height=3.00cm,
  tick label style={font=\scriptsize},
  label style={font=\footnotesize},
  title style={font=\footnotesize\bfseries, yshift=5.6mm},
  legend style={font=\tiny, cells={anchor=west}, inner sep=1.1pt, fill=white, fill opacity=0.95, draw=black!35},
  ymajorgrids=true,
  grid style={solid, black!10, line width=0.35pt}
]
\nextgroupplot[
  title={(a) ChFSI 5-Step SCF Speedup vs.\ Strongest Native FP64},
  ybar=0.8pt,
  bar width=3.1pt,
  xmin=0.45, xmax=7.55,
  ymin=0, ymax=1.52,
  ytick={0,0.5,1.0,1.5},
  xtick={1,2,3,4,5,6,7},
  xticklabels={\shortstack{\texttt{Si41}\\{\tiny 64}},\shortstack{\texttt{Si41}\\{\tiny 128}},\shortstack{\texttt{Ge99}\\{\tiny 64}},\shortstack{\texttt{Ge99}\\{\tiny 128}},\shortstack{\texttt{Ge87}\\{\tiny 64}},\shortstack{\texttt{Ge87}\\{\tiny 128}},\shortstack{\texttt{SiO2}\\{\tiny 128}}},
  ylabel={5-Step Speedup vs.\ FP64},
  legend columns=4,
  legend style={at={(0.5,1.02)}, anchor=south, /tikz/every even column/.append style={column sep=2.5pt}}
]
\addplot[fill=pltSteel, draw=none] coordinates {
  (1,1.250) (2,1.234) (3,1.265) (4,1.169) (5,1.181) (6,1.181) (7,1.206)
};
\addlegendentry{4090 Hot}
\addplot[fill=pltSteelLt, draw=none] coordinates {
  (1,1.184) (2,1.188) (3,1.171) (4,1.112) (5,1.098) (6,1.144) (7,1.164)
};
\addlegendentry{4090 Cold}
\addplot[fill=pltSage, draw=none] coordinates {
  (1,1.233) (2,1.112) (3,1.206) (4,1.160) (5,1.199) (6,1.147) (7,1.126)
};
\addlegendentry{5090 Hot}
\addplot[fill=pltSageLt, draw=none] coordinates {
  (1,1.124) (2,1.054) (3,1.075) (4,1.071) (5,1.063) (6,1.091) (7,1.067)
};
\addlegendentry{5090 Cold}
\draw[pltInk!75, dashed] (axis cs:0.45,1.0) -- (axis cs:7.55,1.0);

\nextgroupplot[
  title={(b) Multi-RHS PCG 5-Step (\texttt{updatedA}) Speedup (GM $N{\in}\{64,128\}$)},
  ybar=1.4pt,
  bar width=4.9pt,
  xmin=0.45, xmax=4.55,
  ymin=0, ymax=2.16,
  ytick={0,0.5,1.0,1.5,2.0},
  xtick={1,2,3,4},
  xticklabels={\texttt{crankseg},\texttt{consph},\texttt{Geo\_1438},\texttt{qa8fm}},
  ylabel={5-Step Speedup vs.\ FP64},
  legend columns=4,
  legend style={at={(0.5,1.02)}, anchor=south, /tikz/every even column/.append style={column sep=2.5pt}}
]
\addplot[fill=pltSteel, draw=none] coordinates {
  (1,1.948) (2,1.336) (3,1.036) (4,0.988)
};
\addlegendentry{4090 Hot}
\addplot[fill=pltSteelLt, draw=none] coordinates {
  (1,1.864) (2,1.323) (3,1.029) (4,0.902)
};
\addlegendentry{4090 Cold}
\addplot[fill=pltSage, draw=none] coordinates {
  (1,1.947) (2,1.373) (3,1.063) (4,1.018)
};
\addlegendentry{5090 Hot}
\addplot[fill=pltSageLt, draw=none] coordinates {
  (1,1.753) (2,1.350) (3,1.046) (4,0.907)
};
\addlegendentry{5090 Cold}
\draw[pltInk!75, dashed] (axis cs:0.45,1.0) -- (axis cs:4.55,1.0);
\end{groupplot}
\end{tikzpicture}
\caption{End-to-end 5-step solver speedups vs.\ native FP64 at $10^{-10}$ tolerance: \textbf{(a)} ChFSI per matrix and width; \textbf{(b)} \texttt{updatedA} PCG geomean over $N{\in}\{64,128\}$.}
\Description{Two-panel solver figure with unified bar order and colors across both panels (4090 Hot, 4090 Cold, 5090 Hot, 5090 Cold). Panel (a) shows 5-step SCF ChFSI speedups across seven converging PARSEC matrix-width cases: all 14 hot bars and all 14 cold bars exceed 1.0x (1.10x to 1.27x on RTX 4090, 1.05x to 1.23x on RTX 5090). Panel (b) shows 5-step updated-A Jacobi-PCG hot and cold speedups averaged over widths 64 and 128 across crankseg_1, consph, Geo_1438, and qa8fm, peaking at 1.95x group GM (1.98x individual) on crankseg_1 while short 60-iteration qa8fm stays near hot parity and trails cold due to preprocessing amortization.}
\label{fig:applications}
\end{figure*}
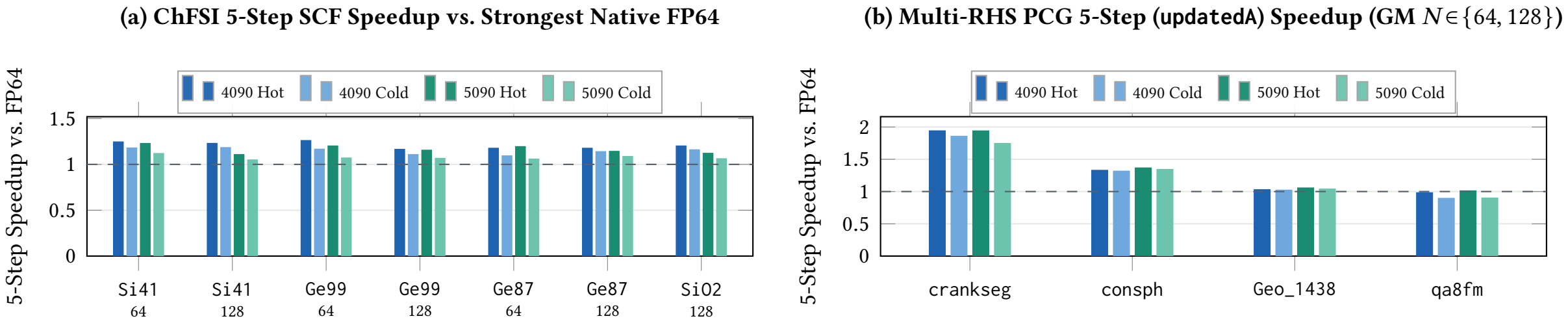

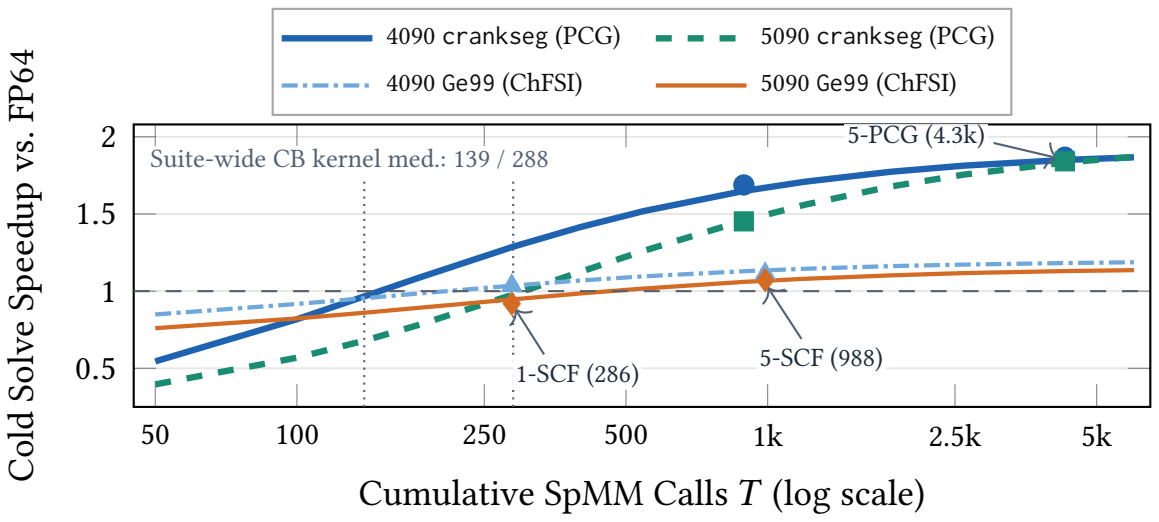
\begin{figure}[t]
\centering
\begin{tikzpicture}
\begin{axis}[
  width=0.98\columnwidth,
  height=3.45cm,
  xmode=log,
  log basis x=10,
  xmin=45, xmax=6500,
  ymin=0.25, ymax=2.08,
  xtick={50,100,250,500,1000,2500,5000},
  xticklabels={50,100,250,500,1k,2.5k,5k},
  ytick={0.5,1.0,1.5,2.0},
  tick label style={font=\scriptsize},
  label style={font=\footnotesize},
  xlabel={Cumulative SpMM Calls $T$ (log scale)},
  ylabel={Cold Solve Speedup vs.\ FP64},
  ymajorgrids=true,
  grid style={solid, black!10, line width=0.35pt},
  legend columns=2,
  legend style={font=\tiny, cells={anchor=west}, inner sep=1.1pt, fill=white, fill opacity=0.95, draw=black!35, at={(0.5,1.03)}, anchor=south, /tikz/every even column/.append style={column sep=4pt}}
]
\addplot[pltSteel, very thick] coordinates {
  (50,0.545) (100,0.818) (139,0.966) (180,1.083) (288,1.288) (400,1.415) (546,1.519) (890,1.649) (1200,1.709) (1820,1.773) (2610,1.813) (4280,1.850) (6000,1.867)
};
\addlegendentry{4090 \texttt{crankseg} (PCG)}
\addplot[pltSage, very thick, dashed] coordinates {
  (50,0.396) (100,0.569) (139,0.679) (180,0.778) (288,0.978) (400,1.125) (546,1.262) (890,1.457) (1200,1.560) (1820,1.677) (2610,1.755) (4280,1.833) (6000,1.870)
};
\addlegendentry{5090 \texttt{crankseg} (PCG)}
\addplot[pltSteelLt, thick, densely dashdotted] coordinates {
  (50,0.849) (100,0.917) (139,0.954) (180,0.984) (288,1.036) (400,1.069) (546,1.096) (890,1.129) (1200,1.145) (1820,1.162) (2610,1.172) (4280,1.182) (6000,1.187)
};
\addlegendentry{4090 \texttt{Ge99} (ChFSI)}
\addplot[pltAmber, thick] coordinates {
  (50,0.760) (100,0.823) (139,0.860) (180,0.891) (288,0.947) (400,0.985) (546,1.017) (890,1.060) (1200,1.080) (1820,1.102) (2610,1.117) (4280,1.130) (6000,1.136)
};
\addlegendentry{5090 \texttt{Ge99} (ChFSI)}

\addplot[only marks, mark=*, mark size=1.8pt, pltSteel, forget plot] coordinates {(890,1.688) (4280,1.868)};
\addplot[only marks, mark=square*, mark size=1.7pt, pltSage, forget plot] coordinates {(890,1.452) (4280,1.841)};
\addplot[only marks, mark=triangle*, mark size=2.0pt, pltSteelLt, forget plot] coordinates {(286,1.035) (988,1.112)};
\addplot[only marks, mark=diamond*, mark size=2.0pt, pltAmber, forget plot] coordinates {(286,0.919) (988,1.071)};

\draw[pltInk!75, dashed] (axis cs:45,1.0) -- (axis cs:6500,1.0);
\draw[pltMuted, densely dotted] (axis cs:139,0.25) -- (axis cs:139,1.74);
\draw[pltMuted, densely dotted] (axis cs:288,0.25) -- (axis cs:288,1.74);
\node[font=\tiny, text=pltMuted, fill=white, fill opacity=0.92, text opacity=1, inner sep=0.5pt, anchor=south west] at (axis cs:48, 1.77) {Suite-wide CB kernel med.: 139 / 288};
\node[font=\tiny, text=pltInk, fill=white, fill opacity=0.90, text opacity=1, inner sep=0.5pt, anchor=north west] at (axis cs:286, 0.56) {1-SCF (286)};
\draw[->, pltMuted, thin] (axis cs:335, 0.59) -- (axis cs:290, 0.89);
\node[font=\tiny, text=pltInk, fill=white, fill opacity=0.90, text opacity=1, inner sep=0.5pt, anchor=north] at (axis cs:1300, 0.66) {5-SCF (988)};
\draw[->, pltMuted, thin] (axis cs:1180, 0.69) -- (axis cs:998, 1.03);
\node[font=\tiny, text=pltInk, fill=white, fill opacity=0.90, text opacity=1, inner sep=0.5pt, anchor=south east] at (axis cs:2950, 1.90) {5-PCG (4.3k)};
\draw[->, pltMuted, thin] (axis cs:3020, 1.96) -- (axis cs:4160, 1.86);
\end{axis}
\end{tikzpicture}
\caption{Cold-start solve speedup including host preprocessing vs.\ cumulative \spmm calls at $N{=}128$, showing analytical curves, measured 1-/5-step ChFSI and PCG solves, and suite-wide CB kernel break-even medians (dotted).}
\Description{Single-column line plot showing cold-start solve speedup including parallel preprocessing versus log cumulative SpMM calls for crankseg_1 PCG and Ge99H100 ChFSI on RTX 4090 and RTX 5090 with measured 1-step and 5-step points and suite-wide kernel break-even markers at 139 and 288 calls.}
\label{fig:amortization}
\end{figure}

We next plug 62-bit \sysname into two double-precision iterative solvers at a $10^{-10}$ relative residual tolerance across $N{\in}\{64,128\}$ under single-step \texttt{fixedA} and 5-step \texttt{updatedA} runs: \textbf{ChFSI}~\cite{zhou2006chfsi} with CholeskyQR2 orthogonalization~\cite{fukaya2014choleskyqr2} on PARSEC quantum Hamiltonians, and multi-RHS \textbf{Jacobi-PCG} on symmetric positive definite (SPD) SuiteSparse matrices.
All non-\spmm stages run in native FP64, and we compare both steady-state hot and cold-start solve times, with cold start including host preprocessing, against each matrix's fastest native FP64 baseline.
Across both solvers, \sysname preserves native convergence, delivers \textbf{1.17$\times$--1.30$\times$} geomean hot speedups and up to \textbf{1.98$\times$} on individual cases, and remains faster than native FP64 over 5-step trajectories even with cold-start preprocessing; by contrast, FP32 and mixed-precision baselines either fail to converge or run slower than native FP64 (\cref{tab:applications,fig:applications,fig:amortization}).

\begin{table}[t]
\centering
\caption{End-to-end solver geomean speedup at $10^{-10}$ tolerance ($N{\in}\{64,128\}$) vs.\ native FP64, alongside best FP32/mixed controls.}
\label{tab:applications}
\scriptsize
\renewcommand{\arraystretch}{0.96}
\setlength{\tabcolsep}{3.1pt}
\begin{tabular}{@{}lcccc@{}}
\toprule
\textbf{Solver Workload} & \textbf{Conv.} & \textbf{4090 Hot / Cold} & \textbf{5090 Hot / Cold} & \textbf{FP32 / Mix} \\
\midrule
ChFSI \texttt{fixedA}       & 14/14 & \textbf{1.272$\times$} / \textbf{1.079$\times$} & \textbf{1.207$\times$} / \textbf{1.012$\times$} & FP32 fails \\
ChFSI 5-step SCF            & 14/14 & \textbf{1.212$\times$} / \textbf{1.151$\times$} & \textbf{1.168$\times$} / \textbf{1.078$\times$} & FP32 fails \\
\midrule
PCG \texttt{fixedA}         & 16/16 & \textbf{1.221$\times$} / \textbf{1.126$\times$} & \textbf{1.257$\times$} / \textbf{1.048$\times$} & $0.86\times$ \\
PCG 5-step \texttt{updatedA} & 16/16 & \textbf{1.277$\times$} / \textbf{1.230$\times$} & \textbf{1.304$\times$} / \textbf{1.224$\times$} & $0.89\times$ \\
\bottomrule
\end{tabular}
\end{table}

In ChFSI across seven converging PARSEC matrix-width cases at $N{\in}\{64,128\}$, totaling 14 dual-GPU runs (\cref{fig:applications}(a)), \sysname reproduces exact native FP64 cycle counts on every run, whereas substituting FP32 \spmm with or without FP64 Rayleigh-Ritz fails to converge (\cref{tab:applications}).
Because \spmm accounts for roughly half of native solve time, at $54\%$ under \texttt{fixedA} and $44\%$ over 5 steps, while CholeskyQR2 runs on native FP64, hot speedups capture nearly the full single-operator ceiling.
Over 5-step quasi-self-consistent-field (SCF) diagonal updates, host preprocessing amortizes cleanly so every hot and cold run outperforms native FP64 (\cref{fig:applications}(a), \cref{fig:amortization}).

In multi-RHS Jacobi-PCG across one representative from each of the four converging SuiteSparse SPD groups, totaling 16 dual-GPU runs each for \texttt{fixedA} and 5-step \texttt{updatedA} (\cref{fig:applications}(b)), every run converges to $10^{-10}$; \sysname matches native iterations on three groups and adds $5\%$--$13\%$ iterations on the extreme-range \texttt{Geo\_1438} with a $10^{19}$ entry span.
With \spmm spanning $28\%$--$77\%$ of native solve time at a $46\%$ median, \sysname accelerates both \texttt{fixedA} and 5-step solves on both GPUs (\cref{tab:applications,fig:applications}(b)), up to \textbf{1.98$\times$} hot and \textbf{1.87$\times$} cold on \texttt{crankseg\_1} (\cref{fig:amortization}), whereas short 60-iteration \texttt{qa8fm} stays near hot parity and trails cold due to setup amortization.
Under the same driver, direct FP32 slows below native FP64 and outer FP64 iterative refinement fails to converge on all runs.

\subsection{Discussion and Limitations}
\label{sec:eval_discussion}

Two boundaries shape how \sysname extends to future hardware and production solver stacks.

First, our implementation targets \inteight matrix engines and wide RHS blocks at $N{=}64$--$512$.
Emerging datacenter chips such as B300 and Gaudi~3 emphasize FP8 and FP4 units with narrowed internal accumulators (\cref{tab:hw_asymmetry}): our memory-hierarchy framework is format-agnostic, but supporting those chips requires a companion FP8/FP4 slicing core and accumulator-aware error bounds~\cite{matsuoka2026fp8,mazumder2026fp64,brower2026accuracy}.
Meanwhile, narrow-RHS workloads remain memory-bound on current GPUs; as datacenter FP64 ridges drop toward $0.2\text{ FLOP/B}$, practical emulation will extend down toward $N{\approx}8$--$16$, whereas $N{=}1$ SpMV stays bound by CSR streaming bandwidth.

Second, deploying \sysname inside production solver stacks such as PETSc or Ginkgo requires addressing both setup amortization and non-\spmm bottlenecks.
Because one-time host preprocessing assumes reusable sparsity across \texttt{fixedA} or \texttt{updatedA} iterations (\cref{fig:amortization}), single-shot calls or rapidly changing patterns remain poorly suited to host-side packing; replacing greedy host grouping with data-parallel GPU clustering, such as hash-based sorting, alongside on-device panel packing directly targets the ${\approx}97\%$ of host setup latency.
Beyond setup cost, our case studies isolate drop-in \spmm inside a shared FP64 driver, so full-stack scaling also requires companion emulated FP64 dense linear algebra to prevent orthogonalization stages like CholeskyQR2 from becoming the next bottleneck on low-FP64 GPUs, along with fused Krylov kernels, stronger preconditioners, and multi-node communication.

\section{Related Work}
\label{sec:related}

We position \sysname across four related lines of work.

\smallskip
\noindent\textbf{GPU and NPU \spmm Kernels.}
Vendor and research GPU \spmm libraries~\cite{naumov2010cusparse,hong2019aspt,gale2020sputnik,pang2024rode} optimize load balance and memory access for scalar pipelines, so their FP64 paths stay capped by narrow native units and \texttt{cuSPARSE} offers no FP64 emulation.
To use matrix engines on irregular graphs, GPU libraries pair reordering with dense Tensor Core tiling~\cite{wang2023tcgnn,fan2024dtcspmm,shi2025flashsparse,zhao2025accspmm} or 2:4 metadata~\cite{castro2023venom}, while SMaT~\cite{okanovic2024smat} targets unstructured FP64 \spmm on native FP64 Tensor Cores of high-FP64 datacenter GPUs; FlashSparse~\cite{shi2025flashsparse}, for instance, transposes \texttt{mma.m16n8k*} to minimize low-precision instructions.
Recent Ascend NPU kernels~\cite{liao2021ascend,wang2026ascendspmm,li2026ascspmm} similarly pipeline Cube and Vector units for FP32 and FP16 workloads.
Under 8-slice FP64 emulation, however, eliminating padding without multi-row $B$ sharing hits the L2 bandwidth limit, and 2:4 metadata adds traffic to irregular memory-bound kernels; external reorderings remain complementary when callers permit permuting $B$ and $C$.

\smallskip
\noindent\textbf{Dense Matrix-Engine FP64 Emulation.}
Software emulation on low-precision matrix engines progressed from recovering FP32 on GPU Tensor Cores~\cite{ootomo2022recovering} and Ascend FP16 Cube units~\cite{xue2025sgemmcube}, to FP64 via positional Ozaki Scheme~I slicing~\cite{ozaki2012eft,mukunoki2020dgemm,ootomo2024dgemm,uchino2025ozaki} and modular RNS formulations~\cite{ozaki2025ozaki2,uchino2025gemmul8,uchino2026fp8}.
This line of work is supported by vendor DGEMM routines in \texttt{cuBLAS}~\cite{nvidia2025cublas}, cross-format architectural analyses~\cite{mazumder2026fp64}, and fixed-point error bounds~\cite{brower2026accuracy}.
Even fused register-tiled emulators such as EmuGEMM~\cite{lu2026emugemm} rely on large regular blocks to amortize encoding and CRT reconstruction, whereas irregular \spmm faces row-union padding, L2 read amplification, and encoded-$B$ evictions that favor compact 8-slice slicing and cyclic L2 streaming.

\smallskip
\noindent\textbf{Mixed- and Extended-Precision Sparse Solvers.}
Iterative refinement and multi-precision frameworks such as Ginkgo~\cite{carson2018accelerating,higham2022mixed,anzt2022ginkgo} lower arithmetic cost on well-conditioned systems, but reduced-precision inner kernels degrade convergence on spectral solvers like ChFSI and ill-conditioned PCG.
At the other end, Ozaki-based and quasi multi-word sparse routines~\cite{mukunoki2020ozblas,mukunoki2023ipspmv,mukunoki2025sparse} layer splitting atop native FP64 for beyond-FP64 accuracy at multi-fold slowdown rather than matching IEEE-754 FP64 on low-precision matrix engines.

\smallskip
\noindent\textbf{Roofline Modeling for Matrix Engines.}
Classical and cache-aware Roofline models~\cite{williams2009roofline,ilic2014carm} establish general compute and memory-hierarchy bounds.
Recent studies extend these models to Tensor Core ceilings for irregular or stencil kernels~\cite{zhang2025tensor,gu2026stencil} and to compute-memory balance in emulated dense linear algebra~\cite{matsuoka2026fp8,matsuoka2026ozaki25}.
In contrast to optimistic dense-GEMM projections, Swirydowicz~\etal~\cite{swirydowicz2026limits} profile HPC motifs and conclude that current Ozaki emulators cover only large dense GEMMs, while sparse linear algebra and application-scale workloads suffer from workspace growth, irregular shapes, and numerical edge cases.
Our dual-level formulation addresses these boundaries directly by identifying which sparse operators turn compute-bound on low-FP64 hardware and bounding both L2 read amplification and DRAM evictions.

\section{Conclusion}
\label{sec:conclusion}

We presented \sysname, a dual-level Roofline framework and cross-architecture system for emulating FP64 \spmm on \inteight matrix engines.
Our analysis shows that irregular FP64 emulation is limited by L2 and DRAM traffic rather than matrix instructions: unshared schedules hit an L2 bandwidth wall, and full-$B$ encoding adds DRAM round-trips once encoded $B$ overflows L2.
\sysname overcomes both limits at full FP64 accuracy via compact 8-slice positional slicing, multi-row register reuse of $B$, and cyclic L2-Ring slab streaming.
Across SuiteSparse benchmarks plus ChFSI and Jacobi-PCG solvers, \sysname outperforms native FP64 on low-FP64 NVIDIA GPUs via Roofline-guided routing and enables accurate FP64 \spmm on the no-FP64 Ascend~910B3 NPU.

Two directions extend this work: applying our model to hyperscale \inteight accelerators such as MI455X while adapting the slicing core to FP8 and FP4 engines with narrowed accumulators such as B300, and pairing \sysname with emulated FP64 dense linear algebra and multi-node communication for full scientific workflows on converged AI-HPC clusters.

\bibliographystyle{ACM-Reference-Format}
\bibliography{references}

@article{davis2011suitesparse,
  author  = {Timothy A. Davis and Yifan Hu},
  title   = {The {University of Florida} Sparse Matrix Collection},
  journal = {ACM Transactions on Mathematical Software},
  volume  = {38},
  number  = {1},
  pages   = {1:1--1:25},
  year    = {2011},
  doi     = {10.1145/2049662.2049663}
}

@article{williams2009roofline,
  author  = {Samuel Williams and Andrew Waterman and David Patterson},
  title   = {Roofline: An Insightful Visual Performance Model for Multicore Architectures},
  journal = {Communications of the ACM},
  volume  = {52},
  number  = {4},
  pages   = {65--76},
  year    = {2009},
  doi     = {10.1145/1498765.1498785}
}

@article{ilic2014carm,
  author  = {Aleksandar Ili{\'c} and Frederico Pratas and Leonel Sousa},
  title   = {Cache-Aware Roofline Model: Upgrading the Loft},
  journal = {IEEE Computer Architecture Letters},
  volume  = {13},
  number  = {1},
  pages   = {21--24},
  year    = {2014},
  doi     = {10.1109/L-CA.2013.6}
}

@article{zhou2006chfsi,
  author  = {Yunkai Zhou and Yousef Saad and Murilo L. Tiago and James R. Chelikowsky},
  title   = {Self-Consistent-Field Calculations Using {Chebyshev}-Filtered Subspace Iteration},
  journal = {Journal of Computational Physics},
  volume  = {219},
  number  = {1},
  pages   = {172--184},
  year    = {2006},
  doi     = {10.1016/j.jcp.2006.03.017}
}

@inproceedings{fukaya2014choleskyqr2,
  author    = {Takeshi Fukaya and Yuji Nakatsukasa and Yuka Yanagisawa and Yusaku Yamamoto},
  title     = {{CholeskyQR2}: A Simple and Communication-Avoiding Algorithm for Computing a Tall-Skinny {QR} Factorization on a Large-Scale Parallel System},
  booktitle = {Proceedings of the 5th Workshop on Latest Advances in Scalable Algorithms for Large-Scale Systems (ScalA '14)},
  pages     = {31--38},
  publisher = {IEEE Press},
  address   = {Piscataway, NJ, USA},
  year      = {2014},
  doi       = {10.1109/ScalA.2014.11}
}

@misc{naumov2010cusparse,
  author       = {{NVIDIA Corporation}},
  title        = {{cuSPARSE} Library Documentation},
  howpublished = {\url{https://docs.nvidia.com/cuda/cusparse/}},
  year         = {2025},
  note         = {Accessed December 2026}
}

@misc{nvidia2025cublas,
  author       = {{NVIDIA Corporation}},
  title        = {{cuBLAS} Library Documentation: Floating-Point Emulation},
  howpublished = {\url{https://docs.nvidia.com/cuda/cublas/}},
  year         = {2025},
  note         = {Accessed December 2026}
}

@article{anzt2022ginkgo,
  author  = {Hartwig Anzt and Terry Cojean and Goran Flegar and Fritz G{\"o}bel and Thomas Gr{\"u}tzmacher and Pratik Nayak and Tobias Ribizel and Yuhsiang Mike Tsai and Enrique S. Quintana-Ort{\'i}},
  title   = {{Ginkgo}: A Modern Linear Operator Algebra Framework for High Performance Computing},
  journal = {ACM Transactions on Mathematical Software},
  volume  = {48},
  number  = {1},
  articleno = {2},
  numpages = {33},
  year    = {2022},
  doi     = {10.1145/3480935}
}

@inproceedings{hong2019aspt,
  author    = {Changwan Hong and Aravind Sukumaran-Rajam and Israt Nisa and Kunal Singh and P. Sadayappan},
  title     = {Adaptive Sparse Tiling for Sparse Matrix Multiplication},
  booktitle = {Proceedings of the 24th ACM SIGPLAN Symposium on Principles and Practice of Parallel Programming (PPoPP '19)},
  pages     = {300--314},
  publisher = {ACM},
  address   = {New York, NY, USA},
  year      = {2019},
  doi       = {10.1145/3293883.3295712}
}

@inproceedings{gale2020sputnik,
  author    = {Trevor Gale and Matei Zaharia and Cliff Young and Erich Elsen},
  title     = {Sparse {GPU} Kernels for Deep Learning},
  booktitle = {Proceedings of the International Conference for High Performance Computing, Networking, Storage and Analysis (SC '20)},
  pages     = {1--14},
  publisher = {IEEE},
  address   = {Piscataway, NJ, USA},
  year      = {2020},
  doi       = {10.1109/SC41405.2020.00021}
}

@inproceedings{okanovic2024smat,
  author    = {Patrik Okanovic and Grzegorz Kwasniewski and Paolo Sylos Labini and Maciej Besta and Flavio Vella and Torsten Hoefler},
  title     = {High Performance Unstructured {SpMM} Computation Using Tensor Cores},
  booktitle = {Proceedings of the International Conference for High Performance Computing, Networking, Storage and Analysis (SC '24)},
  pages     = {1--14},
  publisher = {IEEE},
  address   = {Piscataway, NJ, USA},
  year      = {2024},
  doi       = {10.1109/SC41406.2024.00060}
}

@inproceedings{wang2023tcgnn,
  author    = {Yuke Wang and Boyuan Feng and Zheng Wang and Guyue Huang and Yufei Ding},
  title     = {{TC-GNN}: Bridging Sparse {GNN} Computation and Dense Tensor Cores on {GPUs}},
  booktitle = {Proceedings of the 2023 USENIX Annual Technical Conference (USENIX ATC '23)},
  pages     = {149--164},
  publisher = {USENIX Association},
  year      = {2023}
}

@inproceedings{castro2023venom,
  author    = {Roberto L. Castro and Andrei Ivanov and Diego Andrade and Tal Ben-Nun and Basilio B. Fraguela and Torsten Hoefler},
  title     = {{VENOM}: A Vectorized {N:M} Format for Unleashing the Power of Sparse Tensor Cores},
  booktitle = {Proceedings of the International Conference for High Performance Computing, Networking, Storage and Analysis (SC '23)},
  pages     = {1--14},
  publisher = {ACM},
  address   = {New York, NY, USA},
  year      = {2023},
  doi       = {10.1145/3581784.3607087}
}

@inproceedings{pang2024rode,
  author    = {Meng Pang and Xiang Fei and Peng Qu and Youhui Zhang and Zhaolin Li},
  title     = {A Row Decomposition-Based Approach for Sparse Matrix Multiplication on {GPUs}},
  booktitle = {Proceedings of the 29th ACM SIGPLAN Annual Symposium on Principles and Practice of Parallel Programming (PPoPP '24)},
  pages     = {377--389},
  publisher = {ACM},
  address   = {New York, NY, USA},
  year      = {2024},
  doi       = {10.1145/3627535.3638470}
}

@inproceedings{fan2024dtcspmm,
  author    = {Ruibo Fan and Wei Wang and Xiaowen Chu},
  title     = {{DTC-SpMM}: Bridging the Gap in Accelerating General Sparse Matrix Multiplication with Tensor Cores},
  booktitle = {Proceedings of the 29th ACM International Conference on Architectural Support for Programming Languages and Operating Systems (ASPLOS '24)},
  pages     = {253--267},
  publisher = {ACM},
  address   = {New York, NY, USA},
  year      = {2024},
  doi       = {10.1145/3620666.3651378}
}

@inproceedings{shi2025flashsparse,
  author    = {Jinliang Shi and Shigang Li and Youxuan Xu and Rongtian Fu and Xueying Wang and Tong Wu},
  title     = {{FlashSparse}: Minimizing Computation Redundancy for Fast Sparse Matrix Multiplications on Tensor Cores},
  booktitle = {Proceedings of the 30th ACM SIGPLAN Annual Symposium on Principles and Practice of Parallel Programming (PPoPP '25)},
  pages     = {312--325},
  publisher = {ACM},
  address   = {New York, NY, USA},
  year      = {2025},
  doi       = {10.1145/3710848.3710858}
}

@inproceedings{zhao2025accspmm,
  author    = {Haisha Zhao and San Li and Jiaheng Wang and Chunbao Zhou and Jue Wang and Zhikuang Xin and Shunde Li and Zhiqiang Liang and Zhijie Pan and Fang Liu and Yan Zeng and Yangang Wang and Xuebin Chi},
  title     = {{Acc-SpMM}: Accelerating General-Purpose Sparse Matrix-Matrix Multiplication with {GPU} Tensor Cores},
  booktitle = {Proceedings of the 30th ACM SIGPLAN Annual Symposium on Principles and Practice of Parallel Programming (PPoPP '25)},
  pages     = {326--338},
  publisher = {ACM},
  address   = {New York, NY, USA},
  year      = {2025},
  doi       = {10.1145/3710848.3710888}
}

@inproceedings{liao2021ascend,
  author    = {Heng Liao and Jiajin Tu and Jing Xia and Hu Liu and Xiping Zhou and Honghui Yuan and Yuxing Hu},
  title     = {Ascend: A Scalable and Unified Architecture for Ubiquitous Deep Neural Network Computing},
  booktitle = {Proceedings of the 27th IEEE International Symposium on High-Performance Computer Architecture (HPCA '21)},
  pages     = {789--801},
  publisher = {IEEE},
  year      = {2021},
  doi       = {10.1109/HPCA51647.2021.00071}
}

@misc{wang2026ascendspmm,
  author        = {Jiahe Wang and Yingxia Shao and Shuhan Wang and Qingbo Ge and Hongzheng Li and Yucheng Zhang},
  title         = {{Ascend-SpMM}: Accelerating Sparse Matrix-Dense Matrix Multiplication on {Ascend NPUs}},
  year          = {2026},
  eprint        = {2611.01936},
  archivePrefix = {arXiv},
  primaryClass  = {cs.DC},
}

@misc{li2026ascspmm,
  author        = {Fei Li and Hao-Xin Li and Ke-Hong Liu and Yan-Zi Zhou and Wei-Guo Wu and Shi-Qiang Nie and Jin-Yu Wang and Song Liu},
  title         = {{AscSpMM}: Efficient {SpMM} on {Ascend NPUs} via Pipelined Vector-Cube Collaboration},
  year          = {2026},
  eprint        = {2611.11823},
  archivePrefix = {arXiv},
  primaryClass  = {cs.DC}
}

@article{ozaki2012eft,
  author  = {Katsuhisa Ozaki and Takeshi Ogita and Shin'ichi Oishi and Siegfried M. Rump},
  title   = {Error-Free Transformations of Matrix Multiplication by Using Fast Routines of Matrix Multiplication and Its Applications},
  journal = {Numerical Algorithms},
  volume  = {59},
  number  = {1},
  pages   = {95--118},
  year    = {2012},
  doi     = {10.1007/s11075-011-9478-1}
}

@article{jeannerod2013improved,
  author  = {Claude-Pierre Jeannerod and Siegfried M. Rump},
  title   = {Improved Error Bounds for Inner Products in Floating-Point Arithmetic},
  journal = {SIAM Journal on Matrix Analysis and Applications},
  volume  = {34},
  number  = {2},
  pages   = {338--344},
  year    = {2013},
  doi     = {10.1137/120894488}
}

@article{carson2018accelerating,
  author  = {Erin Carson and Nicholas J. Higham},
  title   = {Accelerating the Solution of Linear Systems by Iterative Refinement in Three Precisions},
  journal = {SIAM Journal on Scientific Computing},
  volume  = {40},
  number  = {2},
  pages   = {A817--A847},
  year    = {2018},
  doi     = {10.1137/17M1140819}
}

@inproceedings{mukunoki2020ozblas,
  author    = {Daichi Mukunoki and Takeshi Ogita and Katsuhisa Ozaki},
  title     = {Reproducible {BLAS} Routines with Tunable Accuracy Using {Ozaki} Scheme for Many-Core Architectures},
  booktitle = {Parallel Processing and Applied Mathematics (PPAM 2019)},
  series    = {Lecture Notes in Computer Science},
  volume    = {12043},
  pages     = {516--527},
  publisher = {Springer},
  year      = {2020},
  doi       = {10.1007/978-3-030-43229-4_44}
}

@inproceedings{mukunoki2020dgemm,
  author    = {Daichi Mukunoki and Katsuhisa Ozaki and Takeshi Ogita and Toshiyuki Imamura},
  title     = {{DGEMM} Using Tensor Cores, and Its Accurate and Reproducible Versions},
  booktitle = {Proceedings of the 35th International Conference on High Performance Computing (ISC '20)},
  pages     = {230--248},
  publisher = {Springer},
  year      = {2020},
  doi       = {10.1007/978-3-030-50743-5_12}
}

@inproceedings{mukunoki2023ipspmv,
  author    = {Daichi Mukunoki and Katsuhisa Ozaki and Takeshi Ogita and Toshiyuki Imamura},
  title     = {Infinite-Precision Inner Product and Sparse Matrix-Vector Multiplication Using {Ozaki} Scheme with {Dot2} on Manycore Processors},
  booktitle = {Parallel Processing and Applied Mathematics (PPAM 2022)},
  series    = {Lecture Notes in Computer Science},
  volume    = {13826},
  pages     = {40--54},
  publisher = {Springer},
  year      = {2023},
  doi       = {10.1007/978-3-031-30442-2_4}
}

@misc{mukunoki2025sparse,
  author        = {Daichi Mukunoki and Katsuhisa Ozaki},
  title         = {Sparse Iterative Solvers Using High-Precision Arithmetic with Quasi Multi-Word Algorithms},
  year          = {2025},
  eprint        = {2510.13536},
  archivePrefix = {arXiv},
  primaryClass  = {cs.MS}
}

@article{ootomo2022recovering,
  author  = {Hiroyuki Ootomo and Rio Yokota},
  title   = {Recovering Single Precision Accuracy from Tensor Cores While Surpassing the {FP32} Theoretical Peak Performance},
  journal = {The International Journal of High Performance Computing Applications},
  volume  = {36},
  number  = {4},
  pages   = {475--491},
  year    = {2022},
  doi     = {10.1177/10943420221090256}
}

@article{higham2022mixed,
  author  = {Nicholas J. Higham and Theo Mary},
  title   = {Mixed Precision Algorithms in Numerical Linear Algebra},
  journal = {Acta Numerica},
  volume  = {31},
  pages   = {347--414},
  year    = {2022},
  doi     = {10.1017/S0962492922000022}
}

@article{ootomo2024dgemm,
  author  = {Hiroyuki Ootomo and Katsuhisa Ozaki and Rio Yokota},
  title   = {{DGEMM} on Integer Matrix Multiplication Unit},
  journal = {The International Journal of High Performance Computing Applications},
  volume  = {38},
  number  = {4},
  pages   = {297--313},
  year    = {2024},
  doi     = {10.1177/10943420241239588}
}

@article{uchino2025ozaki,
  author  = {Yuki Uchino and Katsuhisa Ozaki and Toshiyuki Imamura},
  title   = {Performance Enhancement of the {Ozaki} Scheme on Integer Matrix Multiplication Unit},
  journal = {The International Journal of High Performance Computing Applications},
  volume  = {39},
  number  = {3},
  pages   = {462--476},
  year    = {2025},
  doi     = {10.1177/10943420241313064}
}

@misc{brower2026accuracy,
  author        = {Cole Brower and Peter Caday and John A. Gunnels},
  title         = {Providing Accuracy Guarantees for the Fixed-Point Emulation of Matrix Multiplication},
  year          = {2026},
  eprint        = {2611.19008},
  archivePrefix = {arXiv},
  primaryClass  = {cs.MS}
}

@misc{ozaki2025ozaki2,
  author        = {Katsuhisa Ozaki and Yuki Uchino and Toshiyuki Imamura},
  title         = {Ozaki Scheme {II}: A {GEMM}-Oriented Emulation of Floating-Point Matrix Multiplication Using an Integer Modular Technique},
  year          = {2025},
  eprint        = {2504.08009},
  archivePrefix = {arXiv},
  primaryClass  = {cs.MS}
}

@inproceedings{uchino2025gemmul8,
  author    = {Yuki Uchino and Katsuhisa Ozaki and Toshiyuki Imamura},
  title     = {High-Performance and Power-Efficient Emulation of Matrix Multiplication Using {INT8} Matrix Engines},
  booktitle = {Proceedings of the SC '25 Workshops of the International Conference for High Performance Computing, Networking, Storage and Analysis (ScalAH '25)},
  pages     = {1--10},
  publisher = {ACM},
  address   = {New York, NY, USA},
  year      = {2025},
  doi       = {10.1145/3731599.3767539}
}

@misc{uchino2026fp8,
  author        = {Yuki Uchino and Katsuhisa Ozaki and Toshiyuki Imamura},
  title         = {Double-Precision Matrix Multiplication Emulation via {Ozaki-II} Scheme with {FP8} Quantization},
  year          = {2026},
  eprint        = {2603.10634},
  archivePrefix = {arXiv},
  primaryClass  = {cs.MS}
}

@misc{lu2026emugemm,
  author        = {Denghui Lu and Alexander Maeder and Mathieu Luisier and Alexandros Nikolaos Ziogas},
  title         = {{EmuGEMM}: Fused Tensor Core Kernels for Precision Emulation in Matrix Multiplication},
  year          = {2026},
  eprint        = {2606.25453},
  archivePrefix = {arXiv},
  primaryClass  = {cs.DC}
}

@misc{matsuoka2026fp8,
  author        = {Satoshi Matsuoka},
  title         = {{FP8} is All You Need (Part 1): Debunking Hardware {FP64} as the {HPC} Holy Grail},
  year          = {2026},
  eprint        = {2606.06510},
  archivePrefix = {arXiv},
  primaryClass  = {cs.DC}
}

@misc{matsuoka2026ozaki25,
  author        = {Satoshi Matsuoka},
  title         = {{Ozaki 2.5}: Engineering the Deconstruction Path of {FP64}-Emulated Dense Matrix Multiplication on {FP8} Tensor Cores},
  year          = {2026},
  eprint        = {2609.09095},
  archivePrefix = {arXiv},
  primaryClass  = {cs.DC}
}

@misc{mazumder2026fp64,
  author        = {Pratyai Mazumder and Alexandru Calotoiu and Torsten Hoefler},
  title         = {{FP64} Is All You Want, {INT8} Is All You Need, {FP4/6/8} Is All You Have},
  year          = {2026},
  eprint        = {2609.37693},
  archivePrefix = {arXiv},
  primaryClass  = {cs.DC}
}

@inproceedings{zhang2025tensor,
  author    = {Lingqi Zhang and Jiajun Huang and Sheng Di and Satoshi Matsuoka and Mohamed Wahib},
  title     = {Can Tensor Cores Benefit Memory-Bound Kernels? ({No!})},
  booktitle = {Proceedings of the 17th Workshop on General Purpose Processing Using GPU (GPGPU '25)},
  pages     = {1--12},
  publisher = {ACM},
  address   = {New York, NY, USA},
  year      = {2025},
  doi       = {10.1145/3725798.3725803}
}

@inproceedings{gu2026stencil,
  author    = {Qiqi Gu and Chenpeng Wu and Heng Shi and Jianguo Yao and Haibing Guan},
  title     = {Do We Need Tensor Cores for Stencil Computations?},
  booktitle = {Proceedings of the International Conference for High Performance Computing, Networking, Storage and Analysis (SC '26)},
  pages     = {92--107},
  publisher = {IEEE Computer Society},
  address   = {Los Alamitos, CA, USA},
  year      = {2026},
  doi       = {10.1109/SC51908.2026.00014}
}

@misc{nvidia2025rtxblackwell,
  author       = {{NVIDIA Corporation}},
  title        = {{NVIDIA} {RTX} {Blackwell} {GPU} Architecture Whitepaper},
  year         = {2025},
  howpublished = {\url{https://images.nvidia.com/aem-dam/Solutions/geforce/blackwell/nvidia-rtx-blackwell-gpu-architecture.pdf}},
  note         = {Accessed December 2026}
}

@misc{nvidia2025blackwellultra,
  author       = {{NVIDIA Corporation}},
  title        = {{NVIDIA} {Blackwell} Ultra Architecture Technical Specifications},
  year         = {2025},
  howpublished = {\url{https://www.nvidia.com/en-us/data-center/technologies/blackwell-architecture/}},
  note         = {Accessed December 2026}
}

@misc{amd2026mi455x,
  author       = {{Advanced Micro Devices, Inc.}},
  title        = {{AMD} {Instinct} {MI455X} {GPU} Product Specifications},
  year         = {2026},
  howpublished = {\url{https://www.amd.com/en/products/accelerators/instinct/mi400/mi455x.html}},
  note         = {Accessed December 2026}
}

@misc{google2024tpuv6e,
  author       = {{Google Cloud}},
  title        = {{TPU} v6e ({Trillium}) System Architecture Documentation},
  year         = {2024},
  howpublished = {\url{https://cloud.google.com/tpu/docs/v6e}},
  note         = {Accessed December 2026}
}

@misc{intel2024gaudi3,
  author       = {{Intel Corporation}},
  title        = {{Intel} {Gaudi} 3 {AI} Accelerator White Paper},
  year         = {2024},
  howpublished = {\url{https://www.intel.com/content/www/us/en/content-details/817486/intel-gaudi-3-ai-accelerator-white-paper.html}},
  note         = {Accessed December 2026}
}

@article{lewis2022tpula,
  author  = {Adam G. M. Lewis and Jackson Beall and Martin Ganahl and Markus Hauru and Shrestha Basu Mallick and Guifre Vidal},
  title   = {Large-Scale Distributed Linear Algebra with Tensor Processing Units},
  journal = {Proceedings of the National Academy of Sciences},
  volume  = {119},
  number  = {33},
  pages   = {e2122762119},
  year    = {2022},
  doi     = {10.1073/pnas.2122762119}
}

@article{wang2022tpucfd,
  author  = {Qing Wang and Matthias Ihme and Yi-Fan Chen and John Anderson},
  title   = {A {TensorFlow} Simulation Framework for Scientific Computing of Fluid Flows on Tensor Processing Units},
  journal = {Computer Physics Communications},
  volume  = {274},
  pages   = {108292},
  year    = {2022},
  doi     = {10.1016/j.cpc.2022.108292}
}

@misc{swirydowicz2026limits,
  author        = {Katarzyna Swirydowicz and Nicholas Malaya and Noah Wolfe and Paul Bauman and Pieter Ghysels and Jonathan Belof},
  title         = {{FP64} Performance and the Limits of {Ozaki} Emulation on {HPC} Systems},
  year          = {2026},
  eprint        = {2611.13332},
  archivePrefix = {arXiv},
  primaryClass  = {cs.DC}
}

@misc{xue2025sgemmcube,
  author        = {Weicheng Xue and Baisong Xu and Kai Yang and Yongxiang Liu and Dengdeng Fan and Pengxiang Xu and Yonghong Tian},
  title         = {{SGEMM-cube}: Precision-Recovery {FP32} {GEMM} Approximation on {Ascend} {NPUs} with {FP16} Matrix Engines},
  year          = {2025},
  eprint        = {2507.23387},
  archivePrefix = {arXiv},
  primaryClass  = {cs.DC}
}

@misc{xue2026ascendscience,
  author        = {Weicheng Xue and Kai Yang and Yongxiang Liu and Baisong Xu and Dengdong Fan and Xianglin Liu and Pengxiang Xu and Yonghong Tian},
  title         = {{Ascend to Science}: Exploration of {AI} Chips for Scientific Computing},
  year          = {2026},
  eprint        = {2607.20120},
  archivePrefix = {arXiv},
  primaryClass  = {cs.DC}
}

\end{document}